\documentclass[12pt,twoside]{amsbook}
\usepackage[mathcal, mathscr]{eucal}
\usepackage{concrete}
\input{ot1ccr.fd}
\DeclareFontShape{OT1}{ccr}{b}{n}{<->ssub * ccr/bx/n}{}
\DeclareFontShape{OT1}{ccr}{m}{up}{<->ssub * ccr/m/n}{}
\DeclareFontShape{OT1}{ccr}{b}{up}{<->ssub * ccr/bx/n}{}
\pdfmapline{=ccr5 TeX-pcr5 <pcr5.pfb}
\pdfmapline{=ccr6 TeX-pcr6 <pcr6.pfb}
\pdfmapline{=ccr7 TeX-pcr7 <pcr7.pfb}
\pdfmapline{=ccr8 TeX-pcr8 <pcr8.pfb}
\pdfmapline{=ccr9 TeX-pcr9 <pcr9.pfb}
\pdfmapline{=ccr10 TeX-pcr10 <pcr10.pfb}
\pdfmapline{=ccti10 TeX-pcti10 <pcti10.pfb}
\pdfmapline{=ccsl10 TeX-pcsl10 <pcsl10.pfb}
\pdfmapline{=cccsc10 TeX-pccsc10 <pccsc10.pfb}
\usepackage[top=.75in,left=48pt,right=84pt,textheight=662pt, headsep=18pt]{geometry}

\makeatletter
\def\l@figure{\@tocline{0}{3pt plus2pt}{0pt}{}{}}
\let\l@table=\l@figure
\makeatother

\usepackage{comment}
\includecomment{detail}

\usepackage{varioref, setspace}
\usepackage{graphicx}
\usepackage{tikz}

\usepackage{algorithm}
\usepackage[noEnd=true, indLines=false, italicComments=false,
  commentColor=black, beginComment={\texttt{--}~}]{algpseudocodex}

\usepackage[hidelinks, bookmarksnumbered,
  pdftitle={Envelopes of Nonlinear Geometry},
  pdfauthor={David Lutterkort}]{hyperref}

\input{macros}

\begin{document}

\newlength{\fh}
\newlength{\fw}

\newcommand{\abstracttext}{%
    A general framework for comparing objects commonly used to represent
    nonlinear geometry with simpler, related objects, most notably their
    control polygon, is provided. The framework enables the efficient
    computation of bounds on the distance between the nonlinear geometry
    and the simpler objects and the computation of envelopes of nonlinear
    geometry.
    
    The framework is used to compute envelopes for univariate splines, the
    four point subdivision scheme, tensor product polynomials and \Beztris.
    
    The envelopes are used to approximate solutions to continuously
    constrained optimization problems.%
}

\newcommand{\acktext}{%
    After years of graduate school, I feel like I have every right to copy
    Olin Shivers' acknowledgments for his {\tt SCSH} Manual. But after a
    moment's clear thought it becomes obvious that there are quite a few
    people who contributed, knowingly or unknowingly, to this dissertation.
  
    First of all, of course, my advisor, J\"{o}rg Peters, who encouraged me
    relentlessly to keep working on this topic. The financial support I got
    through him was of tremendous help, too. Contrary to the old proverb,
    studying \emph{is} easier with a full stomach.
  
    Carlos Gonzalez Ochoa gave me a wider view on the world of computer
    graphics. Some of the unknowing contributors at Purdue were Mark
    Webster and Chenghua Chen. Susan Deno and William Gorman took away much
    of the pain that is usually caused by administrative red tape.
    
    I want to thank Georg Umlauf for his patient reading of several
    versions of this manuscript. There would be even more mitsakes in it
    without him.

    I thank Tamara Troy for being there and supporting me even in those
    days in a graduate student's life when the light at the end of the
    tunnel seems to clearly be the headlight of an approaching train.
  
    Most of all, I thank my parents for starting it all and making it
    possible. They had no idea.%
}

\newcommand{\losentry}[2]{${#1}$ & #2 \\[\medskipamount]}
\newcommand{\makelos}{%
\chapter*{List of Symbols}%

\begin{tabular}{lp{.65\linewidth}}
  \losentry{\spc{B}}{Linear space of functions.}
  \losentry{\spc{H}}{Linear space of simplifications for functions in
    $\spc{B}$.}
  \losentry{\spc{U} = \spc{B} + \spc{H}}{Linear space containing both
    $\spc{B}$ and $\spc{H}$.}
  \losentry{B}{Set of basis functions for $\spc{B}$.}
  \losentry{B_i}{The $i$-th basis function in $B$.}
  \losentry{H}{Set of basis functions for $\spc{H}$.}
  \losentry{E : \spc{B} \mapsto \spc{U}}{Linear map embedding $\spc{B}$ in 
    $\spc{U}$.}
  \losentry{L : \spc{B} \mapsto \spc{H}}{Linear map mapping a $b\in\spc{B}$
    to its simplification $Lb \in \spc{H}$.}
  \losentry{\di : \spc{B} \mapsto \real^s}{Difference operator, considered
    as a linear map or a set of func\-tio\-nals.}
  \losentry{\di[i] : \spc{B} \mapsto \real}{Functional mapping $b$ to the
    $i$-th component of $\di b$.}
  \losentry{\ad : \real^s \mapsto \spc{B}}{\DIffbasis, a basis of
    $(E-L)\spc{B}$.}
  \losentry{\ve[k]\ad}{The $k$-th function in $\ad$.}
  \losentry{\ve[k,i]\ad}{The $i$-th coefficient of $\ad[k]$ with respect to
    the basis $B$.}
  \losentry{\lbnd{\ad}, \ubnd{\ad} : \real^s \mapsto \spc{B}}{Lower and
    upper estimates of $(E-L)\ad$.}
  \losentry{\lenv[b]\,, \uenv[b] \in \spc{U}}{Lower and upper envelope of a 
    $b\in\spc{B}$ with $\lenv[b] \leq b \leq \uenv[b]$.}
  \losentry{b(t)}{Value of $b\in\spc{B}$ at $t$.}
  \losentry{\ve[i]b}{The $i$-th coefficient of $b$ with respect to a fixed
    basis $B$ of $\spc{B}$.}
  \losentry{\P{P}}{For a boolean expression $P$, $\P{P}$ is $1$ if $P$ is
    true and~$0$ otherwise.}
\end{tabular}%
}

  \pagenumbering{roman}
  
  \pagestyle{empty}
    \cleardoublepage \thispagestyle{empty}%
    \begingroup 
    \makeatletter
    \topskip\z@skip
    \null\vfil
    \LARGE
    {\Huge\bfseries \centering
      \openup\medskipamount
      Envelopes of Nonlinear Geometry}
    \par\vspace{24pt}%
    \centering
    \mdseries David Lutterkort\par\bigskip
    \vspace{192pt}
    \centering
    Ph.D. Dissertation\\[\bigskipamount]
    Department of Computer Science\\
    Purdue University\\
    \vfill
    {\centering \Large December 1999}\par
    \makeatother
    \endgroup

    \clearpage
    {\small \noindent This manuscript is based on my Ph.D. dissertation at
      Purdue University. The typesetting has been changed from the official
      Purdue thesis style to AMS Book with Euler fonts. \medskip
    
      \noindent The contents have been edited to correct mistakes and to
      add further material. \medskip
      
      \noindent It was typeset on December 15, 1999.} 

    \bigskip
    {\small \noindent \textbf{2026 edition.} This edition was
      re-typeset from the 1999 sources with pdf\LaTeX. The text is that
      of the December 1999 version, except for two changes:
      \begin{itemize}
      \item It includes material that the 1999 version left out: seven
        figures (the envelopes of a cubic spline curve at the start of
        Chapter~\ref{chp:bound}, further \Holder envelope and refinement
        figures in Chapter~\ref{chp:univ}, and the comparison with
        Kobbelt's envelopes in Section~\ref{sec:csi:def}) and two
        remarks.
      \item The following errors have been corrected:
        \begin{itemize}
        \item Corollary~\ref{cor:spl:uniform:bound}: the constant is
          $(d+1)/24$, not $(d+1)/2$.
        \item The caption of Figure~\ref{fig:tns:xmpl33} refers to
          Figure~\ref{fig:tns:xmpl44}, not to itself.
        \item Section~\ref{sec:csi:lin}: the envelope formulas use the
          table entries at $-j$, and the sums enclose both terms.
        \item Section~\ref{sec:tns:bspl}: the tensor-product mask
          annihilates not only \emph{bilinear} functions (the 1999 text
          says ``bivariate'').
        \item Section~\ref{sec:solving}: the summation indices in the
          formula for the Greville abscissae and in constraint~(2).
        \item Two typographical errors.
        \end{itemize}
      \end{itemize}
      Some page breaks differ from the 1999 version because of changes
      in fonts and \LaTeX\ packages since then.}

    \clearpage
    \pagestyle{plain}
  \chapter*{Abstract}
  {
    \abstracttext}

  \chapter*{Acknowledgments}
  { \acktext}

  \cleardoublepage\pagestyle{headings}
  \tableofcontents

  \listoffigures

  \makelos

  \cleardoublepage
  \pagenumbering{arabic}



\chapter{Introduction}

In computer graphics and computer aided geometric design, geometry is
routinely para\-me\-trized by nonlinear elements such as
Bernstein polynomials or B--splines. In choosing between a piecewise
linear and a nonlinear representation of geometry, there is a trade--off.
On one hand, nonlinear representations allow the construction of smooth
surfaces, the higher approximation order of nonlinear representations can
be used to represent geometry more compactly, and their explicit
parametrization is important for applications such as texture--mapping. On
the other hand, nonlinear elements require more sophisticated treatment:
they have to be linearized for forward problems such as rendering, analysis
problems such as curve intersections require the solution of nonlinear
equations, and inverse problems such as fitting a smooth spline inside a
polygonal channel need either be reformulated as linear problems or be
solved by some nonlinear method.

For many applications it is enough to linearize the geometry by some method
that guarantees convergence of the linearization to the nonlinear
geometry. For example, \Bsplines are usually rendered by rendering a
suitably subdivided control polygon. The subdivision needs to avoid both a
linearization that is too coarse, leading to visual artifacts, or too fine,
leading to unnecessary computational effort. A measure of the accuracy of
the linearization is therefore needed, and its computation should be a
small fraction of the cost of computing the linearization itself.

In other applications, it is imperative to have a bound on the error
between linearized and nonlinear geometry. A prime example is
ray--tracing: while in theory ray--surface intersection tests can be
performed purely on the nonlinear geometry, for example by Newton's
method, this is too inefficient in practice and often unstable. Usually,
the nonlinear geometry is approximated by a hierarchy of linear envelopes
and ray--surface intersections are performed on the linear envelopes to
minimize the number of expensive nonlinear intersection computations. The
linear envelopes are constructed from a linear approximation of the surface
and a bound on the error between surface and linear approximation.

In fact, most analysis and inverse problems can be solved approximately by
the application of linear envelopes: finding the zeros of a polynomial in
Bernstein--\Bezier form or testing a B--spline curve for self--intersection
are solved more easily and efficiently by repeated adaptive refinement of
linear envelopes than by employing nonlinear
algorithms~\cite{hoschek:89}.

\section{The thesis}
It is possible to construct envelopes, in particular piecewise linear ones,
for the commonly used repesentations of nonlinear geometry both
effectively and efficiently. The construction requires neither that the
representation fulfill a convex--hull property nor that the representation
is of a given smoothness.

The construction can exploit the refinability of a given representation
through the subdivide--and--bound procedure explained in
Section~\ref{sec:csi:sbproc}, even for representations that only have a
procedural evaluation algorithm or that lack the convex hull property.

The construction is efficient since the costly steps in computing envelopes
are moved to a preprocessing phase that only depends on the representation
used, but not on individual functions. The computation of envelopes for
individual functions requires only the lookup of precomputed values and a
few scalar products. 

\section{Prior work}
\label{sec:int:prior}
Prior bounds in the literature can be divided into \emph{qualitative}
bounds and \emph{quantitative} bounds. In general, qualitative bounds are
too large or too impractical to compute to be used for the construction of
envelopes.

\subsection{Qualitative bounds}
Qualitative bounds arise typically in the proof of convergence properties
of nonlinear representations, for example in the proof of the convergence
of the \Bspline control polygon to a spline curve under repeated knot
insertion. The bounds that can be derived from these proofs either contain
unknown constants or are too large for practical purposes.

DeBoor~\cite{deboor:93a} proves that the B--spline control polygon $a$ of a
spline $b$ converges quadratically to the spline under subdivision (knot
insertion) by showing that
\begin{equation}
  \label{eq:int:spconv}
  \sup_t \abs{b(t) - a(t)} \leq C \abs{\t}^2 \sup_t \abs{b''(t)},
\end{equation}
where $\abs{\t}$ is the maximal distance between two consecutive knots in
the knot sequence $\t$. The constant $C$ is not known explicitly.

Prautzsch and Kobbelt~\cite{prautzsch:94} and Dahmen~\cite{dahmen:86} give
two different proofs of the qua\-dra\-tic convergence of the control polygon of
a \Bezier--curve to the curve under subdivision. The estimates on the
distance between control polygon and curve implied by these proofs are
larger than a simple min--max bound.

\subsection{Quantitative bounds}
Dozens of quantitative bounds have been developed for the more
common geometry representations. Some of them, for
example~\cite{koparkar:83} and~\cite{farouki:87}, require sophisticated
preprocessing steps such as finding all points with horizontal or vertical
tangents on a curve. A good survey of bounds for curve and surface
intersections can be found in~\cite{hoschek:89}.

Bounds that are easy to implement and yield rectangular envelopes are often
based on the \emph{min--max criterion}, which is a consequence of the
convex--hull property. For example, for a polynomial $b$ in
Bernstein--\Bezier form with control points $\ve[i]b$, the min--max
criterion states that the minimal (maximal) value of $b$ lies between the
minimal (maximal) control point, and that therefore
\begin{equation}
  \label{eq:minmax}
  \min_i \ve[i]b \leq b(t) \leq \max_i \ve[i]b  \qquad t\in[0,1],
\end{equation}
which is often used because it is so simple to compute. The simplicity
comes at the price of large min--max envelopes: they are in general larger
than the convex hull.

For bases $B$ that have the convex hull property, the convex hull of the
control polygon $b$ can be used to enclose a curve or surface. Convex hulls
have two shortcomings: the computation of the convex hull is expensive,
particularly in more than three dimensions, and, for adaptive subdivision,
a stopping criterion based on the convex hull is equivalent to testing the
flatness of the control polygon: for a convex or concave control polygon,
the convex hull consists of the control polygon and a line connecting the
first and last control point. The size of the convex hull is directly
related to the flatness of the control polygon.  But under repeated
subdivision, almost all control polygons encountered will be convex or
concave, since a polynomial or rational curve has only a finite number of
inflection points. Nevertheless, the convex hull is arguably the most
popular bounding criterion for bases $B$ that possess the convex hull
property. For bases that do not possess this property, Goldman and
DeRose~\cite{goldman:86} show how a similar bound can be computed by
inflating the convex hull of the control points by a factor that depends on
the minimal (negative) values of the basis functions.

In~\cite{filip:86}, bounds on the distances between curves and surfaces and
\emph{secants} (lines connecting two points on a curve or triangles
connecting three points on a surface) are derived from Taylor--expansions.
Bounding boxes are then constructed by enlarging the bounding boxes of the
secants by the bounds. The bounding boxes can only be refined by computing
more points on the surface, which reduces the advantages that the geometric
meaning of the coefficients of the Bernstein--\Bezier representation offer.

Kobbelt~\cite{kobbelt:98b} uses a secant based approach to construct
envelopes for subdivision curves or surfaces. This paper is remarkable in
that it contains the first effort to envelope general subdivision surfaces
for which no closed--form basis is known. Since he finds that axis--aligned
bounding boxes constructed with his method are too large, he uses
\emph{oriented bounding boxes}, boxes that are parallel to the control
polygon pieces.  His bound is piecewise constant and uses a min--max
criterion similar to~\eqref{eq:minmax}. The construction is based on
secants. The computation of envelopes requires therefore the evaluation of
points on the curve or surface and its cost is dominated by the cost of the
evaluation.

Farin~\cite{farin:93} shows that for rational \Bezier--curves, the convex
hull property can be tightened to the convex hull of the first and the last
control point and the \emph{weight} points, which are points on the legs of
the control polygon associated with the weights of the rational \Bezier
representation.

Sederberg~\cite{sederberg:88} encloses a curve $\p$ between two concentric
circular arcs by estimating the maximum and minimum distance $d$ of the
points $\p(t)$ from a circle through a point $\x$,
\begin{equation*}
  d^2(t) = (\p(t)-\x)^2.
\end{equation*}
The point $\x$ is chosen as the midpoint of the circle through $\p(0)$,
$\p(1/2)$ and $\p(1)$. 

In extension of the results in~\cite{nairn:99}, Reif~\cite{reif:99}
describes a method for deriving bounds of the form
\begin{equation*}
  \norm{b-Lb}_p \leq \norm{b^*-Lb^*}_p
  \norm{\Delta_2 b}_\infty
\end{equation*}
on the $L^p$ norm $\norm{\cdot}_p$ of the difference between a spline $b$
and its control polygon $Lb$. The spline $b^*$ only depends on the basis
$B$, so that $\norm{b^*-Lb^*}_p$ can be precomputed. This approach is
applied to uni-- and bivariate Bernstein--polynomials, splines and
tensor products of Bernstein polynomials and splines. The resulting
bounds are closely related to the \Holder bounds introduced in
Theorem~\vref{thm:frm:holder}. Most remarkably, he shows that for splines
of degree $d$ the difference between a spline $b$ and its control polygon
$Lb$ is bounded as
\begin{equation*}
  \norm{b-Lb}_\infty \leq \frac{\sup_j \sigma_j^2}{2d} \norm{\Delta^2
  b}_\infty, 
\end{equation*}
where $\sigma_j^2$ is the variance of $d$ consecutive knots. He uses this
bound to derive an alternative proof of~\eqref{eq:int:spconv} with an
explicit constant $C$.

\section{Notational conventions}
We use script letters $\spc{B}$, $\spc{H}$, etc. to denote linear
spaces. Capital roman letters denote sets of basis functions $B$, $H$,
etc., with individual basis functions denoted as $B_i$ or $H_i$. We also
use capital roman letters to denote linear operators $D$, $K$, etc.

We use the same symbols for a linear operator $\ad$, the set of functions
$\ve[k]\ad$ defined by applying it to a basis and the $i$-th coefficient
$\ve[k,i]\ad$ of the $k$-th function $\ve[k]\ad$ with respect to a fixed
basis.

For functions $b\in\spc{B}$, we use $b(t)$ to denote the value of $b$ at
$t$ and $\ve[i]b$ to denote the $i$-th coefficient of $b$ with respect to a
fixed basis $B$ of $\spc{B}$. We write $\lenv[b]$ and $\uenv[b]$ for
functions that enclose $b$ by $\lenv[b]\leq b \leq \uenv[b]$.

For boolean expressions $P$, we define $\P{P}$ to be
\begin{equation*}
  \P{P} = 
  \begin{cases}
    1 & \text{if } P \text{ is true}, \\
    0 & \text{if } P \text{ is false}.
  \end{cases}
\end{equation*}
This gives a compact notation not only for $\P{i=j}$, which could also be
written with the usual Kronecker $\delta$, but also for more general
expressions such as $\P{i>j}$. 

\newcommand{\lift}[1]{{#1}^*}

\chapter{Bounds on nonlinear geometry}
\label{chp:bound}

\begin{detail}
\begin{figure}[hb]
  \begin{center}
    \includegraphics[width=.83\linewidth]{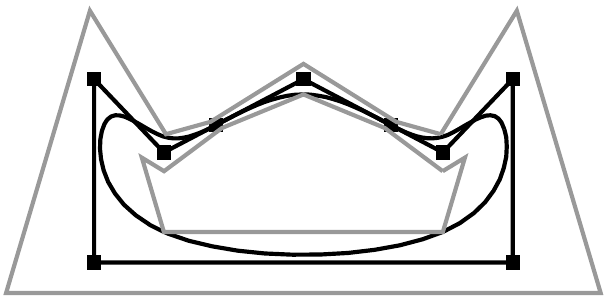}
  \end{center}
  \caption{A cubic uniform B--spline curve {\it (black)} and its control
    points {\it (black squares)}. The envelope {\it (grey)} is based on
    bounds of type~$(H_1)$ using second differences for each coordinate as
    described in Section~\ref{sec:uni:curves}.}
    \label{fig:kidney:cheap}
\end{figure}

\begin{figure}[ht]
  \begin{center}
    \includegraphics[width=.83\linewidth]{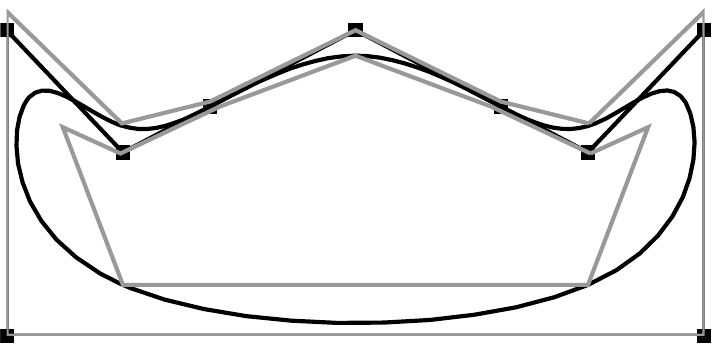}
  \end{center}
  \caption{The curve from Figure~\ref{fig:kidney:cheap} enlarged. The
    envelope is based on bounds of type~$(M)$ using second differences for
    each coordinate as described in Section~\ref{sec:uni:curves}.}
    \label{fig:kidney:exp}
\end{figure}
\end{detail}

Quantitative bounds on nonlinearly parametrized \emph{geometry} are based
on bounds on nonlinear functions. This chapter will lay the groundwork for
deriving bounds on nonlinear functions on which Chapters~\ref{chp:univ}
and~\ref{chp:biv} build.

Bounds are computed by bounding the difference between a nonlinear
function $b$ and a simpler, often piecewise linear, function $h$. This in
turn yields an \emph{envelope} of $b$ which is guaranteed to enclose it.
The simplifications $h$ are usually intimately linked to the nonlinear
representation, such as the \Bspline control polygon of a spline. The
approach in this chapter does not pose any restrictions on what the simpler
objects are, although most of the envelopes computed and used in the
following chapters are control polygons, simply because they are the
description of $b$ that is used for computations anyway.

Computing envelopes based on our approach in practice consists of two
steps: estimating the range of a small number of basis functions and
forming linear combinations of the estimates. Only the second step, which
is very simple to implement, depends on an individual $b$, while the first
only depends on the basis in which we represent the $b$ and a basis for the
simpler functions $h$. This feature is very important in practice: usually,
the basis in which the $b$ are represented, for example uniform cubic
splines, stays fixed, while the coefficients of $b$ are modified.
Splitting the computation into these two steps provides envelopes that
require a precomputation that can be costly. But even a high precomputation
cost is justified since it need only be carried out once for any basis. The
precomputation yields values that are tabulated once and for all. The
computation of envelopes for specific functions $b$ is then very efficient.

\begin{detail}
The aim in computing envelopes is to convert a nonlinear representation
into a simpler, often piecewise linear one which is more amenable to
computations. A prime example of this approach is the ray--tracing of
curved surfaces: the main cost in ray--tracing is the intersection of a
large number of lines with the curved surface. Each intersection, naively
implemented, requires the solution of one nonlinear equation, most of
which do not have a solution because the line does not intersect the
surface. A more sophisticated approach encloses the surface in a hierarchy
of bounding boxes, effectively replacing the solution of one nonlinear
equation by a series of linear equations. The farther away from the surface
the line is, the fewer linear equations have to be solved.

In light of the discussion in the previous section, we introduce a general
framework for bounds on nonlinear geometry that fulfills the following
three requirements: 
\begin{enumerate}
\item The bound is based on a comparison of the curve or surface with an
  object, such as the control polygon, that is intimately linked to the
  representation.
\item The bound is invariant under transformations that do not
  change the distance from the curve or surface to the object with which
  they are compared such as the rigid motion of a \Bezier curve and its
  control polygon. 
\item The bound is efficiently computable, both in terms of algorithmic
  complexity and the complexity of the implementation of the algorithm.
\end{enumerate}
\end{detail}

\section{Nonlinear geometry}

We are interested in bounding the difference between a geometric object and
a second, simpler object. We assume that the geometric objects are elements
of a vector space $\spc{B}$ for which the functions $B_i$ form a basis  and
that the simpler objects are elements of a second vector space $\spc{H}$
with basis $H_i$. Both $\spc{B}$ and $\spc{H}$ might be finite- or
infinitedimensional. We assume that $\spc{B}$ and $\spc{H}$ are
contained in a bigger vector space $\spc{U} = \spc{B} + \spc{H}$ and call
the subspace common to $\spc{B}$ and $\spc{H}$, a subspace of $\spc{U}$,
$\spc{W} = \spc{B} \cap \spc{H}$.

\begin{example}
  We will use the polynomials $b$ of degree at most $\berndegree$ over the
  interval $[0,1]$ as a running example and clarify the following
  definitions by considering bounds on the difference between a polynomial
  and its Bernstein control polygon.
  
  The vector space $\spc{B}$ for this example is the space of all
  polynomials of degree less or equal to $\berndegree$, and we use the
  Bernstein polynomials $\bern{i}$,$i=0,\dots,\berndegree$ as its basis, so
  that any $b$ is written as
  \begin{equation*}
    b = \sum_{i=0}^d \ve[i]{b} \bern{i}.
  \end{equation*}
  Since we are interested in the difference between a polynomial and its
  Bernstein control polygon, the space $\spc{H}$ of simpler objects is the
  space containing all piecewise linear functions with breaks at the
  Greville abscissae $i/d$, $i=0,\dots,d$. The piecewise linear ``hat
  functions'' $\hatfunc{i}$ with $\hatfunc{i}(j/d) = \P{i=j}$,
  $j=0,\dots,d$, form a basis of $\spc{H}$.
  
  The space $\spc{W} = \spc{B} \cap \spc{H}$ is the space of all functions
  that are piecewise linear and, simultaneously, polynomial of degree at
  most $d$, i.e., the linear functions. Therefore, $\dim \spc{W} = 2$ and
  \begin{equation*}
    \dim \spc{U} = \dim \spc{B} + \dim \spc{H} - \dim \spc{W} = 2d.
  \end{equation*}
\end{example}

We use two linear operators to model the difference between objects in
$\spc{B}$ and $\spc{H}$: the map $E : \spc{B} \mapsto \spc{U}$ which embeds
$\spc{B}$ in $\spc{U}$ and the map $L : \spc{B} \mapsto \spc{H}$ which
associates one simpler object with each geometry object. We require $L$ to
leave $\spc{W}$ pointwise fixed. Typically, we choose the operator $L$
based on some important property of the representation $B$ and take
$\spc{H} = L\spc{B}$ so that $L$ is surjective.

The difference between a $b\in\spc{B}$ and its simplification $Lb$ is now
$(E-L)b$. The linear map $E-L$ maps exactly the $b\in \spc{B} \cap \spc{H}
= \spc{W}$ to $0$, i.e., $\ker (E-L) = \spc{W}$.  Therefore, if $\dim
\spc{B} < \infty$, $\rank (E-L) = \dim \spc{B} - \dim \spc{W}$.

\begin{example}[\emph{continued}]
  For polynomials in Bernstein form, $L$ maps a polynomial $b$ to its
  control polygon, the piecewise linear interpolant of its control points at the Greville abscissae  $i/d$,
  \begin{equation*}
    Lb = \sum_{i=0}^d \ve[i]{b} H_i^d.
  \end{equation*}
  By the linear precision of the Bernstein polynomials, $Lb = b$ for all
  $b\in\spc{W}$ and $L$ does indeed leave $\spc{W}$ pointwise fixed.
  
  The map $E-L$ maps a polynomial $b$ to the difference between it
  and the control polygon, a piecewise polynomial with breaks at the
  Greville abscissae. The rank of $E-L$ is $(d+1) - 2 = d-1$.
\end{example}

\section{Representing the difference}
We split the difference $(E-L)b$ into two parts by rerepresenting $b$ in a
basis $\ad$ of $(E-L)\spc{B}$.
\begin{theorem}
  \label{thm:frm:bastrans}
  Let $s=\rank(E-L)$ if $\dim \spc{B} < \infty$ and $s=\infty$ if $\dim
  \spc{B}=\infty$. Let the linear operators $\di : \spc{B} \mapsto \real^s$
  and  $\ad : \real^s \mapsto \spc{B}$ be such that $\ker \di = \spc{W}$
  and 
  \begin{equation}
    \label{eq:frm:calcK}
    DK = I, \qquad I \text{ the identity on } \real^s.
  \end{equation}
  Then 
  \begin{equation}
    \label{eq:frm:split:diff}
    (E-L)b = (E-L)\ad\,\di b \qquad \text{for any } b\in\spc{B}.
  \end{equation}
\end{theorem}
We call the linear operator $\di$ the \emph{difference operator} and
the vector $\di b$ the \emph{differences} of $b\in\spc{B}$. We call the
basis $\ad[i]$ of $(E-L)\spc{B}$ the \emph{antidifference basis}.

\begin{proof}
  For brevity, let $\lift{\ad} = (E-L)\ad$.  We extend $\di$ to a map
  $\lift{\di}$ on all of $\spc{U}$ by defining $\lift{\di}h = 0$ for any
  $h\in\spc{H}$. This means that $\di=\lift{\di}E$ and that $\ker
  \lift{\di} = \spc{H}$. Therefore, $\lift{\di}(E-L) = \di$ which implies that
  $\lift{\di}(E-L)b = \di b$ and that
  \begin{equation*}
    \lift{\di}\lift{\ad}\di b = \lift{\di}(E-L)\ad\di b = \di\ad\di b = \di
    b. 
  \end{equation*}
  Therefore,
  \begin{gather*}
    \di b - \lift{\di}\lift{\ad}\di b = 0, \\
    \lift{\di}(Eb - \lift{\ad}\di b) = 0, \\
    \intertext{and, since $\ker\lift\di = \spc{H}$,}
    Eb - \lift{\ad} \di b \in \spc{H}, \\
    \intertext{which means, since $Lb\in\spc{H}$, that}
    (E-L)b - \lift\ad\di b = (E-L)(b- \ad\di b) \in \spc{H}.
  \end{gather*}
  But if for a $c\in\spc{B}$, $(E-L)c \in \spc{H}$, then $Ec=c\in\spc{H}$
  and $c\in \spc{B} \cap \spc{H} = \ker (E-L)$, and therefore
  $(E-L)(b-\ad\di b) = 0$ and $(E-L)b = (E-L)\ad\di b$ as claimed.
\end{proof}

\begin{remark}
  For a given $\di$, the solution $\ad$ to equation~\eqref{eq:frm:calcK} is
  not uniquely determined. Solutions to~\eqref{eq:frm:calcK} differ only by
  elements of $\ker\di = \spc{W}$, though. In the following chapters, we
  choose a unique solution to~\eqref{eq:frm:calcK} by enforcing additional
  constraints on the functions $\ad$, for example by making their control
  polygons symmetric.
\end{remark}

\begin{remark}
  For $\dim \spc{B} < \infty$, the requirement $\ker D = \spc{W}$ implies
  that $\rank D = \dim \spc{B} - \dim \spc{W} = \rank (E-L)$. The choice $s
  = \rank (E-L)$ is therefore the smallest possible. A theorem similar to
  Theorem~\ref{thm:frm:bastrans} can be proven for 
  values $s> \rank (E-L)$. This amounts to constructing a $\ad$ that merely
  spans $(E-L)\spc{B}$ instead of forming a basis of $(E-L)\spc{B}$. The
  additional degrees of freedom in choosing $\di$ with an $s>\rank (E-L)$
  can be used to construct an antidifference basis $\ad$ with additional
  properties.  For the bounds derived in the following chapters, these
  additional degrees of freedom have never proven to be useful so that we
  will always use the minimal choice for $s$.
\end{remark}

\begin{remark}
  The support of the function $(E-L)\ad[i]$ does not need to be finite,
  even if the basis functions $B_j$ are finitely supported. The support of
  $(E-L)\ad[i]$ will only be finite if $L$ is chosen so that
  $b=Lb$ outside of a finite interval for all $b\in\spc{B}$.
\end{remark}

\begin{example}[\emph{continued}]
  \label{xmp:frm:calcK}
  For Bernstein polynomials, we choose the second differences of the
  control points of $b$ as $D$ so that the vector $Db$ is defined as
  \begin{equation*}
    \di[j-1]b = \ve[j-1]b - 2\ve[j]b + \ve[j+1]b \qquad j=1,\dots,d-1.
  \end{equation*}
  Clearly, $Dh=0$ for any $h\in \spc{B}\cap\spc{H}$.
  
  Since $\dim \spc{B} < \infty$, Equation~\eqref{eq:frm:calcK} is an
  equation between matrices $\ad$ and $\di$. The map $\ad$ is represented
  as a $d+1 \times d-1$ matrix, while $\di$ is a $d-1 \times d+1$ matrix. A
  solution to the equation $\di\ad = I$ consists of polynomials $\ve[i]\ad$
  with
  \begin{equation*}
    \ad[i] = \sum_{j=0}^d \ad[i,j]\,\bern{j} \qquad \ad[i,j] =
    \frac{1}{2} \abs{i-j+1}, \quad 0\leq i\leq d-2, 0\leq j\leq d.
  \end{equation*}
  Note that the functions $\ad[i]$ are convex because their control
  polygons are convex.
\end{example}

\section{Range estimation}
We are now in the position to derive bounds on $(E-L)b$ by using the change
of basis from Theorem~\ref{thm:frm:bastrans} and an estimate on the range
of the operator $\ad$ on $\real^s$ by estimating the terms in the scalar
product between $(E-L)K$ and $\di b$. 

Define the (nonlinear) operators $\ldiff[]{\cdot}$ and $\udiff[]{\cdot}$ on
$\real^s$ such that for a $v\in\real^s$ the vector $\ldiff[]{v}\in\real^s$
($\udiff[]{v}\in\real^s$) is obtained from $v$ by replacing all positive
(negative) entries in $v$ by $0$. Therefore, $\ldiff[]{v}$ contains only
entries which are nonpositive and $\udiff[]{v}$ contains only entries which
are nonnegative.

\begin{theorem}
  \label{thm:frm:rsbound}
  Let $s$ and the linear operators $\ad$ and $\di$ be defined as in
  Theorem~\ref{thm:frm:bastrans}. Let $\lbnd{K}, \ubnd{K} : \real^s \mapsto
  \spc{B}$ be linear operators such that the following inequalities hold
  pointwise: 
  \begin{equation}
    \label{eq:frm:rsbound:cond}
    \lbnd{\ad}\cbv[i]\leq (E-L) \ad \cbv[i]= (E-L) \ad[i] \leq \ubnd{\ad}\cbv[i],
  \end{equation}
  where the $\cbv[i]$ are the canonical basis vectors of $\real^s$, i.e.,
  $\ve[j]{\cbv[i]} = [i=j]$, $0 \leq i,j < s$.  The difference $(E-L)b$ between
  any $b\in\spc{B}$ and $Lb$ is bounded by
  \begin{equation}
    \label{eq:frm:rsbound}
    \tag{M}
    \lbnd{\ad}\udiff{b} + \ubnd{\ad}\ldiff{b} \leq (E-L)\ad\di b \leq
    \lbnd{\ad}\ldiff{b} + \ubnd{\ad}\udiff{b}
  \end{equation}
\end{theorem}
\begin{proof}
  We only show the second inequality. For a $b\in\spc{B}$, let $v=\di b$,
  $\lenv[v] = \ldiff{b}$, $\uenv[v]=\udiff{b}$ in $\real^s$. By
  Theorem~\ref{thm:frm:bastrans}, $(E-L)b = (E-L)Kv$. The scalar product
  between $(E-L)K$ and $v$ is bounded by
  \begin{align*}
    (E-L)\ad v &= \sum_{i=0}^s (E-L) \ad \, \ve[i]v \cbv[i] 
    = \sum_{i=0}^s (E-L) \ad \, (\ve[i]{\lenv[v]}+\ve[i]{\uenv[v]}) \cbv[i] \\
    &= \sum_{i=0}^s \ve[i]{\lenv[v]} \, (E-L) \ad \cbv[i] + \sum_{i=0}^s
    \ve[i]{\uenv[v]} \, (E-L)\ad \cbv[i] \\
    &\leq \sum_{i=0}^s \ve[i]{\lenv[v]} \, \lbnd{\ad}\cbv[i] + \sum_{i=0}^s
    \ve[i]{\uenv[v]} \, \ubnd{\ad}\cbv[i] 
    = \lbnd{\ad} {\lenv[v]} + \ubnd{\ad} {\uenv[v]}.
  \end{align*}
  The proof of the first inequality is analogous.
\end{proof}

\begin{remark}
  The \emph{bound} on $(E-L)b$ from Equation~\eqref{eq:frm:rsbound} is
  turned into an \emph{envelope}, an offset of $Lb$, by adding $Lb$ to the
  inequalities~\eqref{eq:frm:rsbound}. This yields lower and upper
  envelopes of $b$, 
  \begin{equation*}
    Lb + \lbnd{\ad}\udiff{b} + \ubnd{\ad}\ldiff{b} \leq  b \leq
    Lb + \lbnd{\ad}\ldiff{b} + \ubnd{\ad}\udiff{b}.
  \end{equation*}
  We often abbreviate the expressions on the left and on the right to
  $\lenv[b]$ and $\uenv[b]$ if $D$, $L$ and $K$ are understood from the
  context and write $ \lenv[b] \leq b \leq \uenv[b]$.
\end{remark}

\begin{remark}
  If $\lbnd{\ad} \leq 0 \leq \ubnd{\ad}$, as is often the case, the lower
  and upper envelopes $\lenv[b]$ and $\uenv[b]$ of a function $b$ enclose
  both the function $b$ and its simplification $Lb$. The width of the
  envelope, $\uenv[b]-\lenv[b]$ is then an upper bound on the distance
  between $b$ and $Lb$,
  \begin{equation*}
    \abs{b - Lb} \leq \uenv[b] - \lenv[b].
  \end{equation*}
  This is no longer the case if either $\lbnd{\ad}$ takes on positive
  values or $\ubnd{\ad}$ takes on negative values.
\end{remark}

For practical computations, the estimates $\lbnd{\ad}$ and $\ubnd{\ad}$ are
precomputed and can usually be represented by a few constants. The map $K$
depends on $\spc{B}$, $\spc{H}$ and the difference operator $D$ which are
fixed for a specific application.

Since the functions $K \cbv[i]$ are elements of $\spc{B}$, we seem to have
come full circle: to estimate the difference between functions $b$ in
$\spc{B}$ and their simplification $Lb$ in $\spc{H}$, we need to bound
certain functions in $\spc{B}$ by functions in $\spc{H}$. We made progress,
however, for two reasons: firstly, we can bound $(E-L)b$ for any function
in $\spc{B}$ if we can find bounds for a small number of functions in
$\spc{B}$ and secondly, since, with an appropriate choice of $D$, we can
choose functions $K \cbv[i]$ which are simple to bound by functions from
$\spc{H}$.

Theorem~\ref{thm:frm:rsbound} is valid for \emph{any} $\lbnd{\ad}$ and
$\ubnd{\ad}$ that fulfill Equation~\eqref{eq:frm:rsbound:cond}; the
practical computation of bounds~\eqref{eq:frm:rsbound} is usually easier if
$\lbnd{\ad}$ and $\ubnd{\ad}$ are in $\spc{H}$. Therefore, we usually
compute $\lbnd{\ad[i]}$ by constructing a function $h\in\spc{H}$ with
$h\leq\ad[i]$ and set $\lbnd{\ad[i]} = h - L\ad[i] \leq (E-L)\ad[i]$.  

\begin{example}[continued]
  Since the functions $\ad[i]$ for polynomials of degree $d$ computed
  \vpageref{xmp:frm:calcK} are convex and because of the convex hull
  property of the Bernstein representation, $\ad[i]$ lies above its control
  polygon $L\ad[i]$ and below its piecewise linear interpolant at the
  Greville abscissae $j/d$. Piecewise linear estimates $\lbnd{\ad[i]}$ and
  $\ubnd{\ad[i]}$ on $(E-L)\ad[i]$ are therefore obtained by subtracting
  the control polygon $L\ad[i]$ from these estimates,
  \begin{equation*}
    \lbnd{\ad[i]} = 0 \quad \text{and} \quad \ubnd{\ad[i]} = \sum_{j=0}^d
    (\ad[i](j/d) - \ad[i,j]) \, \hatfunc{j}.
  \end{equation*}
\end{example}

\begin{detail}
A useful consequence of constructing $\lbnd{\ad}$ and $\ubnd{\ad}$ in this
way is that we can reuse the estimates $\lbnd{\ad}$ and $\ubnd{\ad}$: if we
change the operator $L$ to an operator $L'$ that also maps into $\spc{H}$
and leaves $\spc{W}$ pointwise fixed, then the change of basis $(E-L')b =
(E-L')\ad\di b$ from Theorem~\ref{thm:frm:bastrans} can be written as
$(E-L')b = (E-L) b + (L-L')b = (E-L)\ad\di b + (L-L')b$, so that estimates
$\lbnd{\ad'}$, $\ubnd{\ad'}$ for $(E-L')K'$ are given by
  \begin{equation*}
    \lbnd{(E-L')K} = \lbnd{K} - L'K \qquad
    \ubnd{(E-L')K} = \ubnd{K} - L'K.    
  \end{equation*}
\end{detail}

\section{H\"{o}lder bounds}
We can use \Holderneq to obtain bounds that are in general coarser, but
simpler to compute than the ones from Theorem~\ref{thm:frm:rsbound}. This
yields a pointwise bound on $(E-L)b$ in terms of a norm of the vector of
differences of $b$ and a norm on the vector of functions $\ad[i]$, which is
a function in $\spc{U}$. Further applying a norm on $\spc{U}$ to this bound
gives an estimate of the norm of $(E-L)b$ as a function.

\begin{theorem}
  \label{thm:frm:holder}
  Let $s$ and the linear operators $\di$ and $\ad$ be defined as in
  Theorem~\ref{thm:frm:bastrans}. Let $p$ and $q$ be such that $1/p + 1/q =
  1$ and $\norm{\cdot}_p$ and $\norm{\cdot}_q$ be vector norms. Then
  \begin{equation}
    \label{eq:frm:hoelder}
    \tag{$H$}
    \abs{(E-L)b} \leq \norm{(E-L)\ad}_p \, \norm{\di b}_q .
  \end{equation}
\end{theorem}
\begin{proof}
  By Theorem~\ref{thm:frm:bastrans}, $(E-L)b = (E-L)\ad\di b$. \Holder's
  inequality gives the estimate
  \begin{equation*}
    \abs{(E-L)b(t)} = \abs{(E-L)\ad(t)\,\di b} \leq \norm{(E-L)\ad(t)}_p \,
    \norm{\di b}_q
  \end{equation*}
  where we identify $(E-L)\ad(t)$ with the vector with entries
  $(E-L)\ad[i](t)$.
\end{proof}
In general, $\norm{(E-L)\ad}_p$ is a function in $\spc{U}$. The above
bound~\eqref{eq:frm:hoelder} becomes particularly useful if we estimate
$\norm{(E-L)\ad}_p$ by a function in $\spc{H}$ as will be the case in
Chapter~\ref{chp:univ}. 

Using a norm on $\spc{U}$ gives the promised estimate on the norm of
$(E-L)b$ as a function:
\begin{corollary}
  \label{cor:frm:hoelder}
  With the assumptions of Theorem~\ref{thm:frm:holder} and
  $\norm{\cdot}_\spc{U} : \spc{U} \mapsto \real$ a norm,
  \begin{equation}
    \norm{(E-L)b}_\spc{U} \leq \norm{\norm{(E-L)\ad}_p}_\spc{U} \,
    \norm{\di b}_q. 
  \end{equation}
\end{corollary}

\begin{example}[continued]
  We use $p=1$ and $q=\infty$. Since 
  \begin{equation*}
    z(t) = \sum_{i=0}^{d-2} \ad[i](t) = \frac{d-1}{2} t^2 + t + 2d-1,
  \end{equation*}
  as is shown in Section~\vref{sec:spl:bernstein}, $\norm{(E-L)\ad}_1 =
  (E-L)z$. Note that $z$ is quadratic regardless of the degree $d$ of the
  polynomials in $\spc{B}$. Theorem~\ref{thm:frm:holder} now asserts that
  \begin{equation*}
    \abs{(E-L)b(t)} \leq z(t) \, \max_{i=0}^{d-2} \abs{\di[i]b}.
  \end{equation*}
  Since $z$ is a quadratic polynomial with positive leading coefficients,
  we can estimate it by its piecewise linear interpolant at  the Greville
  abscissae, giving us the piecewise linear bound
  \begin{align*}
    \abs{(E-L)b(t)} &\leq \sum_{j=0}^d (E-L)z(j/d) \, \max_{i=0}^{d-2}
    \abs{\di[i]b}.\\ 
  \intertext{Section~\ref{sec:spl:bernstein} also shows that $(E-L)z \leq
    d/8$. With the norm}
  \norm{f}_\spc{U} &= \max_{t\in[0,1]} \abs{f(t)} \qquad \text{for }
  f\in\spc{U},\\
  \intertext{the Corollary~\ref{cor:frm:hoelder} asserts that}
  \norm{(E-L)b}_\spc{U} &\leq \frac{d}{8} \, \max_{i=0}^{d-2}
    \abs{\di[i]b}.
  \end{align*}
\end{example}

\begin{detail}
  \begin{remark}
    In general, there are many choices for $D$. Some of them lead to the same
    bound of type~\eqref{eq:frm:rsbound}: if $U$ is a permutation matrix or a
    diagonal matrix with positive elements, then the basis $\trans{U}\ad$
    together with the difference operators $U^{-1}D$ will lead to the same
    bound as $\ad$ and $D$.
  \end{remark}
\end{detail}

\section{Summary of the bounding process}
The framework for deriving bounds in this chapter can be summarized in the
following steps. These steps are \emph{preprocessing} steps, depending only
on the space $\spc{B}$ and therefore need only be carried out once for each
basis.
\begin{enumerate}
\item Choose a space $\spc{H}$ and an operator $L:\spc{B} \mapsto \spc{H}$
  that leaves $\spc{W} = \spc{B} \cap \spc{H}$ pointwise fixed.
\item Choose a difference operator $D: \spc{B} \mapsto \real^s$ with $\ker
  D = \spc{W}$.
\item Find $K : \real^s \mapsto \spc{B}$ such that $DK$ is the identity on
  $\real^s$, $s = \rank (E-L) = \dim \spc{B} - \dim \spc{W}$.
\item For bounds of type~\eqref{eq:frm:rsbound}, determine $\lbnd{K}$ and
  $\ubnd{K}$. For bounds of type~\eqref{eq:frm:hoelder}, determine (an
  upper bound of) $\norm{K}_p$.
\end{enumerate}

With the knowledge of $\lbnd{K}$, $\ubnd{K}$ or $\norm{K}_p$, the
implementation of bounds of type~\eqref{eq:frm:rsbound}
or~\eqref{eq:frm:hoelder} requires only the computation of $\ldiff{b}$,
$\udiff{b}$ or $\norm{Db}_q$ and a few scalar products.

\section{Refinement of the basis}
Almost all bases for $\spc{B}$ used in practice have a refinement property,
namely that, for a function $b\in\spc{B}$ over the domain $\domain$, its
restriction to a subdomain $\subdom \subset \domain$ can be efficiently
represented as a function $\hat{b}\in\spc{B}$ over $\domain$ after
reparametrization. Changing the representation from $b$ to $\hat{b}$ is
usually called subdivision referring to the fact that the \emph{domain} is
subdivided into smaller domains.

Subdivision allows us to use the estimates $\lbnd{\ad}$ and $\ubnd{\ad}$ of
some $\ad$ to compute envelopes for functions over $\subdom$ in the same
manner as for functions over $\domain$ without incurring additional
approximation errors.

In fact, many representations, for example \Bsplines, have the property
that certain differences $Db$ of the control polygon of a $b$ tend rapidly
to zero as the size of $\subdom$ goes to zero. If the factor by which $Db$
shrinks under subdivision is known, envelopes of $b$ computed with the
difference operator $D$ shrink by at least that factor; this yields
{\it a  priori} estimates on the maximal size of $\subdom$ for which
the width of the envelope of $\hat{b}$ is smaller than a prespecified
tolerance. Section~\vref{sec:spl:uniref} explains this for uniform splines.

Subdivision can also be used to improve estimates $\lbnd{K}$ and $\ubnd{K}$
on $K$ as is explained in Section~\ref{sec:csi:lin} and to approximate
solutions to one-- and two--sided approximation problems as is shown in
Section~\vref{sec:sup:approx}. 


\chapter{Univariate functions}
\label{chp:univ}

We demonstrate the framework laid out in Chapter~\ref{chp:bound} for two
cases: splines and the cubic interpolatory subdivision scheme. Piecewise
linear envelopes for splines are of great practical importance because they
are routinely used as approximating functions and for representing geometry
for numerical calculations. The efficiency of many applications, for
example rendering or intersection testing, hinges on a tight quantitative
estimate of the maximal distance of the spline from its control polygon.

We consider cubic interpolatory subdivision because the basis for this
scheme lacks most of the useful features of the B--spline basis. We can
still derive piecewise linear envelopes for \CSI functions solely based on
their subdividabilty and on their smoothness.

\begin{figure}[b]
  \begin{center}
    \includegraphics[width=.83\linewidth]{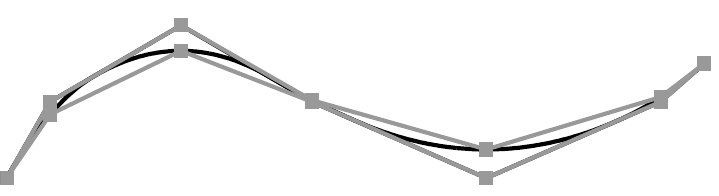}
    \caption[A quadratic spline and its range estimation envelope]{A
      quadratic spline over the knot sequence $(0, 0, 0, 1, 3, 4, 7, 8, 8,
      8)$ with control points $(0, 2, 4, 2, 0, 2, 3 )$. The spline is shown
      in black.  The envelope according to Theorem~\vref{thm:spl:rsbound}
      is shown in grey. The control polygon is covered by the envelope.}
    \label{fig:bound:exp1}
  \end{center}
\end{figure}

\begin{figure}[t]
  \begin{center}
    \includegraphics[width=.83\linewidth]{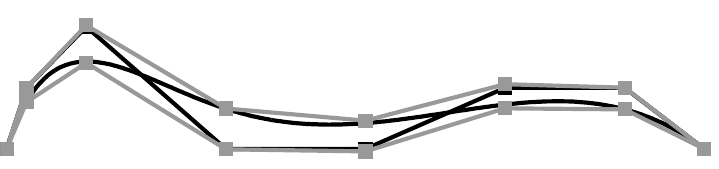}
  \end{center}
  \caption[A quintic spline and its range estimation envelope]{A quintic
    spline and its envelope according to Theorem~\ref{thm:spl:rsbound}.
    The knots are at $(0, 1, 3, 7)$ and the control points are $(0, 1, 2,
    0, 0, 1, 1, 0)$. The first and last knot have multiplicity 6.}
  \label{fig:bound:exp3}
\end{figure}

\section{Splines in B--spline form}
A piecewise polynomial $b$ of degree $d$ is in B--Spline form if
\begin{equation*}
  b(t) = \sum_{k\in\ganze} \ve[k]b \bspl{k}(t)
\end{equation*}
where the \emph{control points} $\ve[k]b$ are real numbers and the B--Spline
basis functions $\bspl{k}$ are defined recursively based on a nondecreasing
sequence of real numbers, the \emph{knot sequence} \knotseq
\cite{deboor:93a}. The following is valid both for finite knot sequences
and for infinite knot sequences \knotseq.

We may assume that $b$ is at least continuous. Otherwise, we can treat $b$
as two separate splines.  This implies that any knot can appear with
multiplicity at most $d$, except for the first and last knot of a finite
knot sequence \knotseq which can have multiplicity $d+1$.

Therefore, the \emph{Greville abscissae}  $\grev{k}$, 
\[
  \grev{k} := \frac{1}{d} \sum_{i=k+1}^{k+d} t_i,
\]
are distinct. 

The \emph{control polygon $Lb$},
\begin{equation*}
  (Lb)(t) = \sum_{k\in\ganze} \ve[k]b \hatf[k](t)
\end{equation*}
of $b$ is the piecewise linear interpolant to the control points $\ve[k]b$
at the Greville abscissae $\grev{k}$. The ``hat functions'' $\hatf[k]$ are the
piecewise linear functions with
\begin{equation*}
  \hatf[k](t) = \begin{cases}
     \dfrac{\knot-\grev{k-1}}{\grev{k}-\grev{k-1}} 
     & \knot \in \gintv{k-1}{k} \\
     \dfrac{\grev{k+1}-\knot}{\grev{k+1}-\grev{k}} 
     & \knot \in \gintv{k}{k+1} \\
     0 & \text{otherwise.}
   \end{cases}
\end{equation*}

The first and second \emph{divided} differences of $b$ are 
\[ 
  \ve[i]{b'} = d \frac{\ve[i]b - \ve[i-1]b}{t_{i+d}-t_i}
  \qquad \ve[i]{b''} = (d-1)
  \frac{\ve[i]{b'}-\ve[i-1]{b'}}{t_{i+d-1}-t_i}. 
\]
The $\ve[i]{b'}$ are the control points of the first derivative $b'$ of $b$
in the \Bspline basis $\bspl[d-1]{i}$.

\section{Envelopes for splines}
\label{sec:uni:splenv}
We construct piecewise linear envelopes for splines over a given knot
sequence \knotseq by comparing a spline $b$ to its control polygon $Lb$,
yielding envelopes that are offsets of the control polygon $Lb$. In the
notation developed in Chapter~\ref{chp:bound}, we have
$\spc{B}=\spansp{\bspl{k}}$ and $\spc{H}=\spansp{H_k}$. By the linear
precision of the \Bspline representation, the space $\spc{B}\cap\spc{H}$
consists of all linear functions and the operator $L$ defined in the
previous section leaves $\spc{H}\cap\spc{B}$ pointwise fixed.

\begin{figure}[t]
  \begin{center}
    \includegraphics[width=.8\linewidth]{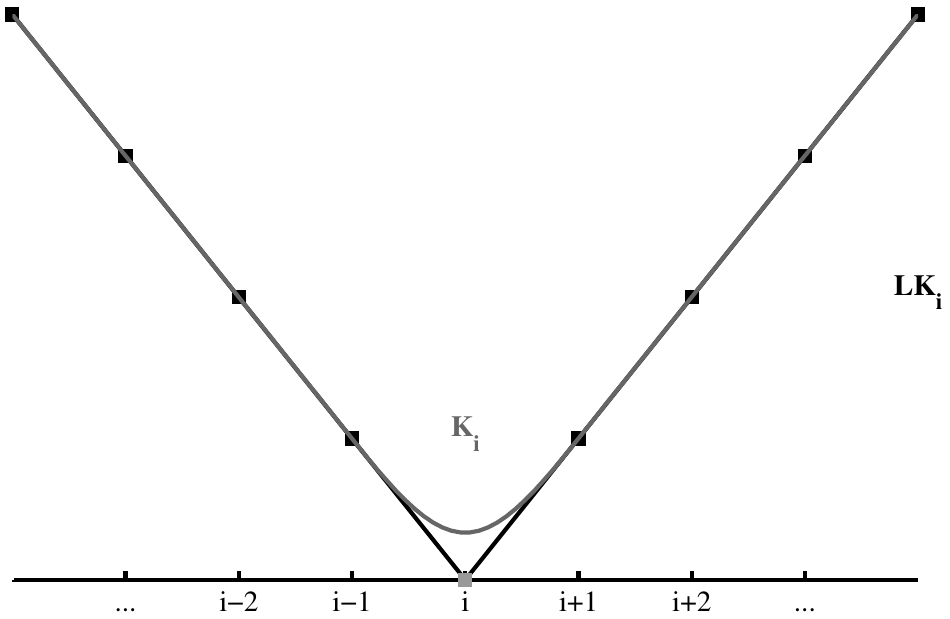}
    \caption[Antidifference function for uniform cubic splines]{A function
      $\protect\ad[i]$ for uniform cubic splines over the knot sequence
      $\knot_i = i$. Outside of the interval $[i-1, i+1]$, $\protect\ad[i]$
      coincides with its control polygon $L\protect\ad[i]$.}
    \label{fig:spline:ad}
  \end{center}
\end{figure}

The difference operators $\di$ need to annihilate all linear functions. We
define $\di$ as the \emph{centered} second differences of $b$,
\begin{equation*}
  \di[i]b = \ve[i+1]{b'} - \ve[i]{b'}.
\end{equation*}
Only the control points $\ve[i-1]b$, $\ve[i]b$, and $\ve[i+1]b$ influence
$\di[i]$. The functions $\ad$ that fulfill $\di\ad=I$ have the \Bspline
representation $\ad[i] = \sum_{j\in\ganze} \ad[i,j] \bspl{j}$ with the
\Bspline coefficients
\begin{equation}
  \label{eq:spl:antidiff}
  \ad[i,j] = \frac{1}{2} \abs{\grev{j}-\grev{i}}.
\end{equation}

The functions $\ad[i]$ are nonnegative since their control polygons are
nonnegative and convex since their control polygons are convex.

With these definitions, Theorem~\vref{thm:frm:bastrans} applies and the
difference between a spline $b$ and its control polygon $Lb$ can be written
as
\begin{equation*}
  (E-L) b = (E-L)\ad\di b \qquad \text{for all } b\in\spansp{\bspl{i}}
\end{equation*}

Piecewise linear estimates $\lbnd{\ad}$ and $\ubnd{\ad}$ on $(E-L)\ad$ can be
easily obtained from the nonnegativity and convexity of the functions $\ad$:
from below, $(E-L)\ad$ is bounded by zero, and from above by the piecewise
linear interpolant of the values $(E-L)\ad(\grev{k})$, i.e.,
\begin{equation*}
  \lbnd{\ad[i]} = 0 \qquad \ubnd{\ad[i]} = \sum_{k\in\ganze}
  \ve[i,k]v\,\hatf[k]
\end{equation*}
where $\ve[i,k]v = (E-L)\ad[i](\grev{k})$ are constants that only depend on
the knot sequence \knotseq and the degree $d$ of the \Bspline basis. With
these definitions and by Theorem~\vref{thm:frm:rsbound}, we have the
following theorem.
\begin{theorem}
  \label{thm:spl:rsbound}
  Let $b$ be a spline of degree $d$ over the knot sequence \knotseq, $\di$
  the centered second differences, and $\ve[i,k]v =
  (E-L)\ad[i](\grev{k})$. The distance between $b$ and its control polygon
  $Lb$ is bounded by
  \begin{gather}
    \label{eq:spl:rsbound}
    \ldiff[\di]{b} v \hatf \leq (E-L)b \leq \udiff[\di]{b} v \hatf \\
    \intertext{or, more detailed,}
    \sum_{i\in\ganze} \ldiff[{\di[i]}]{b} \sum_{k\in\ganze} \ve[i,k]v 
    \hatf[k] \leq (E-L) b \leq \sum_{i\in\ganze} \udiff[{\di[i]}]{b}
    \sum_{k\in\ganze} \ve[i,k]v  \,\hatf[k].
  \end{gather}
\end{theorem}

\subsection{Implementation}
Figure~\ref{fig:spline:ad} suggests that, for any fixed $i$, $\ad[i]$ and
$\ve[i]{L\ad}$ are identical outside a small intervall around $\grev{i}$.
This is true because of the linear precision of the \Bspline representation
and because of the local support of \Bsplines. For a practical
implementation, it is imperative to determine exactly the intervals over
which the $(E-L)\ad[i]$ are nonzero and which constants $\ve[i,k]v$ are
therefore nonzero.

In evaluating the sums in equation~\eqref{eq:spl:rsbound} it suffices to
take the inner sums over all $k\in\bsupp(i)$ with
\begin{equation}
  \label{eq:def:bsupp}
  \bsupp(i) = \setwith{k}{ (E-L)\ve[i]\ad(\grev{k}) > 0}.
\end{equation}

Since, for a fixed $\grev{k}$, $\ve[i]\ad(\grev{k})$ and
$L\ad[i](\grev{k})$ coincide whenever the control points $\ve[i,j]\ad$
that influence $\ve[i]\ad$ at $\grev{k}$ lie on a straight line,
$(E-L)\ve[i]\ad(\grev{k})$ can only be nonzero if $\grev{k}$ is in the
intersections of the support of $\bspl{i-1}$ and $\bspl{i+1}$.  Since a
\Bspline basis function $\bspl{j}$ is nonzero only on the interval
$(\knot_j, \knot_{j+d+1})$, the constants $\ve[i,k]v$ can therefore be only
nonzero for $\grev{k}\in (\knot_{i+1}, \knot_{i+d})$. The set $\bsupp(i)$ is
therefore 
\begin{equation*}
  \bsupp(i) = \setwith{k}{ \knot_{i+1} < \grev{k} < \knot_{i+d} }. 
\end{equation*}
Conversely, the sets $\bsuppg(k)$,
\begin{equation*}
  \bsuppg(k) = \setwith{i}{ k\in\bsupp(i) } = \setwith{i}{ \knot_{i+1} <
  \grev{k} < \knot_{i+d} },
\end{equation*}
contains all indices $i$ for which $\di[i]b$ influences the bound from
Theorem~\ref{thm:spl:rsbound} at $\grev{k}$. $\bsuppg(k)$ contains at most
$d-1$ elements. We can therefore compute the bound from
Theorem~\ref{thm:spl:rsbound} as
\begin{equation*}
    \sum_{i\in\ganze} \ldiff[{\di[i]}]{b} \sum_{k\in\bsupp(i)} \ve[i,k]v 
    \hatf[k] \leq (E-L) b \leq \sum_{i\in\ganze} \udiff[{\di[i]}]{b}
    \sum_{k\in\bsupp(i)} \ve[i,k]v  \,\hatf[k]
\end{equation*}
or as
\begin{equation}
  \label{eq:spl:bound:bygrev}
  \sum_{k\in\ganze} \hatf[k] \sum_{i\in\bsuppg(k)}  \ldiff[{\di[i]}]{b}
    \ve[i,k]v  \leq (E-L) b \leq \sum_{k\in\ganze} \hatf[k]
    \sum_{i\in\bsuppg(k)}  \udiff[{\di[i]}]{b} \ve[i,k]v.
\end{equation}

For an efficient implementation, we use the second formulation and
precompute the $\bsuppg(\cdot)$ and the $\ve[i,k]v$ for
$i\in\bsuppg(k)$.  Computing the lower and upper envelope from
Theorem~\ref{thm:spl:rsbound} for any $b$ over the fixed knot sequence
\knotseq then only requires computing one second difference and one scalar
product with $d-1$ terms for each Greville abscissa~$\grev{k}$.

\begin{example}
  For Bernstein polynomials of degree $d$, the knots are $\knot_i =
  \P{i>d}$, $i=0,\dots,2d-1$. The Greville abscissae are $\grev{k} = k/d$,
  so that
  \begin{equation*}
    \bsupp(i) = \begin{cases}
      \{1,\dots,d-1\} & 1\leq i \leq d-1 \\
      \emptyset & \text{otherwise.}
    \end{cases}
  \end{equation*}
\end{example}

\subsection{Sharpness and convergence} 
The envelope from Theorem~\ref{thm:spl:rsbound} is sharp in the sense that
the upper (lower) part of the envelope \emph{equals} $b$ at $\grev{k}$ if
$\di[i] b \geq 0$ ($\di[i] b \leq 0$) for all $i\in\bsuppg(k)$ since the
$\ubnd{\ad[i]}$ are piecewise linear interpolants of $(E-L)\ad[i]$. This
is the case if the whole polynomial piece of $b$ on which $b(\grev{k})$
lies is convex (concave). In particular, the envelope is sharp for splines
of degree 2 since $\bsuppg(k) = \{ k \}$ contains only one element.

Sharpness implies that, under subdivison, the width of the envelope shrinks
qua\-dratically in the distance of the knots: since the envelope consists of
linear pieces, the maximum width is attained at the break points.  Since a
spline has only finitely many inflection points almost all pieces generated
by subdivision are either concave or convex for which the width of the
envelope equals the distance of the spline to the control polygon which is
known to decrease quadratically~\cite{cohen:85,dahmen:86, reif:99}. This
ensures that the envelopes are suitable for use in root finding algorithms
that refine root enclosures through adaptive refinement of the control
polygon. 

\section{\Holder envelopes}
The envelope in Theorem~\ref{thm:spl:rsbound} requires the evaluation of
$d-1$ values $\ve[i,k]v$ at each Greville abscissa $\grev{k}$ in the
precomputation phase. We can reduce the computational cost to just one
evaluation per Greville abscissa by subsuming the values of the
$\ve[\anyind,k]v$ into one spline $z$ and estimating its values. The
resulting envelopes, though very simple to compute, are in general
considerably larger than the ones from Theorem~\ref{thm:spl:rsbound}.

\begin{lemma}
  \label{lem:spl:sumK}
  Let $t\in[\knot_l, \knot_{l+1})$. Then
  \begin{equation*}
    \sum_i (E-L) \ve[i]\ad(t) = (E-L) \splz[m]{t}
  \end{equation*}
  with
  \begin{equation}
    \label{eq:spl:defz}
    \splz[m]{t} = \sum_j \left( j\grev{j} + \sum_{i=j}^m \grev{i} \right )
    \bspl{j}     \qquad \text{for any } m \geq l-1.
  \end{equation}
  $\splz[m]@$ is strictly convex and $(E-L)\splz[m]@\geq 0$.
\end{lemma}
\begin{proof}
  For brevity, we suppress the argument $\knot$. $\ve[i]\ad$ can only be
  nonzero at $t$ if $l-d<i<l$. Therefore, by~\eqref{eq:spl:antidiff},
  \begin{align*}
    \sum_i (E-L) \ve[i]\ad &= (E-L) \sum_{i=l-d+1}^{l-1} \ve[i]\ad 
    = \frac{1}{2} (E-L) \sum_{i=l-d+1}^{l-1} \sum_{j=l-d}^l
    \abs{\grev{i}-\grev{j}} \bspl{j}, \\
    \intertext{since $(E-L)b=0$ for any linear function $b$, this equals}
    &= \frac{1}{2} (E-L) \sum_{j=l-d}^l \left[
    \sum_{i=l-d+1}^{l-1} \abs{\grev{i} - \grev{j}} + \sum_{i=l-d+1}^{l-1}
    (\grev{i}-\grev{j}) \right] \bspl{j} \\
     &= \frac{1}{2} (E-L) \sum_{j=l-d}^l \left[ \sum_{i=j}^{l-1} 2
    (\grev{i}-\grev{j}) \right] \bspl{j} \\
    &= (E-L) \sum_{j=l-d}^l \left[ (j-l) \grev{j} + \sum_{i=j}^{l-1} \grev{i}
    \right] \bspl{j}, \\
    \intertext{which equals, again because $E-L$ annihilates linear functions,}
    &= (E-L) \sum_{j=l-d}^l \left[ j \grev{j} + \sum_{i=j}^{l-1} \grev{i}
    \right] \bspl{j}. 
  \end{align*}
  By the locality of the \Bspline-basis $\bspl{j}$, we can extend the range
  of summation in the outer sum to all $j$. The upper limit $l-1$ in the
  inner summation can be raised to an arbitrary integer $m\geq l-1$ since
  $E-L$ annihilates linear functions.
  
  It is easy to check that the \Bspline coefficients $\ve[j]{z''}$ of the
  second derivative of $z$ are positive. This implies, by the convex hull
  property of the \Bspline representation, that $(E-L)\splz[m]{t} \geq 0$.
\end{proof}

\begin{figure}[t]
  \begin{center}
    \includegraphics[width=.83\linewidth]{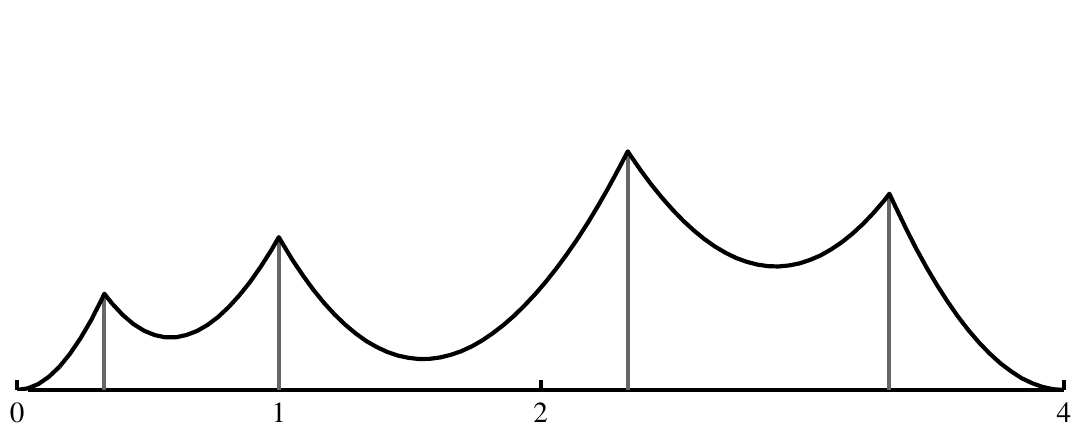}
    \caption[Sum of antidifference functions for a cubic spline basis]{The
      function $z$ defined in Equation~\ref{eq:spl:defz}
      \vpageref{eq:spl:defz} for cubic splines over the knot sequence
      $(0,0,0,0,1,2,4,4,4,4)$. The grey lines indicate the position of the
      Greville abscissae. Knots are shown as ticks on the x--axis. The
      values of $z$ range from $0$ to $0.26$.}
    \label{fig:zeta2}
  \end{center}
\end{figure}

\begin{theorem}
  \label{thm:spl:hoelder}
  The difference between the spline $b$ and its B--spline control polygon
  $Lb$ over the interval $\gintv{k}{k+1}$ is bounded by
  \begin{equation}
    \label{eq:spl:hoelder:local}
    \abs{(E-L)b} \leq \dnorm \, (E-L)\splz[k+d]@.
  \end{equation}
  where $\dnorm(t) = \max \setwith{\abs{\di[i] b}}{l-d < i < l \text{ and
  } \knot\in[\knot_l,\knot_{l+1})}$.
\end{theorem}

\begin{proof}
Using Theorem~\vref{thm:frm:holder} with $p=1$ and $q=\infty$, we have
\begin{equation*}
  \abs{(E-L)b} \leq \norm{(E-L)\ad}_1 \, \norm{\di b}_\infty.
\end{equation*}
According to Lemma~\ref{lem:spl:sumK}, $\norm{(E-L)\ad(\knot)}_1 =
\splz[k+d]{\knot}$ for any $\knot\in\gintv{k}{k+1}$. The computation of
$\norm{\di b}_\infty$ need only extend over the elements $\di[i]b$ of $\di b$
for which $(E-L)\ve[i]\ad\neq 0$.
\end{proof}

\begin{detail}
\begin{figure}[t]
  \begin{center}
    \includegraphics[width=.83\linewidth]{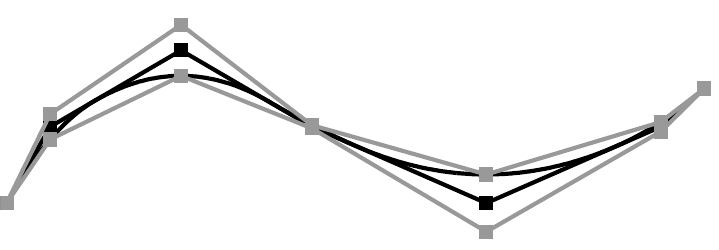}
    \caption[A quadratic spline and its \Holder envelope]{A quadratic
      spline and its envelope according to Corollary~\ref{cor:spl:hoelder}.
      The knot sequence is $(0, 0, 0, 1, 3, 4, 7, 8, 8, 8)$ and the control
      points are $(0, 2, 4, 2, 0, 2, 3 )$.}
    \label{fig:bound:cheap1}
  \end{center}
\end{figure}
\end{detail}

\begin{corollary}
  \label{cor:spl:hoelder}
The difference between $b$ and its control polygon $Lb$ is bounded by
\begin{equation*}
  \abs{(E-L)b} \leq \sum_k \dnorm(\grev{k}) \, \ve[k]\zeta \hatf[k] 
  \end{equation*}
  where $\ve[k]\zeta = (E-L)\splz[k+d]{\grev{k}}.$
\end{corollary}
\begin{proof}
  This is an easy consequence of Theorem~\ref{thm:spl:hoelder} and the fact
  that $\splz{\noarg}$ is convex.
\end{proof}

\begin{figure}[t]
  \begin{center}
    \includegraphics[width=.83\linewidth]{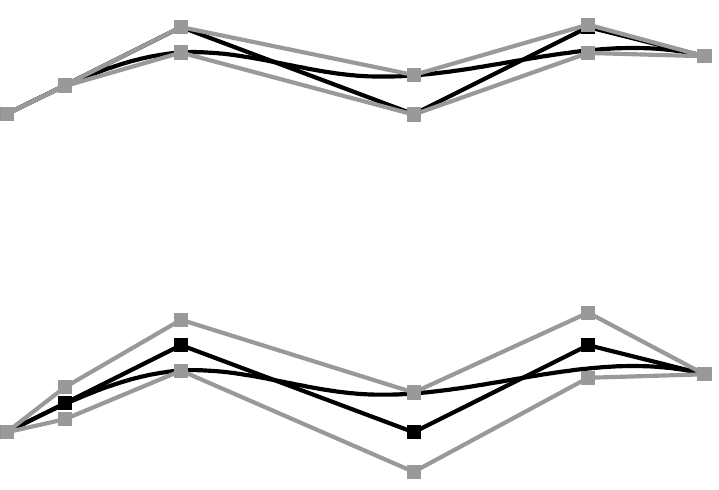}
  \end{center}
  \caption[Comparison of range estimation and \Holder envelope for a cubic
  spline]{A cubic spline and its envelope according to
    Theorem~\ref{thm:spl:rsbound} \emph{(top)} and
    Corollary~\ref{cor:spl:hoelder} \emph{(bottom)} over the knot sequence
    $(0, 0, 0, 0, 1, 2, 4, 4, 4, 4)$ with control points $(0, 1, 3, 0, 3,
    2)$.}
  \label{fig:bound:exp2}
\end{figure}

\newcommand{\dnormq}{\overline{\dnorm}}
\newcommand{\diffq}{\overline{\di}}
\newcommand{\adq}{\overline{\ad}}
\newcommand{\splzqsym}{\bar{z}}
\newcommand{\splzq}[2][m]{\splzqsym^{#1}\ifx#2\noarg\else({#2})\fi}

\subsection{Bounding with a quadratic spline}
The same considerations as in Theorem~\ref{thm:spl:hoelder} but with
divided instead of centered second differences yield a quadratic bounding
spline.

\begin{corollary}
  \label{cor:spl:hoelder:quad}
  The difference between the spline $b$ and its control polygon $Lb$
  over the interval $\gintv{k}{k+1}$ is bounded by 
  \begin{equation*}
    \abs{(E-L)b} \leq \dnormq(t) \splzq[k+d]@
  \end{equation*}
  where $\dnormq(t) = \max \setwith{\abs{b_i''}}{l-d < i < l \text{ and }
    \knot\in[\knot_l,\knot_{l+1})}$. The function $\splzqsym = \sum
    \ve[j]\splzqsym \bspl{j}$ is a quadratic spline with $\splzqsym''=1$.
\end{corollary}

\begin{proof}
Using divided second differences $\diffq$,
\begin{equation*}
  \ve[i]{\diffq}b = b_i'' = \frac{d-1}{t_{i+d-1}-t_{i}}\di[i-1],   
\end{equation*}
a solution $\adq$ to $\diffq\: \adq = I$ is given by the functions
$\ve[i]\adq$ with
\begin{equation*}
  \ve[i]\adq = \frac{t_{i+d-1}-t_i}{d-1} \ad[i-1] = \sum_j \frac{1}{2}
  \frac{t_{i+d-1} - t_i}{d-1} \abs{\grev{i-1}-\grev{j}} \, \bspl{j}.
\end{equation*}
In analogy to the proof of Theorem~\ref{thm:spl:hoelder} we find that the
function $\splzq[m]@ = \sum_i (E-L) \ve[i]\adq$ is given by
\begin{equation*}
  \splzq[m]@ = \sum_j \sum_{i=j}^m \frac{t_{i+d} - t_{i+1}}{d-1}
  \abs{\grev{i}-\grev{j}} \, \bspl{j}.
\end{equation*}
It is now easy to verify that the \Bspline coefficients of the second
derivative of $\splzq[m]@$ are equal to $1$ so that $\splzqsym''=1$.
\end{proof}

\subsection{Implementation}
\label{sec:algorithm}

In practice, the knot sequence $\knotseq$ is finite, $\knotseq =
(t_0,\dots,t_{m+d})$.  The envelope from Corollary~\ref{cor:spl:hoelder}
requires $\dnorm(\grev{k})$ and $z(\grev{k})$ for the Greville abscissae
$\grev{0},\dots,\grev{m}$.

For finite knot sequences, we only need to compute the spline $\splz[m]@$
for envelopes over all the $\gintv{k}{k+1}$. The \Bspline coefficients
$\ve[j]{\splz[m]@}$ can be computed from the iteration
\begin{align*}
  \ve[j]{\splz[m]@} &= (m+1) \, \grev{m} \\
  \ve[j]{\splz[m]@} &= \ve[j+1]{\splz[m]@} - \frac{j+1}{d} ( t_{j+d+1} -
  t_{j+1} ) \quad \text{for } j=m-1 \dots 0.
\end{align*}
While $\dnorm(\grev{k})$ depends on the control points $b_i$, the
underlying index sets do not and need only be updated when the knot
sequence is changed.

An efficient implementation of the bound of Corollary~\ref{cor:spl:hoelder}
stores the values $\grev{k}$, $z(\grev{k})$, and the index sets used to
compute $\dnorm(\grev{k})$ together with the knot sequence, so that only
second differences and their maximum $\dnorm(\grev{k})$ need to be recomputed
whenever the control points of a spline change.

\subsection{Sharpness}
The H\"{o}lder inequality, which is the only inequality used to proof
Theorem~\vref{thm:spl:hoelder}, becomes an equality when all the second
differences $\di[i]$ used to compute $\dnorm(t)$ are equal.  The splines
with this property are the linear polynomials and $\splzsym$.  Similarly,
the bound from Corollary~\ref{cor:spl:hoelder:quad} is sharp for 
the linear polynomials and $\splzqsym$, and therefore for all quadratic
polynomials.

\begin{detail}
\begin{figure}[t]
  \begin{center}
    \includegraphics[width=.83\linewidth]{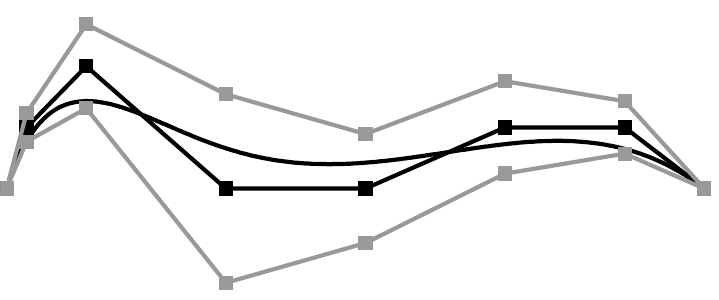}
  \end{center}
  \caption[The \Holder envelope of a quintic spline]{A quintic spline. The
    knots are at $(0, 1, 3, 7)$ and the control points are $(0, 1, 2, 0, 0,
    1, 1, 0)$. The first and last knot have multiplicity $6$.  The spline
    and its control polygon are shown in black.  The envelope according to
    Corollary~\ref{cor:spl:hoelder} is shown in grey.}
  \label{fig:bound:cheap3}
\end{figure}
\end{detail}

\section{A bound for Bernstein polynomials}
\label{sec:spl:bernstein}
The B--splines $\bspl{j}$ of degree $d$ over the knot sequence $\knotseq$
with $\knot_i = \P{i>d}$, $i=0,\dots,2d-1$ are called the Bernstein
polynomials $\bern{j}$ of degree $d$. An explicit bound for the Bernstein
polynomials was already given in~\cite[Theorem 3.1]{nairn:99}; we give an
alternate proof for this theorem, showing how it can be derived from the
more general exposition in this chapter.

For Bernstein polynomials, the Greville abscissae are $\grev{i} = i/d$ and
the coefficients~$\ve[j]{\splz[m]@}$, $m=2d-1$ are
\[
  \ve[j]{\splz[m]@} = \frac{j(j+1)}{2d} + 2d-1 =
  \frac{1}{d}\binom{j}{2} + \frac{j}{d} +2d-1.
\]
Thus,
\begin{equation*}
  \splz[m]{t} = \frac{d-1}{2} t^2  + t + 2d-1
\end{equation*}
and
\begin{equation*}
  (E-L)\splz[m]{\grev{k}} = \frac{k(d-k)}{2d^2}.
\end{equation*}
The maximal value
$(E-L)\splz[m]{\grev{k}}$ over all $k$ is taken on for $k=\floor{d/2}$ and
the main theorem from~\cite{nairn:99} follows as a special case of
Theorem~\ref{thm:spl:hoelder}:
\begin{theorem}[{\cite[Theorem 3.1]{nairn:99}}]
  Let $b = \sum_{i=0}^d b_i \bern{i}$ be a polynomial of degree $d$ in
  Bernstein--\Bezier form. The distance between $b$ and its control polygon
  $Lb$ is uniformly bounded by
  \begin{equation*}
    \abs{(E-L)b} \leq \frac{\floor{d/2}\ceil{d/2}}{2d}
    \,\max_{i=1}^{d-1} \abs{b_{i-1}-2b_i+b_{i+1}}.
  \end{equation*}
\end{theorem}

\begin{figure}[p]
  \begin{center}
    \includegraphics[width=.9\linewidth]{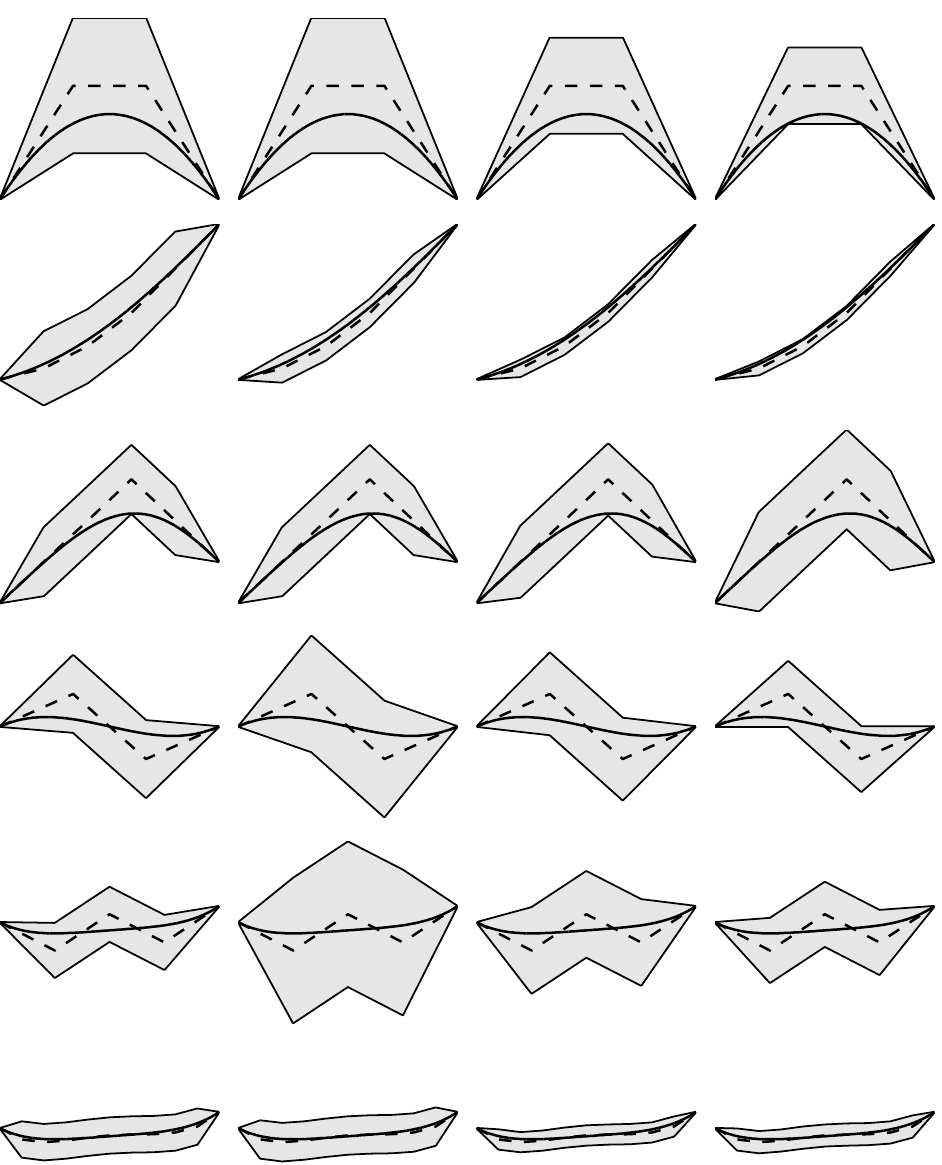}
  \end{center}
  \caption[Bernstein polynomials and envelopes I]{Bernstein polynomials and
    envelopes: the control polygon is dashed, bounding regions are shaded.
    Control polygons from top to bottom: (1) $[0\;1\;1\;0]$, (2)
    $[0\;1\;3\;6\;10\;14]$, (3) $[0\;1\;2\;3\;2\;1]$, (4) $[0\;1\;-1\;0]$,
    (5) $[0\;-7\;2\;-5\;4]$, (6) the same polynomial raised to degree 10.
    Bounds from left to right: all bounds compare to the control polygon,
    with $D$ second differences, except for (a), which uses first
    differences. Types of bounds: (a) $(H_1)$, (b) $(H_\infty)$, (c)
    $(H_2)$, (d) $(H_1)$.}
  \label{fig:spl:illu1}
\end{figure}

\begin{figure}[p]
  \begin{center}
    \includegraphics[width=.9\linewidth]{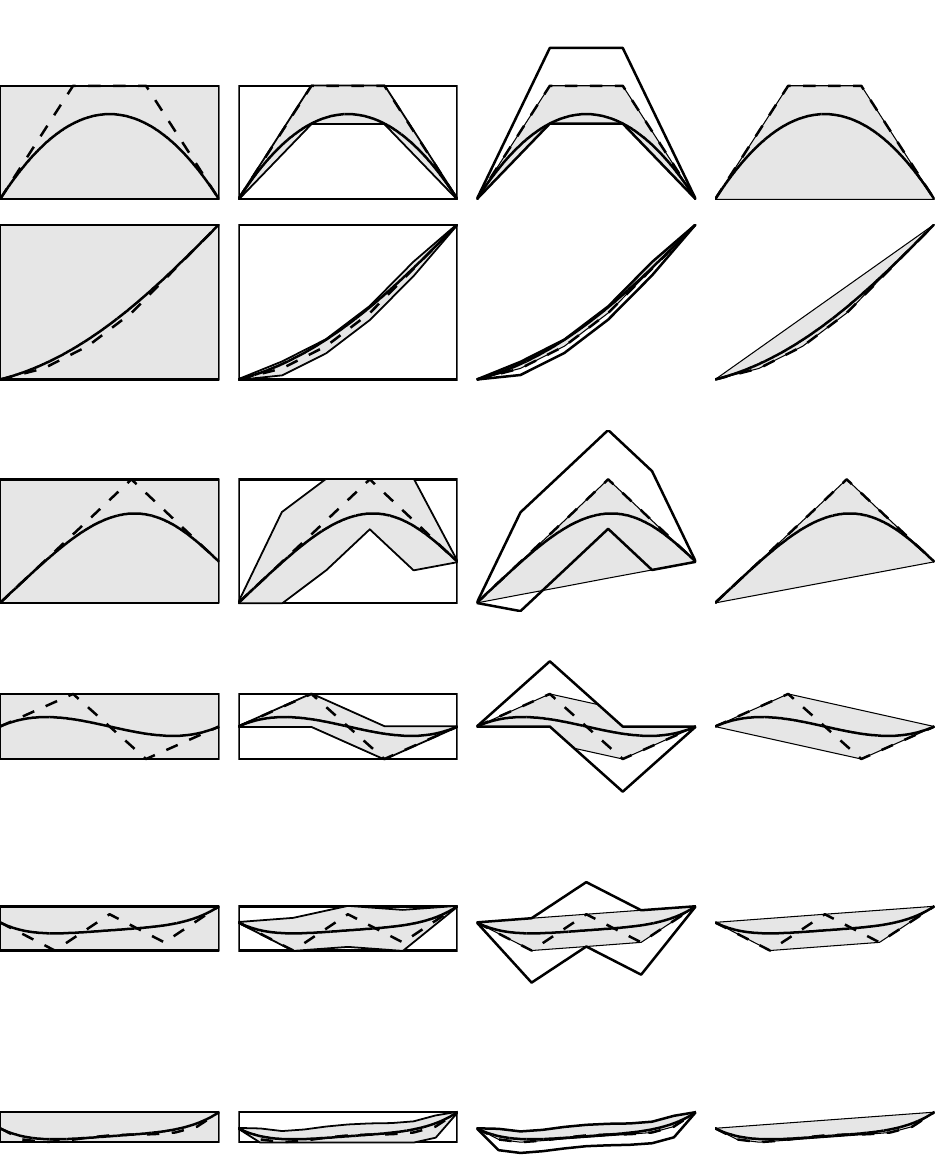}
  \end{center}
  \caption[Bernstein polynomials and envelopes II]{Bernstein polynomials
    and envelopes: the control polygon is dashed, bounding regions are
    shaded. Comparison of min--max envelope and convex hull to the $(H_1)$
    bound for $D$ second differences of the control points.  From top to
    bottom: functions as in Figure~\ref{fig:spl:illu1}.  From left to right:
    (a) Min--max bound on the Bernstein basis functions, (b) the $(H_1)$
    bound clipped against (a), (c) the $(H_1)$ bound clipped against (d),
    (d) the convex hull of the control points.}
  \label{fig:spl:illu2}
\end{figure}

This bound decreases by a factor of 4 under subdivision
at~$1/2$~\cite[Lemma 6.1]{nairn:99}. Figures~\vref{fig:spl:illu1}
and~\vref{fig:spl:illu2} compare the convex hull, the min--max envelope and
various \Holder bounds and show the effect of subdivision and refinement on
the envelopes.

\section{A bound for uniform splines}
A spline is \emph{uniform} if the knots are equidistant. Without loss of
generality, we choose $t_k = k$. The uniform B--spline basis functions
$\bspl{j}$ are shifts of one another and we define $\bspl{} = \bspl{0}$ so
that $\bspl{j}(t) = \bspl{}(t-j)$. The corresponding Greville abscissae are
\begin{equation*}
  \grev{k} = \frac{1}{d} \sum_{i=k+1}^{k+d} i = k + \frac{d+1}{2}
\end{equation*}
and $\splz[m]@$ has the B--spline coefficients
\begin{equation*}
  \ve[j]{\splz[m]@} = j(j+\frac{d+1}{2}) + \sum_{i=j}^m \left(i +
  \frac{d+1}{2}\right) = (m+1)(j + \frac{d+1}{2}) + \binom{j-m}{2}.
\end{equation*}

Equation~\eqref{eq:spl:defz} simplifies for uniform splines to
\begin{equation*}
  \splz[m]@ = \sum_j \left[ (m+1)(j + \frac{d+1}{2}) + \binom{j-m}{2}
  \right] \bspl{j},
\end{equation*}
so that $\splz[m]@$ is a quadratic spline, regardless of the degree of
$b$. Therefore, $(E-L)\splz[k+d]@$ is a quadratic polynomial over the
interval $\gintv{k}{k+1}$ with
\begin{equation*}
 \splz[k+d]{t} = \frac{1}{2} \left(t^2 - (\grev{k}+\grev{k+1})t +
   \left(\frac{\grev{k}+\grev{k+1}}{2}\right)^2 + \frac{d-2}{12} \right).
\end{equation*}
Since $z$ is a positive and convex function, it attains its maximum over
$\gintv{k}{k+1}$ at one of the endpoints of the interval. Its values there
are
\begin{equation*}
  z(\grev{k}) = z(\grev{k+1}) = \dfrac{d+1}{24}.
\end{equation*}
This proves the following simplified version of
Corollary~\ref{cor:spl:hoelder}, which yields a particularly simple \Holder
envelope for uniform spline:  
\begin{corollary}
  \label{cor:spl:uniform:bound}
  Let $b$ be a uniform spline over the knot
  sequence $t_k=k$. The difference
  between $b$ and its control polygon $Lb$ is bounded by
  \begin{equation*}
    \abs{(E-L)b} \leq \frac{d+1}{24} \sum_k \dnorm(\grev{k}) \,\hatf[k].
  \end{equation*}
\end{corollary}

For uniform splines, the computation of $\dnorm(\grev{k})$ simplifies to 
\begin{equation*}
  \dnorm(\grev{k}) = \max \setwith{\di[i]b}{k-\floor{d/2} < i <
  k+\floor{d/2}}. 
\end{equation*}
Since $z(\grev{k})=(d+1)/24$ and $\bsuppg(k)=\{k\}$ for $d=2$ or
$d=3$, the bound from Theorem~\ref{thm:spl:rsbound} in the form of
Equation~\ref{eq:spl:bound:bygrev} reduces for quadratic and 
cubic uniform splines to
\begin{equation}
  \label{eq:uniform:quad:cubic}
  \frac{d+1}{24} \sum_{k\in\ganze} \ldiff[{\di[k]}]{b} \, \hatf[k] \leq (E-L)b
  \leq \frac{d+1}{24} \sum_{k\in\ganze} \udiff[{\di[k]}]{b} \, \hatf[k].
\end{equation}
This implies, in particular, that the above envelope for quadratic and
cubic uniform splines is sharp so that the breaks of the envelope are the
control points and the values of the spline at the Greville abscissae.

\section{Uniform refinement}
\label{sec:spl:uniref}
An important operation on splines is the refinement of the knot sequence, or
knot insertion. Knot insertion changes the representation of the piecewise
polynomial $p$ over the original knot sequence to one over an enlarged knot
sequence.

For uniform splines, we consider the refinement of the knot sequence $t_k =
k$ to the sequence $\hat{t}_k = k/2$. We now have two representations for
$b$,
\[
 b(t) = \sum_k \ve[k]b \bspl{}(t-k) = \sum_k \ve[k]{\hat{b}} \bspl{}(2t-k),
\]
where the new control points $\ve[k]{\hat{b}}$ are linear combinations of the
old control points $\ve[k]b$, given by
\begin{align}
  \label{eq:spl:uniref}
  \ve[2i]{\hat{b}} &= 2^{-d} \sum_{j=0}^{\ceil{d/2}} \binom{d+1}{2j}
 \ve[i-j]b, \\
  \ve[2i+1]{\hat{b}} &= 2^{-d} \sum_{j=0}^{\ceil{d/2}} \binom{d+1}{2j+1}
 \ve[i-j]b. 
\end{align}

\begin{figure}[ht]
  \begin{center}
    \includegraphics[width=.83\linewidth]{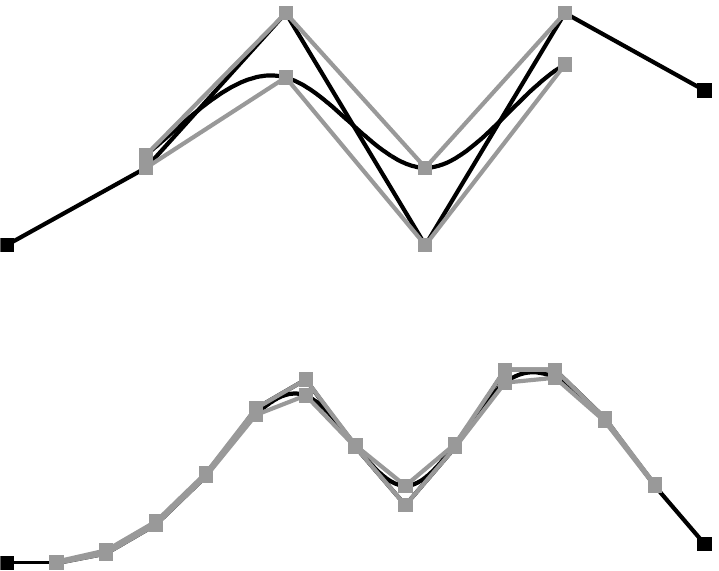}
  \end{center}
  \caption[Refinement of the range estimation envelope of a uniform cubic
  spline]{A uniform cubic spline with control points $(0, 1, 3, 0, 3, 2)$.
    Shown are the envelope according to
    equation~\eqref{eq:uniform:quad:cubic} \emph{(top)} and the envelope
    after one step of uniform refinement \emph{(bottom)}.}
  \label{fig:bound:uniform1}
\end{figure}

Since $b_i'' = \di[i-1]b$, we can use the B--spline representation of
$b''$ together with equation~\eqref{eq:spl:uniref} to relate the centered
second differences of the new control polygon to those of the old control
polygon as
\begin{equation*}
  2^d \di[2i]\hat{b} = \sum_j \binom{d-1}{2j-1} \di[i-j]b \qquad
  2^d \di[2i+1]\hat{b} = \sum_j \binom{d-1}{2j} \di[i-j]b.
\end{equation*}
The equality $\sum_j \binom{d-1}{j} = 2^{d-1}$ and the symmetry of the
binomial coefficients imply
\begin{equation*}
  \sum_j \binom{d-1}{2j} = \sum_j \binom{d-1}{2j-1} = 2^{d-2},
\end{equation*}
so that
\begin{equation*}
  \max_i{\abs{\di[i] \hat{b}}} \leq \frac{1}{4} \max_i{\abs{\di[i]b}}.
\end{equation*}
This ensures that the bound from Corollary~\ref{cor:spl:uniform:bound}
converges quadratically to zero under repeated uniform refinement.
Figure~\ref{fig:bound:uniform1} illustrates this for a cubic uniform
spline.

\begin{detail}
\begin{figure}[ht]
  \begin{center}
    \includegraphics[width=.83\linewidth]{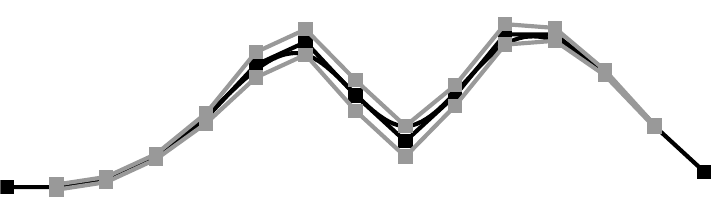}
  \end{center}
  \caption[Range estimation envelope of a uniform cubic spline after one
  step of refinement]{The uniform cubic spline from
    Figure~\ref{fig:bound:uniform1} after one step of uniform refinement.}
  \label{fig:bound:uniform2}
\end{figure}
\end{detail}

\begin{example}
  For quadratic splines, uniform refinement is called Chaikin's algorithm
  and
  \begin{equation*}
    \ve[2i]{\hat{b}} = 2^{-2} (3\ve[i-1]b+\ve[i]b), \qquad
    \ve[2i+1]{\hat{b}} = 2^{-2} (\ve[i-1]b + 3 \ve[i]b).
  \end{equation*}
  This yields 
  \begin{equation*}
    \di[2i]\hat{b} = \di[2i-1]\hat{b} = \frac{1}{4}\di[i-1]b.  
  \end{equation*}
  Since every second difference decreases by a factor of
  four, subsequent envelopes are contained in one another.

  Similarly, for cubic splines we have
  \begin{equation*}
    \ve[2i]{\hat{b}} = 2^{-3} ( \ve[i-2]b+ 6 \ve[i-1]b + \ve[i]b), \qquad
    \ve[2i+1]{\hat{b}} = 2^{-3} (4 \ve[i-1]b + 4 \ve[i]b).
  \end{equation*}
  and therefore 
  \begin{equation*}
    \di[2i]\hat{b} = \frac{1}{4} \di[i-1]b,
    \qquad \di[2i+1]\hat{b} = \frac{1}{8} (\di[i-1] b + \di[i]b).  
  \end{equation*}
\end{example}


\section{Cubic interpolatory subdivision}
\label{sec:csi:def}

\begin{detail}
\begin{figure}[ht]
  \begin{center}
    \includegraphics[width=.83\linewidth]{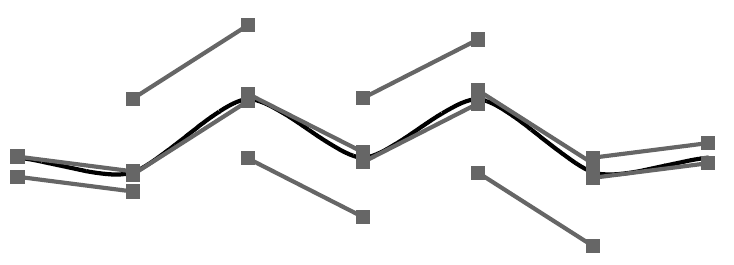}
  \end{center}
  \caption{The same function as in Figure~\ref{fig:cubi:fine} with the
    envelope according to~\cite{kobbelt:98b}. The envelope is discontinuous
    since joining the pieces to form a continuous envelope would enlarge it
    even further.}
  \label{fig:cubi:leif}
\end{figure}

\begin{figure}[ht]
  \begin{center}
    \includegraphics[width=.83\linewidth]{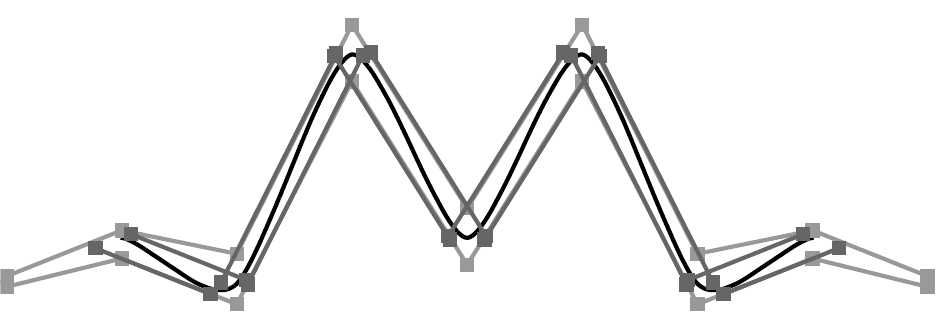}
  \end{center}
  \caption{The same function as in Figure~\ref{fig:cubi:fine}, the
    oriented envelope {\em (dark grey)} according to~\cite{kobbelt:98b} and
    the envelope of type~\eqref{eq:frm:rsbound} {\em (light grey)}. Even
    though the oriented envelope is more expensive to compute, it is hardly
    better than the envelope according to Section~\ref{sec:csi:lin}.}
  \label{fig:cubi:comp}
\end{figure}
\end{detail}

In cubic interpolatory subdivision~\cite{dubuc:86}, functions $b$ are
defined as the limit of a subdivision process. One subdivision step refines
a control polygon $b$ with breaks at all $i\in\ganze$, to one with twice as
many control points $\hat{b}$ with breaks at $i\in\ganze/2$. It is
interpolatory, since old control points are copied through the rule
$\ve[2i]{\hat{b}} = \ve[i]b$ and cubic since the remaining new control
points $\ve[2i+1]{\hat{b}}$ are obtained by evaluating the cubic
interpolant $q_i$ of $\ve[i-1]b, \ve[i]b, \ve[i+1]b, \ve[i+2]b$ with
ordinates $-3, -1, 1, 3$ at $0$, $\ve[2i+1]{\hat{b}} = q_i(0)$. The limit
function obtained by this process is $\contfuncs{1}$.

\begin{figure}[hb]
  \begin{center}
    \includegraphics[width=.83\linewidth]{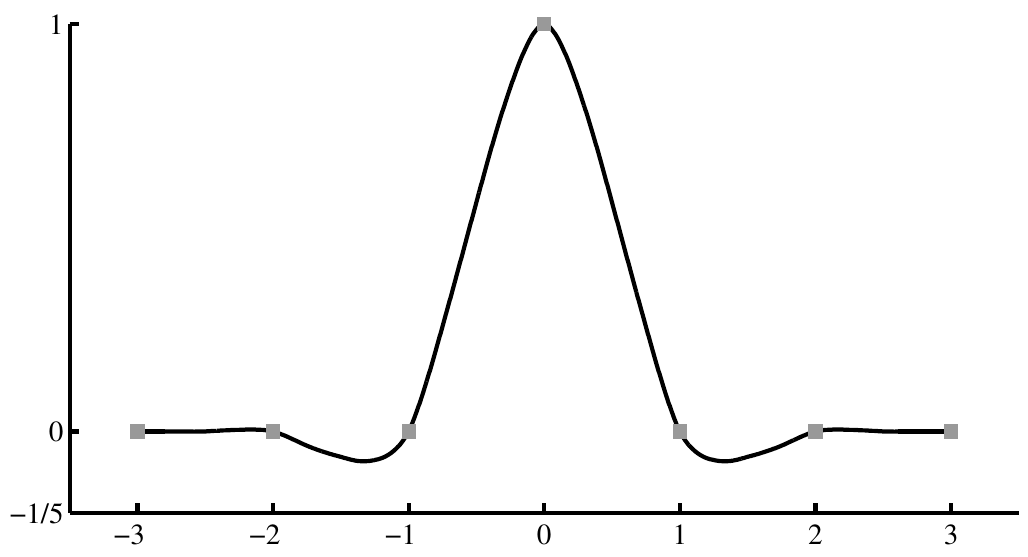}
  \end{center}
  \caption{The basis function $\csi[0]$ of cubic interpolatory
    subdivision.}
  \label{fig:csi:basis}
\end{figure}

This scheme differs significantly from the polynomial spline
bases since the basis functions $\csi[j]$ for this scheme have no known
closed--form representation. Figure~\ref{fig:csi:basis} shows the basis
function $\csi[0]$ obtained from subdividing the control polygon $b$ with
$\ve[i]b = \P{i=0}$. $\csi[0]$ is nonzero only on the interval $[-3,3]$.
Because of the uniformity of the subdivision scheme, all basis functions
$\csi[i]$ are shifts of each other, $\csi[i](t) = \csi[0](t-i)$.  The space
$\spc{B}$ is the space of all functions obtainable by cubic interpolatory
subdivision; it is spanned by the functions $\csi[i]$ which also form a
basis of $\spc{B}$.

The scheme possesses \emph{cubic precision} by construction, i.e., if the
input polygon lies on a cubic polynomial $p$, the limit function is that
cubic polynomial $p$.

Cubic interpolatory subdivision does not possess the convex hull property
since the basis functions take on negative values (cf.
Figure~\ref{fig:csi:basis}). Therefore, there is no convex hull bound. The
only published bounds that lend themselves easily to constructing envelopes
for this scheme are the piecewise constant bounds in~\cite{kobbelt:98b}.

\begin{figure}[ht]
  \begin{center}
    \includegraphics[width=.83\linewidth]{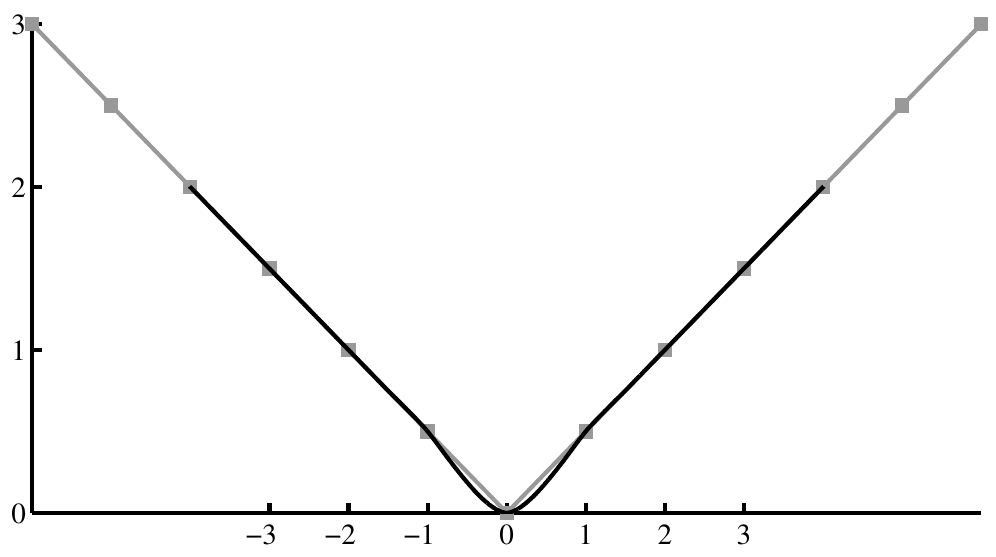}
    \caption[Antidifference function for \CSI]{The antidifference
      $\protect\ad[0]$ with respect to the centered second differences
      $\protect\di[i]$ centered at $0$.}
    \label{fig:csi:linad}
  \end{center}
\end{figure}

\subsection{Linear envelopes and the subdivide--and--bound procedure}
\label{sec:csi:lin}
\label{sec:csi:sbproc}

For a function $b\in\spc{B}$, its control polygon $Lb$ is the piecewise
linear interpolant at the integers,
\begin{equation*}
  Lb = \sum_j \ve[j]b \,\hatf[j] \qquad \text{for } b = \sum_j \ve[j]b
  \,\csi[j]. 
\end{equation*}
The $\hatf[j]$ are the piecewise linear functions with breaks at the
integers for which $\hatf[j](i) = \P{i=j}$ for $i\in\ganze$.

A bound on the difference between $b$ and its control polygon $Lb$ is
obtained by choosing $\di$ as the second difference operator. The $i$--th
component of $\di b$ is $\di[i]b = \ve[i-1]b -2\ve[i]b + \ve[i+1]b$.  The
control polygon of the antidifference $\ad[i]$ corresponding to this
difference is
\begin{equation*}
  \ad[i,j] = \abs{j-i}/2, \qquad \ad[i] = \sum_j \ad[i,j]\csi[j]. 
\end{equation*}
Clearly, $\di\ad = I$ where $I$ is the identity on $\real^\infty$. Because
cubic interpolatory subdivision reproduces linear functions and because of
the size of the support of $\csi[0]$, $(E-L)\ad[0](t)=0$ for all
$t\not\in[-2,2]$.

We compute piecewise linear bounds $\lbnd{\ad}$ and $\ubnd{\ad}$ for $\ad$
using subdivision to iteratively refine a rough estimate to tighter bounds.
Because of the uniformity of cubic interpolatory subdivision, it suffices
to compute bounds on $\ad[0]$ on $[-2,2]$. Bounds on $\ad[i]$ are obtained
as integer shifts of the bounds on $\ad[0]$.

Let $r>0$ be a fixed integer and $\lenv_0$ and $\uenv_0$ be a piecewise
linear envelope of $(E-L)\ve[0]\ad$ over $[-2, 2]$ with breaks at $\{-2,
-1, 0, 1, 2\}$,
\begin{equation*}
  \lenv_0 = \sum_{j=-2}^2 \lenv_0(j) \, \hatf[j], \qquad
  \uenv_0 = \sum_{j=-2}^2 \uenv_0(j) \, \hatf[j].
\end{equation*}
We use this initial envelope to construct a piecewise
linear envelope of the $r$ times subdivided control polygon $c_r$ of
$\ve[0]\ad$ on $[-2, 2]$. The envelope consists of two piecewise linear
functions, $\lenv_r$ and $\uenv_r$, with $\lenv_r \leq (E-L)\ve[0]\ad \leq
\uenv_r$.  The polylines $\lenv_r$ and $\uenv_r$ have their breaks exactly
at the breaks $u_i = i/2^r$, $i=-2^{r+1},\dots,2^{r+1}$ of $c_r$. We
construct an improved upper envelope $\uenv_0'$ from $\uenv_r$ by solving a
linear program with constraints
\begin{equation*}
  \uenv_r(u_i) \leq \uenv_0'(u_i) \quad \text{for each } u_i
\end{equation*}
minimizing the error $\max_i \{ \uenv_0'(u_i) - \uenv_r(u_i) \}$. The
variables of the linear program are the five values $\uenv_0'(j)$,
$j=-2,\dots, 2$. Similarly, an improved lower envelope $\lenv_0'$ is
computed from $\lenv_r$. This process is iterated with $\uenv_0'$ and
$\lenv_0'$ as initial envelopes for $\ve[0]\ad$ until initial and improved
envelopes in an iteration step are within a prespecified tolerance. The
envelopes of $\ve[0]\ad$ can be further improved by repeating the whole
iteration for a larger subdivision level $r$.

\begin{table}[hb]
  \begin{center}
    \caption[Piecewise linear envelopes for \CSI]{Piecewise linear upper
      and lower envelopes of $(E-L)\protect\ad[0]$ over $[-2,2]$. The
      values are directionally truncated to $4$ digits precision.}
    \label{tbl:csi:envval}

    $
    \begin{array}[t]{l|*{5}{r@{.}l}}
      i & \multicolumn{2}{c}{-2} & \multicolumn{2}{c}{-1} &
      \multicolumn{2}{c}{0} &  \multicolumn{2}{c}{1} &
      \multicolumn{2}{c}{2} \\ 
      \hline
      \lenv(i) &   0 & 0 
               &  -0 & 0055
               &  -0 & 1277
               &  -0 & 0055
               &   0 & 0 \\
      \uenv(i) &   0 & 0
               &   0 & 0056
               &   0 & 0001
               &   0 & 0056
               &   0 & 0
    \end{array}
    $
  \end{center}
\end{table}

\begin{figure}[ht]
  \begin{center}
    \includegraphics[width=.83\linewidth]{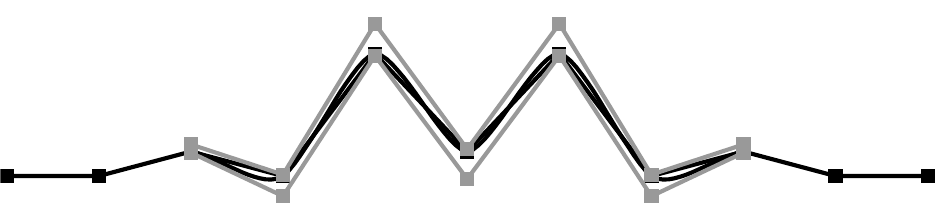}
  \end{center}
  \caption[A \CSI function with piecewise linear envelope]{A cubic
    interpolatory subdivision function {\em (black)} with its 
    control polygon {\em (black squares)} and the envelope according to
    Theorem~\vref{thm:frm:rsbound}.} 
  \label{fig:cubi:fine}
\end{figure}

Applying the above iteration for $r=9$ yields the values given in
Table~\ref{tbl:csi:envval}. The envelope for a function $b$ with control
polygon $\ve[i]b$ is the piecewise linear interpolant of
\newcommand{\veD}{\di[i+j]}
\begin{equation*}
  \ve[i]b + \sum_{j=-1}^1 \bigl( \lenv(-j) \udiff[\veD]{b} + \uenv(-j) \ldiff[\veD]{b} \bigr)
\end{equation*}
for the lower envelope and 
\begin{equation*}
  \ve[i]b + \sum_{j=-1}^1 \bigl( \uenv(-j) \udiff[\veD]{b} + \lenv(-j) \ldiff[\veD]{b} \bigr)
\end{equation*}
for the upper envelope.

\begin{detail}
  Figure~\ref{fig:cubi:fine} shows a cubic interpolatory subdivision
  function and the envelope obtained by computing $\lbnd{\ad}$ and
  $\ubnd{\ad}$ numerically for the second difference operator $D$.
  Figure~\ref{fig:cubi:leif} shows the envelope according
  to~\cite{kobbelt:98b}. The envelope is not oriented, but rather measures
  the curve and the control polygon in the vertical direction, just as the
  envelope in Figure~\ref{fig:cubi:fine}.  Figure~\ref{fig:cubi:comp} shows
  the envelope from Figure~\ref{fig:cubi:fine} with the \emph{oriented}
  envelope according to~\cite{kobbelt:98b}.
\end{detail}

\begin{figure}[h]
  \begin{center}
    \includegraphics[width=.85\linewidth]{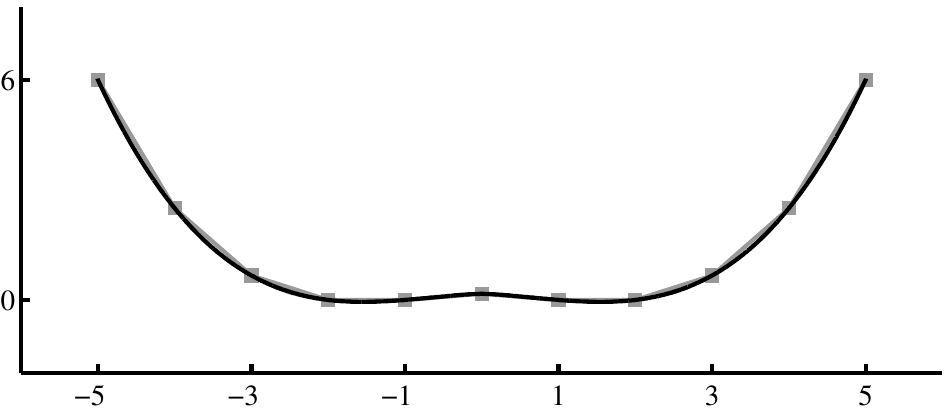} 
    \caption[Antidifference function for fourth differences]{The
      antidifference $\protect\ad[0]$ for the fourth differences 
      discussed in Section~\ref{sec:csi:cub}.}
    \label{fig:csi:cubad}
  \end{center}
\end{figure}

\subsection{Cubic envelopes}
\label{sec:csi:cub}
We can also envelope functions in $\spc{B}$ by cubic splines. This lets us
represent one \CSI function by two cubic splines and demonstrates that the
approach from Chapter~\ref{chp:bound} is not restricted to piecewise linear
envelopes.

Let $\spc{H} = \spansp{\bspl[3]{j}}$ be a cubic spline space with
$\bspl[3]{j}$ the $\contfuncs{1}$ cubic \Bsplines over the knot sequence
$\knotseq = ( \dots, -1, -1, 0, 0, 1, 1, \dots)$. The functions that can be
represented both by \CSI and as cubic splines in $\spc{H}$ are exactly the
cubic polynomials.  We therefore need to choose a difference operator $\di$
that annihilates cubic polynomials. We use fourth centered differences for
$\di$, so that the $i$--th component of $\di b$ is given by
\begin{equation*}
  \di[i]b = \ve[i-2]b - 3 \ve[i-1]b + 6 \ve[i]b -3 \ve[i+1]b + \ve[i+2]b.
\end{equation*}
The antidifferences $\ad$ are determined up to cubic polynomials. We use
these four degrees of freedom to obtain symmetric antidifferences.
Figure~\ref{fig:csi:cubad} shows a finite part of the antidifference
$\ad[0]$ corresponding to the difference operator $\di[0]$; all of $\ad[0]$
is obtained by extending the control polygon of $\ad[0]$ cubically, i.e.,
so that the fourth differences involving control points not depicted in
Figure~\ref{fig:csi:cubad} are $0$. The antidifferences $\ad[i]$ are shifts
$\ad[i](\cdot) = \ad[0](\cdot-i)$ of $\ad[0]$ so that it suffices to
compute enclosures $\lbnd{\ad[0]}$ and $\ubnd{\ad[0]}$.

To fulfill the requirements of Theorem~\vref{thm:frm:rsbound}, the operator $L$
that maps a \CSI function $b\in\spc{B}$ to a cubic spline $h\in\spc{H}$
only needs to leave $\spc{W} = \spc{B} \cap \spc{H}$ pointwise fixed. But
$L$ has also an influence on the size of the support of $(E-L)\ad$ and
therefore on the size of the support of $\lbnd{\ad}$ and $\ubnd{\ad}$. 

By the cubic precision of \CSI, $\ad$ is a cubic polynomial outside of the
interval $[-2,2]$. We define $Lb$ as the first order Hermite interpolant to
$b$ at the integers,
\begin{equation*}
  Lb(i) = b(i), \quad (Lb)'(i) = b'(i), \qquad \text{for all } i\in\ganze.
\end{equation*}
This ensures that $Lb$ and $b$ coincide over the interval $[i, i+1]$ if $b$
is cubic over this interval which is the case if and only if the $6$
control points $\ve[i-2]b, \dots, \ve[i+3]b$ influencing $b$ on $[i, i+1]$
lie on one cubic. As a consequence, $(E-L)\ad[0] = 0$ outside of $[-2, 2]$
so that we only need to compute estimates $\lbnd{\ad[0]}$ and
$\ubnd{\ad[0]}$ over this interval.

\begin{figure}[htp]
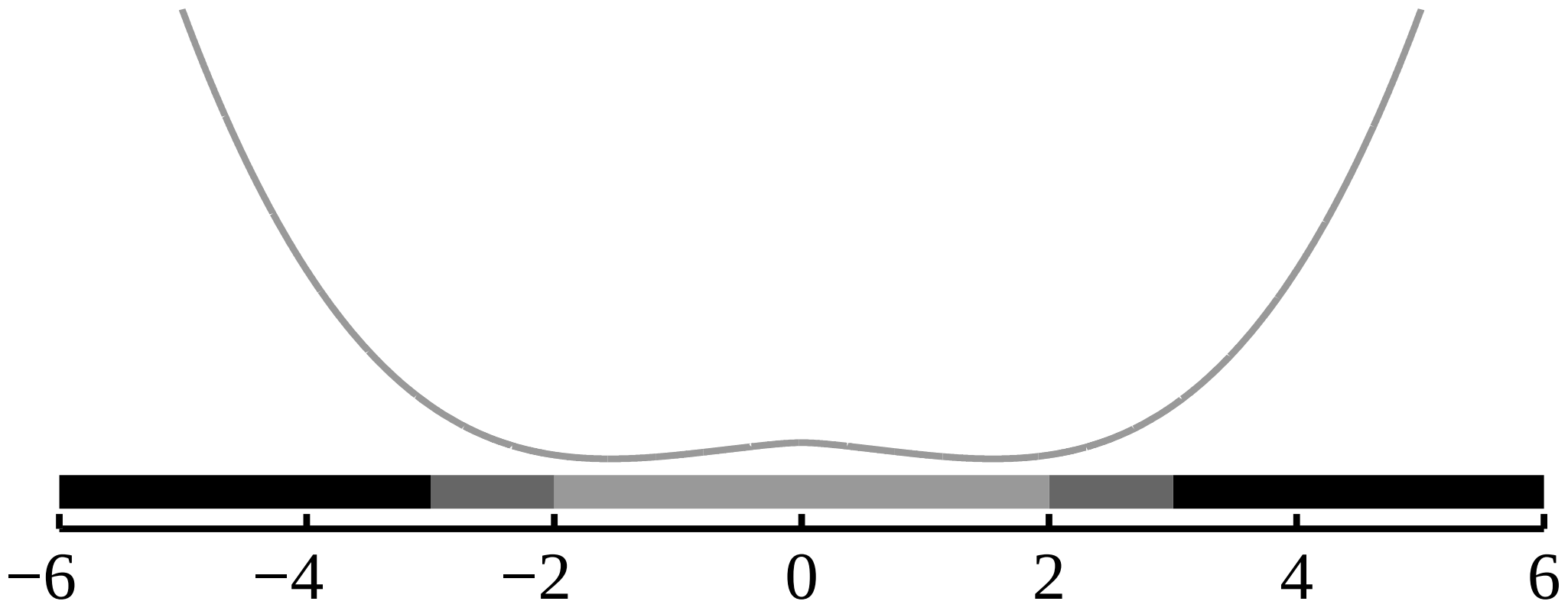

  \begin{center}
    \incgrph{images/csi_cub_constr}
    \caption[Constraints for estimating the fourth
    antidifferences]{Constraints for estimating $(E-L)\ad[0]$: the upper
      estimate $\ubnd{\ad[0]}$ is constrained to be equal to $(E-L)\ad[0]$
      \emph{(black bars)}, greater or equal than $(E-L)\ad[0]$ by the
      choice of the spline coefficients \emph{(dark grey bars)}, and
      greater or equal than the piecewise linear envelope of $(E-L)\ad[0]$
      \emph{(light grey bars)}.}
    \label{fig:csi:cubconstr}
  \end{center}
\end{figure}

\begin{figure}[htp]
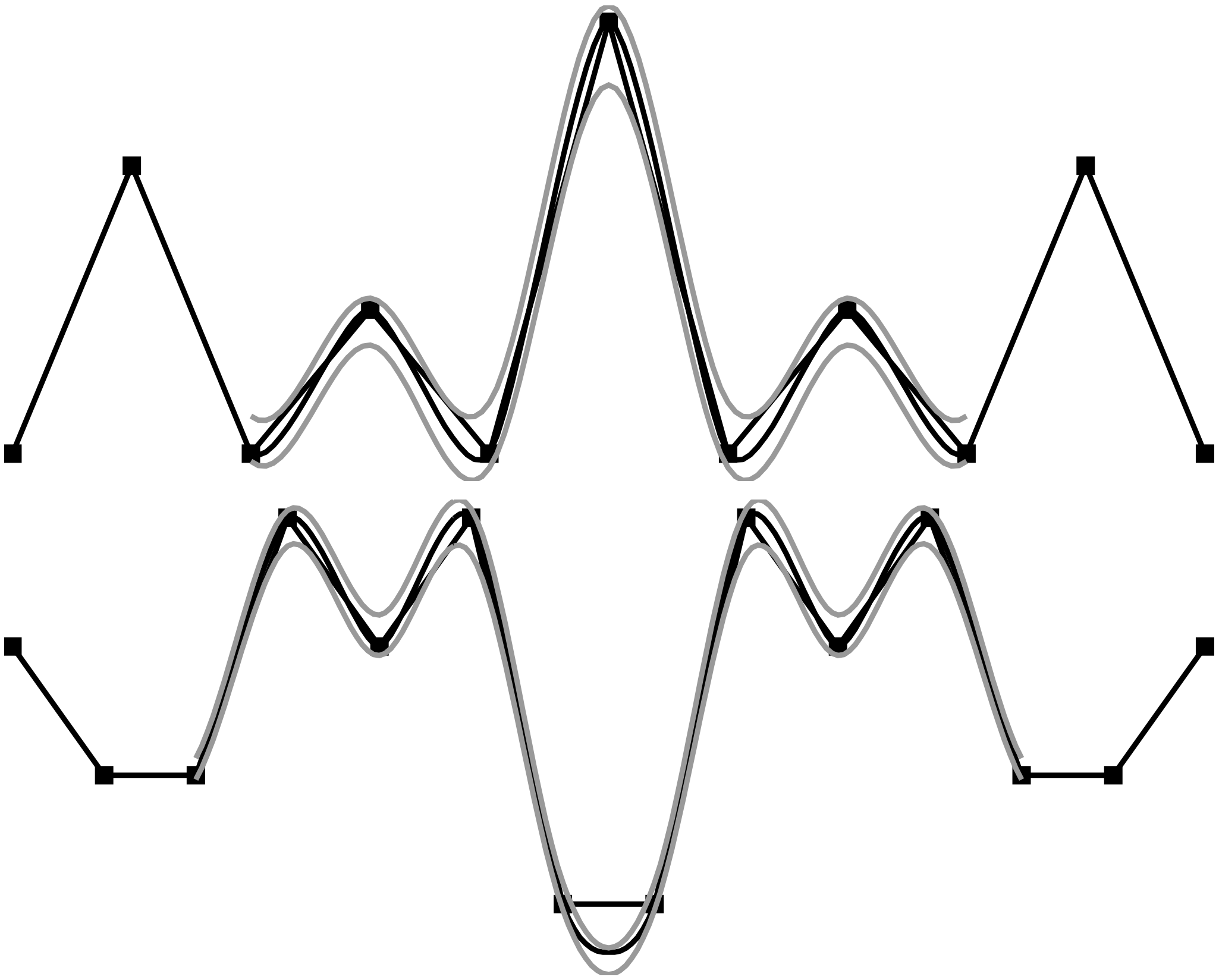

  \begin{center}
    \incgrph{images/csi_cub_xmpl3}
    \incgrph{images/csi_cub_xmpl2}
    \caption[Two cubic envelopes for \CSI]{Two \CSI
    functions~\emph{(black)}, their control points~\emph{(black squares)}
    and their cubic envelopes~\emph{(grey)}.}   
    \label{fig:sup:xmpl1}
  \end{center}
\end{figure}

\begin{figure}[htp]
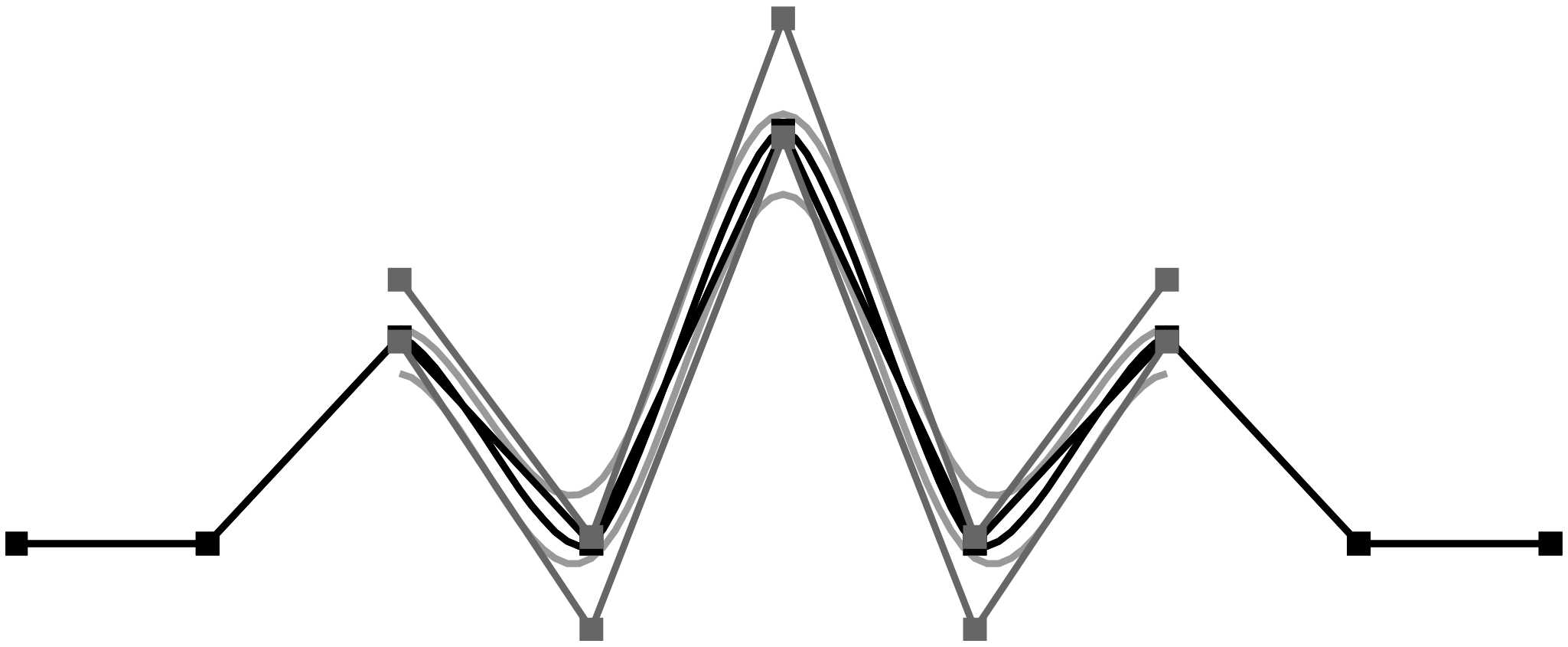

  \begin{center}
    \incgrph{images/csi_cub_xmpl1}
    \caption[Cubic and linear envelopes of a \CSI function]{The linear
      \emph{(dark grey)} and the cubic envelope \emph{(light grey)} of a
      \CSI function \emph{(black)}}
    \label{fig:sup:xmpl2}
  \end{center}
\end{figure}

We construct the estimates $\lbnd{\ad[0]}$ and $\ubnd{\ad[0]}$ of
$(E-L)\ad[0]$ as cubic splines in $\spc{H}$. The estimates are computed
with the help of the piecewise linear envelopes for \CSI functions and
envelopes for splines constructed in the previous sections. To bound
$(E-L)\ad[0]$ from above, we compute its piecewise linear envelope and
construct a spline $h\in\spc{H}$ above the piecewise linear envelope using
the algorithm \Support introduced in Chapter~\ref{chp:sup}. For our
purposes, we can consider \Support to be a black box that takes a knot
sequence and a piecewise linear function as input and outputs a spline
over that knot sequence that stays above the input polygon and minimizes
the $L_1$ error between input polygon and spline.

Unfortunately, a spline $h$ computed in this manner has infinite support
since we sandwich the upper piecewise linear envelope of $(E-L)\ad[0]$
between $(E-L)\ad[0]$ and $h$. This can be remedied by solving \Support
only over the interval $[-2,2]$ and imposing additional constraints on $h$:
since $(E-L)\ad[0] = 0$ outside of $[-2, 2]$, we construct $h$ such that
$h=0$ outside of $[-3,3]$. We use the interval $[-3,-2]\cup[2,3]$ as a
transition zone be constraining the \emph{\Bspline coefficients} that
influence $h$ over this interval, but not outside $[-3,3]$, to be
nonnegative, which implies $h\geq0 = (E-L)\ad[0]$ on
$[-3,-2]\cup[2,3]$. This gives us enough flexibility to use the \Support
construction on top of the piecewise linear envelope of $\ad[0]$ over
$[-2,2]$. 

The estimates $\ubnd{\ad[0]}$ and $\lbnd{\ad[0]}$ are further improved by
using the symbolic refinement version of \Support explained in
Section~\vref{sec:sup:symbref}. With this technique, the estimates
$\ubnd{\ad[0]}$ and $\lbnd{\ad[0]}$ can be brought arbitrarily close to the
one--sided $L_1$ approximands of $(E-L)\ad[0]$ in the spline space
$\spc{H}$. 

Figure~\ref{fig:sup:xmpl1} shows the cubic envelopes for two \CSI
functions. Figure~\ref{fig:sup:xmpl2} shows how the cubic envelope smoothes
the linear envelope of a \CSI function. The estimates~$\lbnd{\ad}$
and~$\ubnd{\ad}$ were computed with the symbolic refinement version of
\Support over the knot sequence \newknotseq with $\newknot_i = \knot_i/8$.
 

\begin{figure}[ht]
  \begin{center}
    \incgrph{images/cubic} \incgrph{images/cubic_exp}
    \caption[Comparison of the \Holder and the range estimation envelope of
    a curve]{A uniform cubic spline curve {\sl (black)} and its control
      points {\sl (black squares)}.  On top, the envelope {\sl (grey)} is
      constructed with the \Holder bound from
      Equation~\eqref{eq:uniform:quad:cubic}, on the bottom with the bound
      from Theorem~\vref{thm:spl:rsbound}}
    \label{fig:uni:cubic}
  \end{center}
\end{figure}

\section{Envelopes of parametric curves}
\label{sec:uni:curves}

It is only a small step to go from the piecewise linear envelopes of
univariate functions to piecewise linear envelopes of parametric curves:
enveloping each coordinate function of a curve seperately yields piecewise
linear envelopes for the curve.

Let $\b$ be a parametric curve, given in a representation
\begin{equation*}
  \b = \sum_j \ve[j]\b B_j, \qquad \ve[j]\b = (\ve[j]\b^1,\dots,\ve[j]\b^n)
  \in \real^n, 
\end{equation*}
for which we have piecewise linear envelopes for functions, for example
uniform cubic splines or Bernstein polynomials.

For curves $\b$, the functional bound in the $i$--th component is denoted
by
\begin{equation*}
  \lenv[\b]^i \leq (E-L)\b^i \leq \uenv[\b]^i.
\end{equation*}

\begin{figure}[t]
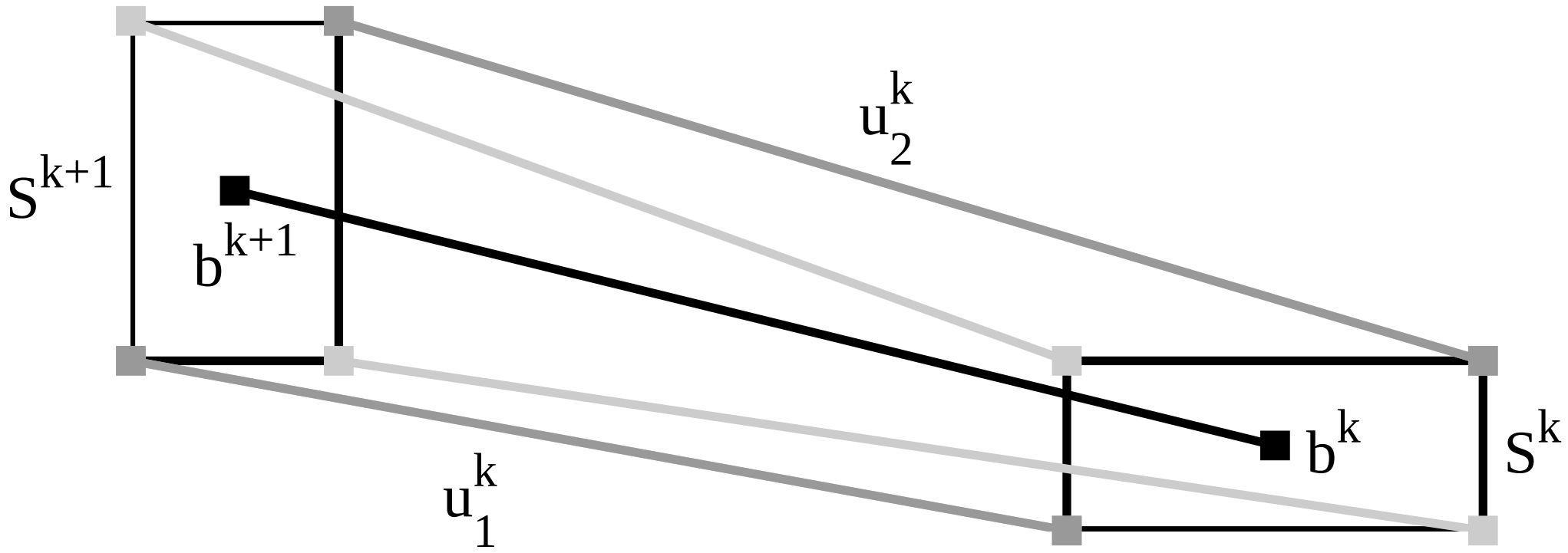

  \begin{center}
    \incgrph{images/hull}
    \caption[Construction of curve envelopes from functional
    envelopes]{Constructing the envelope of a curve from the bounding 
      rectangles $\protect\ve[k]S$ and $\protect\ve[k+1]S$: only the outer
      line segments $\protect\ve[1,k]\u$ and $\protect\ve[2,k]\u$ are part
      of the convex hull of $\protect\ve[k]S \cup \protect\ve[k+1]S$ and
      therefore of the envelope} 
    \label{fig:uni:hull}
  \end{center}
\end{figure}

The functional bounds are applied componentwise to parametric curves.  Then
any control point $\ve[k]\b$ and the curve point $\b(\grev{k})$
corresponding to $\ve[k]\b$ lie in a box whose width in the $i$th component
is the bound in the $i$th component. Therefore, $\b(\grev{k})$ is located
in the axis--aligned box $\ve[k]S$,
\begin{equation*}
  \ve[k]S = \setwith{\x}{\lenv[\b]^i(\grev{k}) \leq \x^i-\ve[k]\b^i \leq
  \x^i(\grev{k})  \text{ for } i=1,\ldots,n}.
\end{equation*}

Each point of the curve segment $\b(t)$, $t\in\gintv{k}{k+1}$ lies in a box
$S(t)$ that by the linearity of the functional envelopes is a convex
combination of $\ve[k]S$ and $\ve[k+1]S$:
\begin{equation*}
 S(t) = \frac{\grev{k+1} - t}{\grev{k+1} - \grev{k}} \ve[k]S 
       + \frac{t - \grev{k}}{\grev{k+1} - \grev{k}} \ve[k+1]S. 
\end{equation*}
The curve segment is therefore contained in the union of all $S(t)$,
$t\in\gintv{k}{k+1}$, which is the convex hull $H^k$ of the corners of
$\ve[k]S$ and $\ve[k+1]S$.  To be specific, we discuss the case of planar
curves.

\begin{figure}
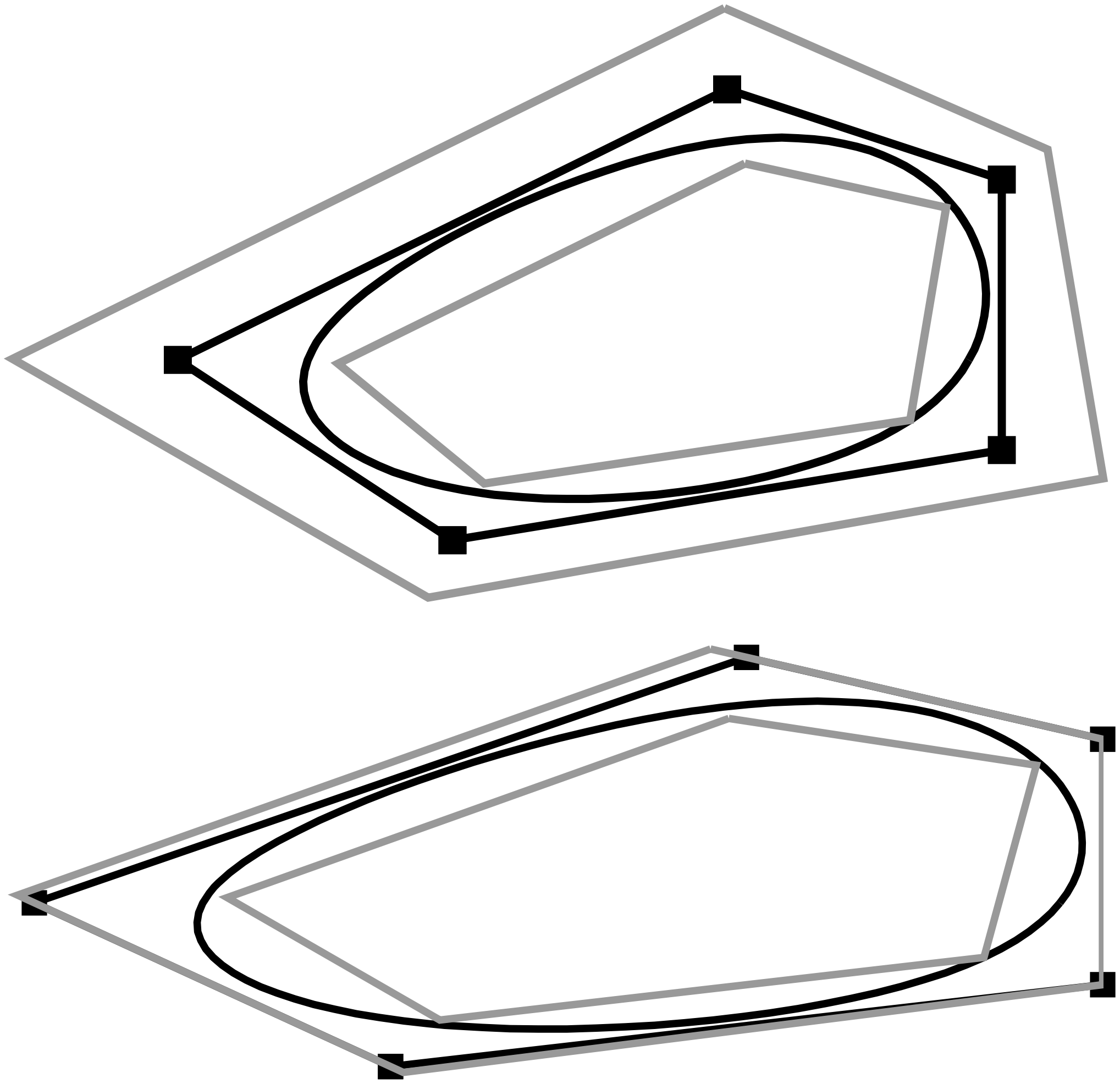

  \begin{center}
    \incgrph{images/kidney_both}
    \caption[\Holder and range estimation envelope of a cubic curve]{A
      uniform cubic spline curve {\sl (black)} and its control 
      points {\sl (black squares)}. On top, the envelope {\sl (grey)} is
      constructed with the \Holder bound from
      Equation~\eqref{eq:uniform:quad:cubic}, on the bottom with the bound
      from Theorem~\vref{thm:spl:rsbound}}
    \label{fig:uni:kidney}
  \end{center}
\end{figure}

\subsection{Enveloping planar curves}
Let $\ve[i,k]\w$, $i=1,\dots,4$, be the line segments connecting corresponding
corners of $\ve[k]S$ and $\ve[k+1]S$; that means $\ve[1,k]\w$ connects the
lower left corner of $\ve[k]S$ to the lower left corner of $\ve[k+1]S$,
$\ve[2,k]\w$ connects the lower right corner of $\ve[k]S$ to the lower right
corner of $\ve[k+1]S$ etc. as in Figure~\ref{fig:uni:hull}.
  
\begin{figure}
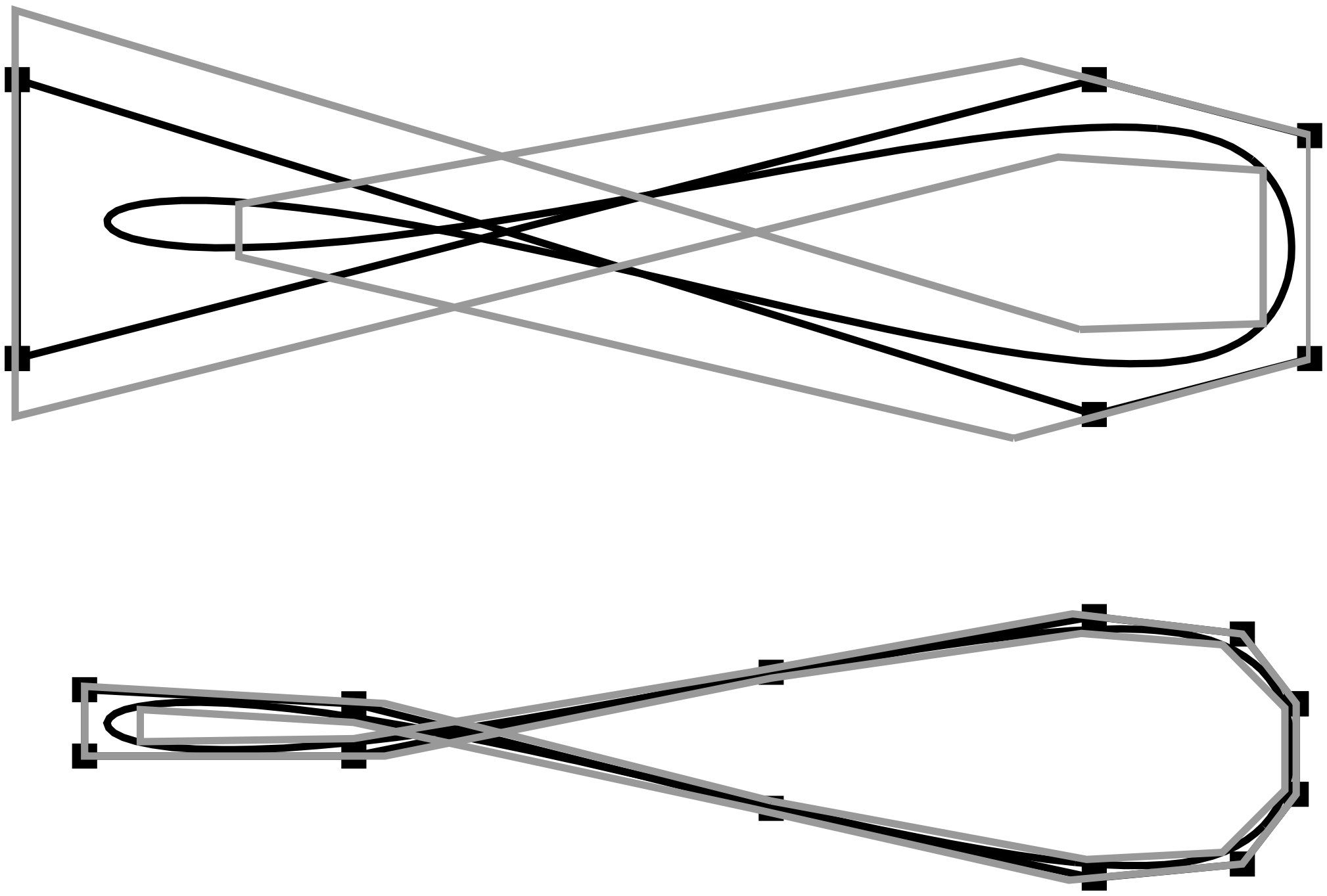

  \begin{center}
    \incgrph{images/sinter_both}
    \caption[Envelope of a curve and its refinement]{A self--intersecting
      quartic curve {\sl (black)} and its control points {\sl (black
        squares)}. The envelopes {\sl (grey)} are constructed with the
      bound from Theorem~\vref{thm:spl:rsbound}.  The envelope converges
      rapidly to the curve as the comparison of the original envelope, top,
      and the envelope after one step of uniform refinement, bottom, shows}
    \label{fig:uni:sinter}
  \end{center}
\end{figure}

$\ve[k]H$ consists of parts of the boundaries of $\ve[k]S$ and $\ve[k+1]S$ and
exactly two additional line segments $\ve[1,k]\u$ and $\ve[2,k]\u$ chosen
from the $\ve[i,k]\w$. Since $\ve[1,k]\u$ and $\ve[2,k]\u$ are part of the
convex hull $\ve[k]H$, they do not intersect the interiors of $\ve[k]S$ and
$\ve[k+1]S$.  We do not need to actually compute intersections of the
$\ve[i,k]\w$ and $\ve[k]S$, $\ve[k+1]S$ to select $\ve[1,k]\u$ and
$\ve[2,k]\u$: since $\ve[k]S$ and $\ve[k+1]S$ are axis--aligned it suffices
to look at the signs of the slopes of the $\ve[i,k]\w$.  The $\ve[i,k]\u$
are separated by the line from $\b^k$ to $\b^{k+1}$; we call the one lying
to the left of this line $\ve[1,k]\u$ and the one lying to the right of
this line $\ve[2,k]\u$.

The sets $U_i = \{\ve[i,k]\u\}$ are not yet polylines: consecutive line
segments $\ve[i,k]\u$ and $\ve[i,k+1]\u$ may intersect or not touch at all.
But note that the line extending $\ve[i,k]\u$ always intersects the one
extending $\ve[i,k+1]\u$.  We obtain a proper polyline $W_i$ with exactly
one line segment for each control point of $\b$ by taking this intersection
as starting point and the intersection with the line through $\ve[i,k+1]\u$
as the end point of $W_i$.  The polylines $W_1$ and $W_2$ then form a
\emph{local} envelope of $\b$: the curve--piece $\b(\gintv{k}{k+1})$ lies
in the quadrangle spanned by the $k$--th pieces of $W_1$ and $W_2$.

Figures~\ref{fig:uni:cubic} and~\ref{fig:uni:kidney} show global envelopes
based on the \Holder and on the range estimation envelopes.
Figure~\ref{fig:uni:sinter} shows the behavior of the global envelope under
subdivision.

\chapter{Bivariate functions}
\label{chp:biv}
We now turn to envelopes of bivariate functions and show how the framework
from Chapter~\ref{chp:bound} can be applied to tensor product and bivariate
(total--degree) Bernstein polynomials. The main difference between the
envelopes for univariate and for bivariate Bernstein polynomials is that
basing the envelopes on convex basis functions $\ad$ and use cheap
estimates $\lbnd{\ad}$ and $\ubnd{\ad}$ that only exploit the convexity of
the $\ad$ is not sufficient to yield satisfactory envelopes. The estimates
$\lbnd{\ad}$ and $\ubnd{\ad}$ have to be obtained through the
subdivide--and--bound procedure introduced in
Section~\vref{sec:csi:sbproc}; therefore, convexity, and in a sense
simplicity, of the $\ad[i]$ is not important anymore and can be traded for
simplicity of the difference operators.

This chapter is only concerned with envelopes of functions. Envelopes for
parametric surfaces can be obtained from functional envelopes in a way
similar to the construction for parametric curves in
Section~\ref{sec:uni:curves}: applying the functional envelopes to the
coordinate functions of a parametric surface at the control points yields
axis aligned boxes enclosing the point on the surface corresponding to the
control point. The local linear or bilinear hulls of these boxes provide an
envelope for a part of the surface. The local hulls can then be further
united to yield a global hull.

\section{Tensor product Bernstein polynomials}

\let\oldberndegree\berndegree
\renewcommand{\berndegree}{d_1,d_2}

\newcommand{\tnsxmplref}{~\ref{fig:tns:xmpl44},~\ref{fig:tns:xmpl33}
  and~\ref{fig:tns:xmpl34}\xspace}


A bivariate polynomial $\spl{b}$ is in tensor product Bernstein form of
bidegree $\bideg$ if it can be written as 
\begin{align*}
  \spl{b}(u,v) &= \sum_{i=0}^{d_1} \sum_{j=0}^{d_2}
  \ve[i,j]{b} \bern{i,j}  \\
  & \text{with } \bern{i,j}(u,v) = \bern[d_1]{i}(u) \bern[d_2]{j}(v).
\end{align*}
The tensor product Bernstein polynomials form a basis of $\spc{B} =
\spansp{\bern{i,j}}$.  We are only concerned with the polynomial over the
domain $\domain = [0,1]\times[0,1]$. We use $\bideg[n]$, $n_i = d_i+1$, to
denote the \emph{order} of a tensor product polynomial of bidigree $\bideg$.

The control net of $\spl{b}$ has $n_1 n_2$ control points. We arrange the
control points in a regular quadrilateral $\bideg[n]$ mesh over the
$xy$--plane by assigning the \emph{Greville abscissa} $\grev{ij} = (i/d_1,
j/d_2)$ to the control point $\ve[i,j]{b}$. We call control points
$\ve[i,j]b$ with $(i,j)\in\{0,d_1\} \times \{0,d_2\}$ \emph{corner control
  points} and all other control points \emph{non--corner control points}.
A control point $\ve[i,j]b$ is called an \emph{interior control point} if
$i\not\in\{0,d_1\}$ and $j\not\in\{0,d_2\}$, and a \emph{boundary control
  point} otherwise.

Let $\spc{H} = \spansp{\hatfunc{i,j}}$ be the space of bilinear functions
with breaks at the Greville abscissae $\grev{ij}$ with $\hatf[i,j] =
\hatfunc{i,j}$ defined as
\begin{equation*}
  \hatfunc{i,j} = \hatfunc[d_1]{i} \, \hatfunc[d_2]{j}
\end{equation*}
so that $\hatf[i,j](\grev{kl}) = \P{i=k}\,\P{l=j}$.  The \emph{control
  polygon} $Lb$ of $b$ is the piecewise bilinear interpolant of the control
points,
\begin{equation*}
  Lb = \tnssum[i,j] \ve[i,j]b \, \hatf[i,j].
\end{equation*}

\begin{figure}[ht]
  \begin{center}
    \includegraphics[width=.6\linewidth]{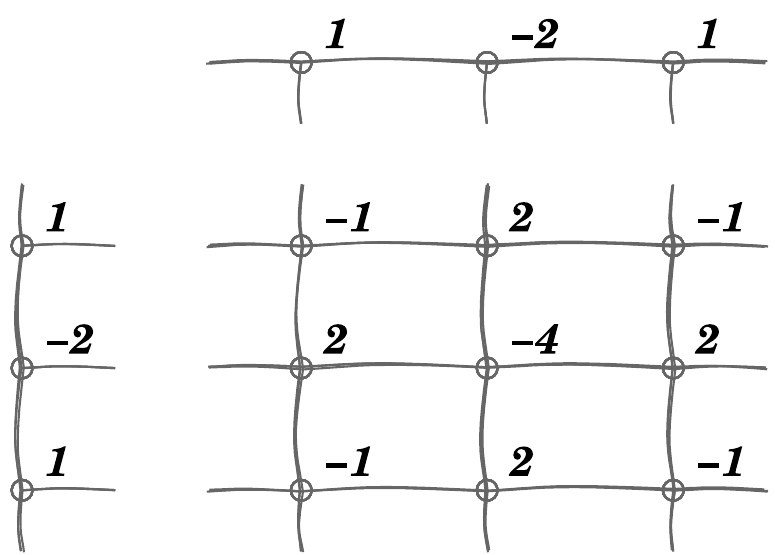}
    \caption[Second difference masks]{Second difference masks for
      tensor products: the univariate second differences in one parameter
      direction \emph{(top)} and in the second parameter direction
      \emph{(bottom left)} and the tensor product mask \emph{(bottom right)}
      used for the convex operator $\protect\diconv$.}
    \label{fig:tns:masks}
  \end{center}
\end{figure}

The space $\spc{W} = \spc{B} \cap \spc{H}$ consists of all bilinear
functions and has therefore dimension $4$. A difference operator $\di$ must
therefore annihilate all bilinear functions. The space of such difference
operators is spanned by the univariate second differences $\diuni$ depicted
in Figure~\ref{fig:tns:masks}. There are $n_1(n_2-2) + (n_1-2)n_2$
univariate second differences.

Since $\dim \spc{W} = 4$, the map $E-L$ has rank $s = n_1 n_2 - 4$, which
is also the rank of $\diuni$.  There are of course many possible choices
for a difference operator $D : \spc{B} \mapsto \real^s$ of full rank, and
therefore many different envelopes for tensor product Bernstein polynomials.
We concentrate on two particular operators, one for which the \Diffbasis
$\ad$ is directionally convex and easily approximated by bilinear functions
and one where the difference operator $D$ is particularly simple.

In both cases, we associate one difference operator with each control point
$\ve[i,j]b$ except for the corner control points. To formalise this
association, let $\tau$ be a map defined on the indices of all non--corner
control points that maps bijectively into $\{0,\dots, n_1 n_2 - 5\}$. The
$k$--th difference operator $\di[k]$ is now associated with the control
point $\ve[i,j]b$ for which $k = \tau(i,j)$. With this association, we call
a difference operator $\di[k]$ a boundary operator if $\ve[i,j]b$ is a
boundary control point and an interior difference operator if $\ve[i,j]b$
is in the interior.

\subsection{A directionally convex basis \texorpdfstring{$\protect\ad$}{K}}
A tensor product Bernstein polynomial $b$ is directionally convex if every
isoparameter curve $b(u,\cdot)$ and $b(\cdot, v)$ is
convex~\cite{sauer:91}. This is the case exactly when the control polygon
is convex in both parameter directions and therefore if $\diuni b\geq 0$.
Such polynomials can be easily bounded from above by their piecewise
bilinear interpolant at the Greville abscissae and from below by their
control polygon.

We define difference operators $\di=\diconv$ using the masks in
Figure~\ref{fig:tns:masks}.  Each second difference $\diconv[k]$,
$k=\tau(i,j)$, corresponds to exactly one non--corner control point
$\ve[i,j]b$. For $k=\tau(i,j)$, a difference operator $\diconv[k]$ on the
boundary is the univariate second difference along that boundary centered
at $\ve[i,j]b$.  The interior difference operator $\diconv[k]$ is the
tensor product of the two univariate differences centered at $\ve[i,j]b$ as
depicted on the right in Figure~\ref{fig:tns:masks}.

Rather than showing directly that $\diconv$ has full rank, we first describe
a matrix $\ad$ with $\diconv\ad=I$, which implies that both $\di$ and $\ad$
have full rank~$s$.

Let the function $f^d_i$ be defined as
\begin{equation*}
  f^d_i(i_0) = 
  \begin{cases}
    \dfrac{i_0(d-i)}{d} & i_0 \leq i \\
    \dfrac{i(d-i_0)}{d} & \text{otherwise}.
  \end{cases}
\end{equation*}

\begin{figure}[t]
  \begin{center}
    \includegraphics[width=.83\linewidth]{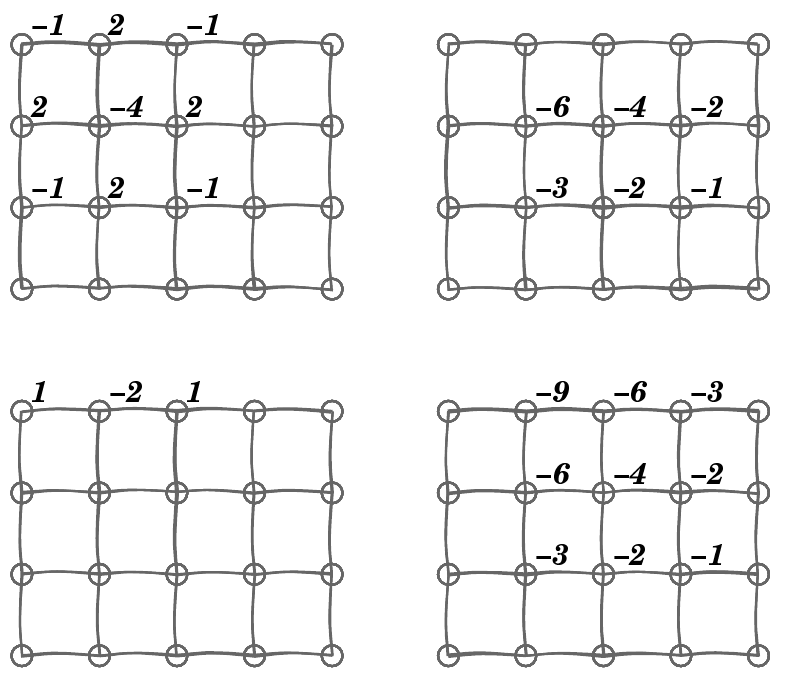}
    \caption[Convex difference operators]{Difference masks
      $\protect\diconv[k]$ {\it (left)} and the corresponding control nets
      $\protect\ad[k]$ {\it (right)} for tensor product polynomials of
      bidegree $3 \times 4$. The control nets $\protect\ad[k]$ are
      scaled by $12$.}
    \label{fig:tns:convmasks}
  \end{center}
\end{figure}

For the boundary operator $\di[k]$, $k=\tau(i,j)$, with $j=0$ or $j=d_2$,
$\ad[k]$ is defined as 
\begin{equation*}
  \ad[k,i_0,j_0] = 
  \begin{cases}
    \dfrac{d_2-j_0}{d_2} f^{d_1}_i(i_0) & j=0 \\
    \dfrac{j_0}{d_2} f^{d_1}_i(i_0) & j=d_2.
  \end{cases}
\end{equation*}
The entries $\ad[k,:,:]$ corresponding to a boundary operator $\di[k]$ with
$i=0$ or $i=d_1$ are defined analogously.

\setlength{\fh}{.212\textheight}
\setlength{\fw}{.47\linewidth}
\begin{figure}[tb]
  \begin{center}
    \begin{tabular}{cc}
      \includegraphics[height=\fh, width=\fw]{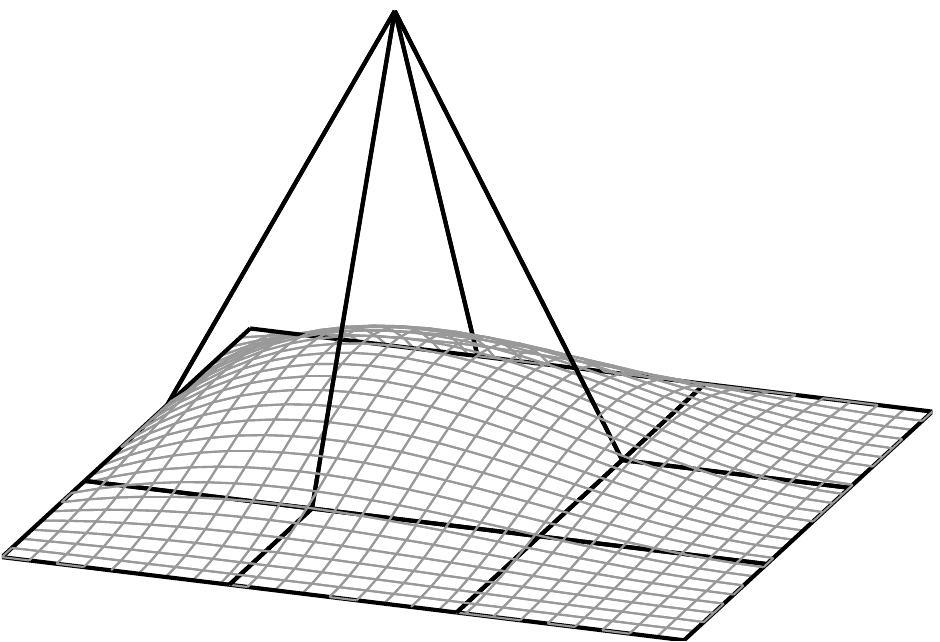}
      & \includegraphics[height=\fh, width=\fw]{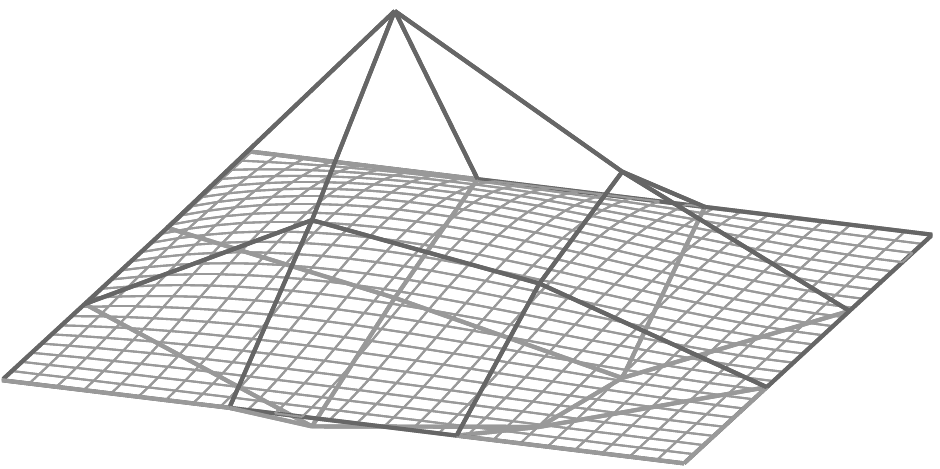}
      \\[\bigskipamount] 
      & $ w = 1.70 $ \\
      \includegraphics[height=\fh, width=\fw]{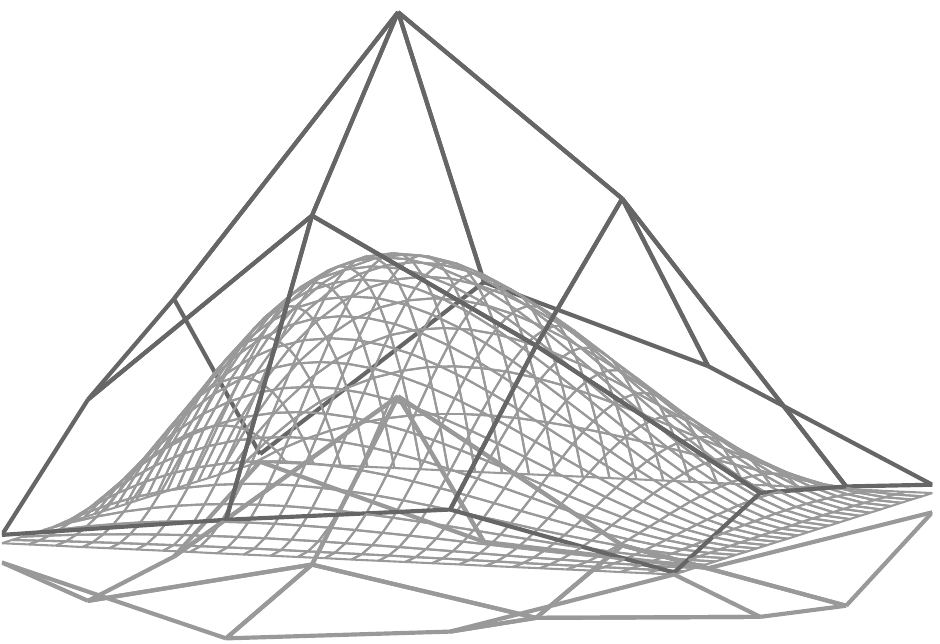}
      & \includegraphics[height=\fh, width=\fw]{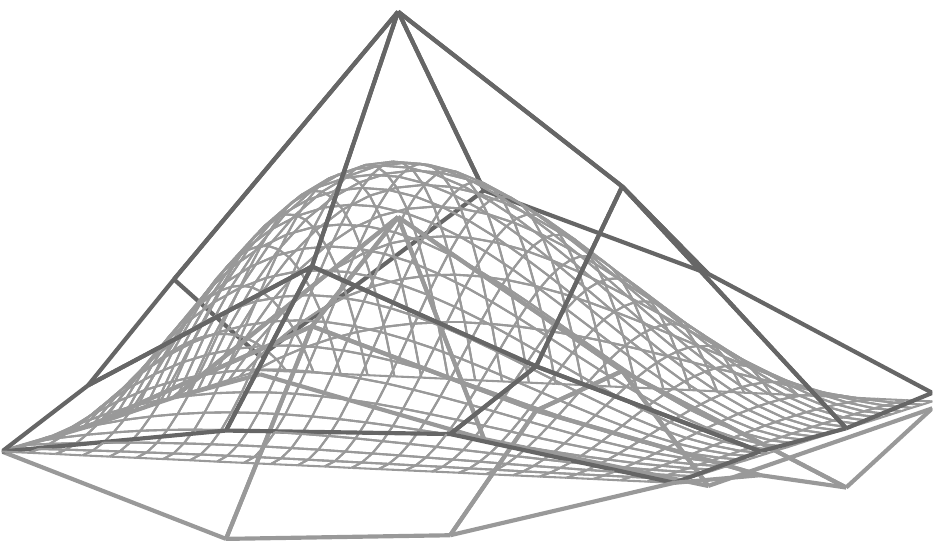} \\
      $ w = 0.31 $ & $ w=0.20$
    \end{tabular}
    \caption[A bicubic basis function with envelopes]{The bicubic basis
      function $\bern[3,3]{1,1}$ and some envelopes. Shown are the function
      and its control polygon \emph{(top left)}, the envelope based on
      $\diconv$ with simple estimates of $\ad$ \emph{(top right)}, the
      envelope based on $\diconv$ with improved estimates \emph{(bottom
        left)}, and the envelope based on $\dicomb$ \emph{(bottom right)}.
      The value $w$ gives the maximal width of the respective envelope.}
    \label{fig:tns:xmpl44}
  \end{center}
\end{figure}

For an interior operator $\di[k]$, we define $\ad[k]$ as
\begin{equation*}
  \ad[k,i_0,j_0] = f_i^{d_1}(i_0)\,f_j^{d_2}(j_0)
\end{equation*}

The $\ad[k]$ defined in this manner are linear in at least one direction
except at $\ad[\tau(i,j), i, j]$. This means that applying $\di[k_0]$ to
$\ad[k]$ with $k\neq k_0$ yields~$0$. It is straightforward to check that
the application of $\di[k]$ to $\ad[k]$ yields~$1$. Therefore $\di \ad = I$
so that $\di=\diconv$ is of full rank and $\ker\diconv = \spc{W}$. This
means that, by Theorem~\ref{thm:frm:bastrans},
\begin{equation*}
  (E-L) b = (E-L)\ad \, \diconv b \quad \text{for any } b\in\spc{B}.
\end{equation*}

It is also straightforward to check that $\diuni \ad\geq 0$ so that the
functions $\ad$ induced by $\diconv$ are directionally convex. This means
that the functions $\lbnd{\ad[k]}$ and $\ubnd{\ad[k]}$ defined by
\begin{equation*}
  \lbnd{\ad[k]} = 0 \qquad \ubnd{\ad[k]} = \tnssum[i,j] (\ad[k](\grev{ij})
  - \ad[k,i,j]) \hatf[i,j]
\end{equation*}
are piecewise bilinear estimates of $(E-L)\ad[k]$. Therefore, $\lbnd{\ad}
\leq (E-L)\ad \leq \ubnd{\ad}$ and Theorem~\ref{thm:frm:rsbound} on
page~\pageref{thm:frm:rsbound} holds.

The Figures~\tnsxmplref show examples of envelopes resulting from these
estimates at the top right. The envelopes computed with these estimates are
reasonable in many cases. There are some examples though for which the
envelopes are unacceptably bad: the envelope of the function in
Figure~\ref{fig:tns:xmpl44} based on these estimates of $\ad$ is
considerably larger than the convex hull of the control polygon. The bounds
based on $\diconv$ can be improved considerably through the
subdivide--and--bound procedure that was used to compute bounds for \CSI
functions in Section~\vref{sec:csi:sbproc}.

\begin{figure}[tb]
  \begin{center}
    \begin{tabular}{cc}
      \includegraphics[height=\fh, width=\fw]{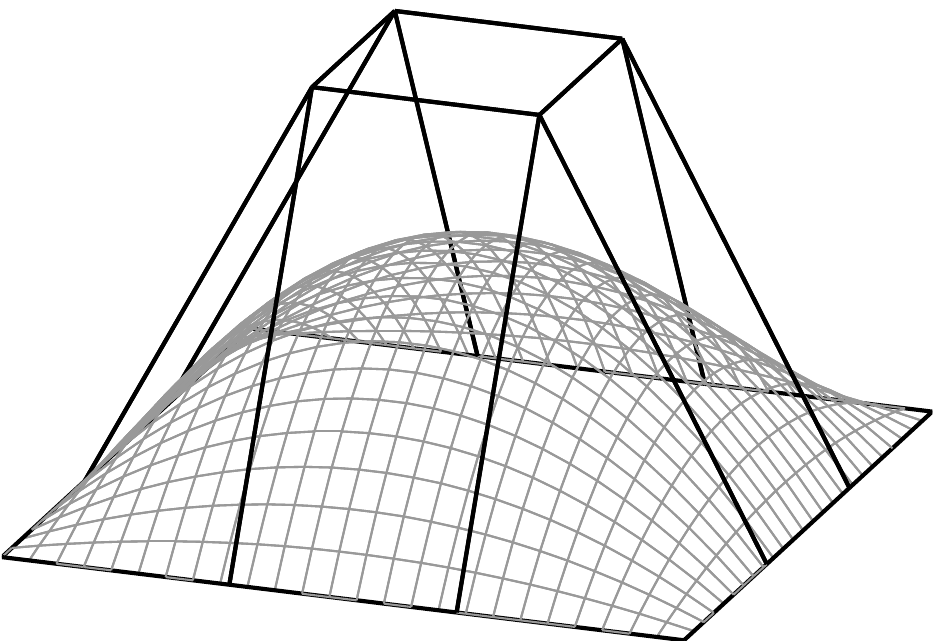}
      & \includegraphics[height=\fh, width=\fw]{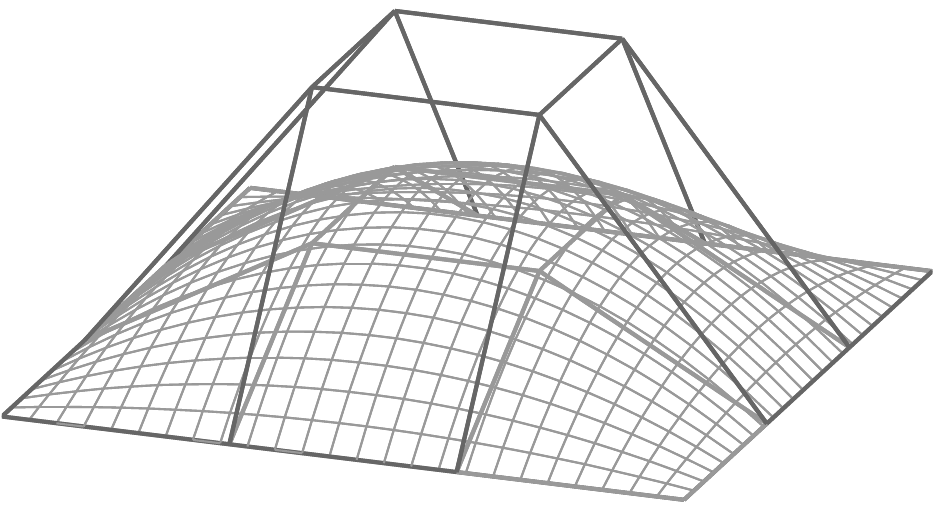}
      \\[\bigskipamount] 
      & $ w = 0.56 $ \\
      \includegraphics[height=\fh, width=\fw]{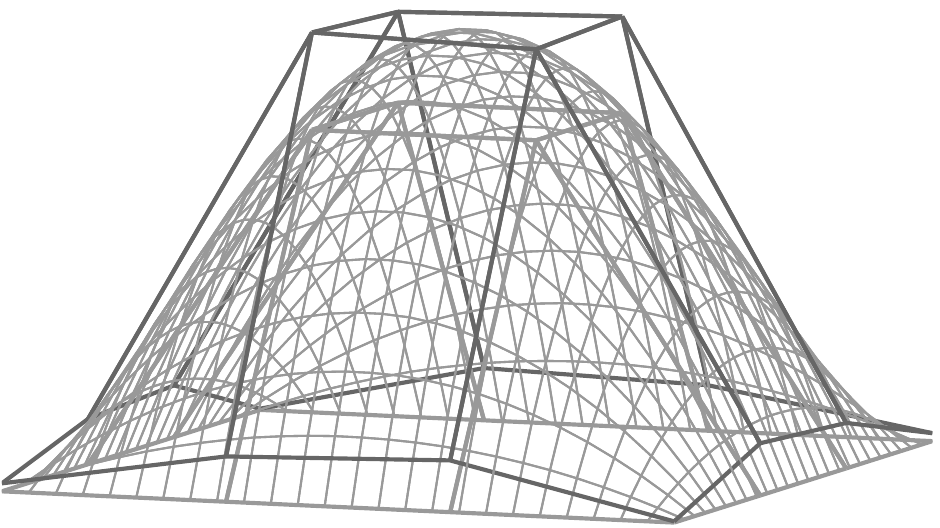}
      & \includegraphics[height=\fh, width=\fw]{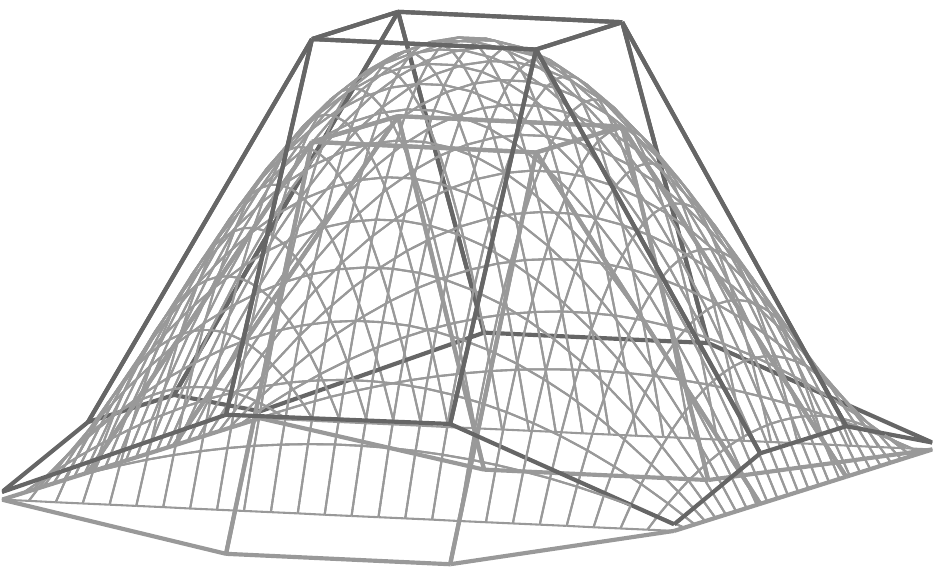} \\
      $ w = 0.13 $ & $ w=0.18$
    \end{tabular}
    \caption[A bicubic Bernstein polynomial and its envelopes]{A bicubic
      Bernstein polynomial. The boundary coefficients are $0$ and the $4$
      center coefficients are $1$. Shown are the same envelopes as
      in Figure~\ref{fig:tns:xmpl44}. The upper envelope at the
      top right coincides with the control polygon, while the lower
      envelope interpolates the function at the Greville abscissae.}
    \label{fig:tns:xmpl33}
  \end{center}
\end{figure}

The estimate $\ubnd{\ad}$ is already optimal since it interpolates
$(E-L)\ad$ at the Greville abscissae. We can therefore only improve the
estimate $\lbnd{\ad}$; for this, we use the bounds $\lbnd{\ad}$ and
$\ubnd{\ad}$ as the basis for the initial envelopes $\lenv_0$ and $\uenv_0$
of a function $\ad[k]$. Splitting $\ad[k]$ uniformly into a certain number
of polynomials, for example $d_1 \times d_2$, yields a refined lower envelope
$\lenv_r$. An improved bilinear lower estimate $\lenv'_0$ for $(E-L)\ad[k]$
is obtained by solving a linear program. The constraints for this program
are linear because we compute bilinear estimates. Applying this procedure
to each $\ad[k]$ in turn produces improved estimates on the range of
$(E-L)K$. Examples of the improved envelopes can be found in
Figures~\tnsxmplref at the bottom left. It is clear from these figures that
good estimates $\lbnd{\ad}$ and $\ubnd{\ad}$ improve the envelope greatly.

\begin{figure}[tb]
  \begin{center}
    \begin{tabular}{cc}
      \includegraphics[height=\fh, width=\fw]{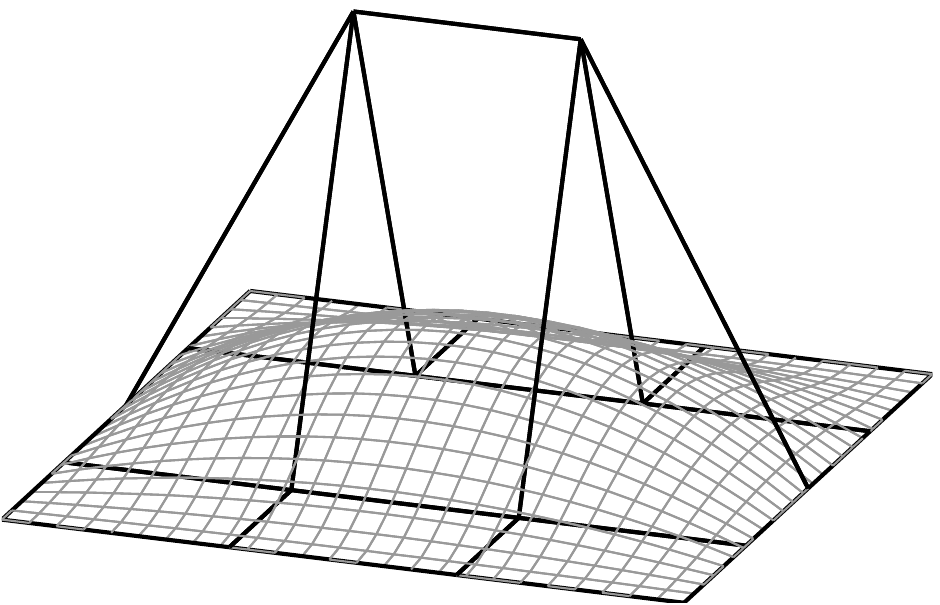}
      & \includegraphics[height=\fh, width=\fw]{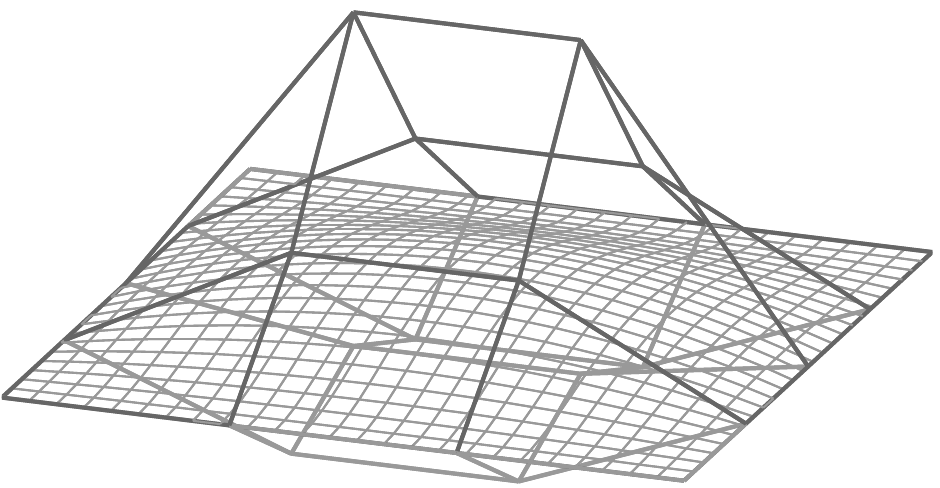}
      \\[\bigskipamount] 
      & $ w = 1.58 $ \\
      \includegraphics[height=\fh, width=\fw]{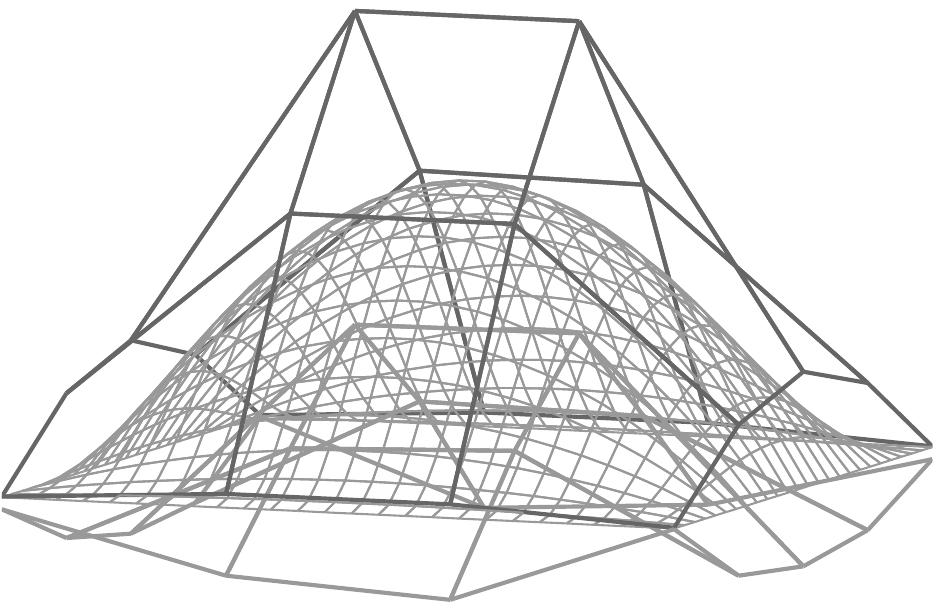}
      & \includegraphics[height=\fh, width=\fw]{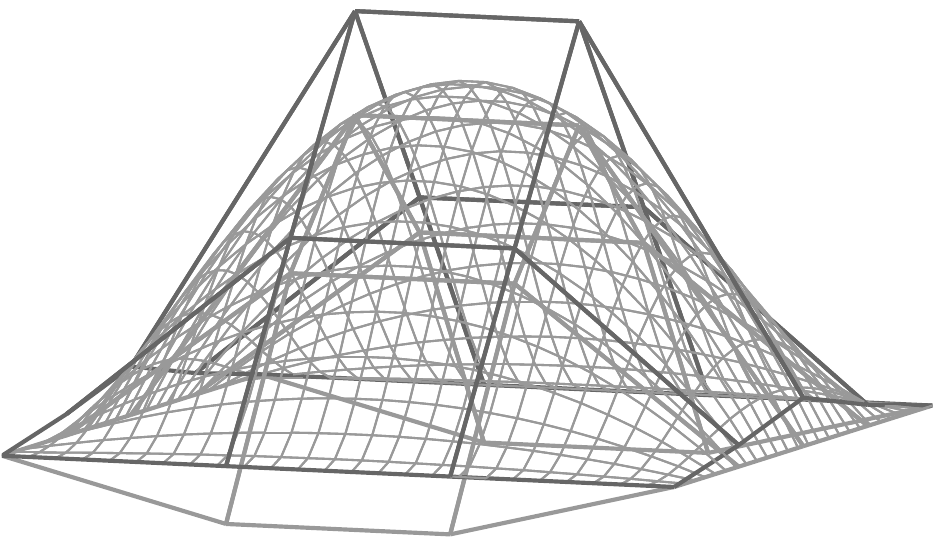} \\
      $ w = 0.30 $ & $ w=0.08$
    \end{tabular}
    \caption[A tensor product polynomial of bidegree $3 \times 4$ and its
    envelopes]{A tensor product polynomial of bidegree $3 \times 4$. The
      coefficients are either $0$ or $1$. Shown are the same envelopes as
      in Figure~\ref{fig:tns:xmpl33}. The envelope on the top right is
      considerably larger than the control polygon.}
    \label{fig:tns:xmpl34}
  \end{center}
\end{figure}

\begin{remark}
  Since $\lbnd{\ad}$ now takes on positive values, the control polygon $Lb$
  does not have to lie between the lower envelope $\lenv[b]$ and $\uenv[b]$
  anymore. As a consequence, $\uenv[b]$ and $\lenv[b]$ approximate $b$ with
  \emph{less} error than $Lb$. In applications such as rendering, $Lb$ can
  no longer be used as a standin for $b$ with $\uenv[b]-\lenv[b]$ as an
  error bound. This is easily remedied by rendering either $\uenv[b]$,
  $\lenv[b]$ or $Lb + (\uenv[b]-\lenv[b])/2$.
\end{remark}

\subsection{Using univariate second differences}
In computing envelopes in practice, the main effort goes into computing
differences of the control net. It is therefore desirable to compute
envelopes based on differences with small masks.  We can construct a simple
difference operator $\di=\dicomb$ by choosing an independent subset of the
operators $\diuni$; the operators we pick are arranged in a comb--pattern.
For each control point $\ve[i,j]b$ with $0<i<d_1$, we pick the univariate
second difference in the $i$--direction, i.e., the one mapping $\ve[i,j]b$
to $\ve[i-1,j]b - 2\ve[i,j]b+\ve[i+1,j]b$. For control points $\ve[i,j]b$
on the boundary of the control net with $0<j<d_2$ and $i\in\{0,d_1\}$, we
pick the univariate second difference in the $j$--direction.

We define a matrix $\ad$ in terms of $\dicomb$ in the following manner: for
an operator $\di[k]$ with $k = \tau(i,j)$ and $0<i<d_1$,
\begin{equation*}
  \ve[k,i_0,j_0]A = \P{j=j_0}\, f_i^{d_1}(i_0).
\end{equation*}
For a $k$ associated with a control point $\ve[i,j]b$ with $0<j<d_2$,
$i\in\{0,d_1\}$ we set $\ad[k]$ to
\begin{equation*}
  \ad[k,i_0,j_0] = f_i^{d_1}(i_0).
\end{equation*}
It is easily checked that now $\dicomb\ad = I$. The \Diffbasis $\di$
induced by $\dicomb$ is not directionally convex, though, and we need to
employ the subdivide--and--bound procedure from
Section~\vref{sec:csi:sbproc} to compute estimates $\lbnd{\ad}$ and
$\ubnd{\ad}$ of $(E-L)\ad$ that produce usable envelopes. The initial
estimates required for the subdivide--and--bound procedure can be easily
computed from the smallest and largest control point of each $\ad[k]$.
Figures~\tnsxmplref show examples of envelopes based on $\dicomb$ at the
bottom right.

\subsection{Comparing envelopes}
Having two different ways to compute envelopes for tensor product
polynomials, one based on $\diconv$ and one based on $\diuni$, raises of
course the question which of the envelopes is ``better'' for a suitable
definition of ``better'' and whether using one or the other difference
operator can be guaranteed to always yield better envelopes.

The most important feature of envelopes is that they enclose a function
$b$, and therefore specify its location. The smaller the width of an
envelope at each $(u,v)$, the better we know the location of $b$. It is
therefore reasonable to call one envelope of a function $b$ better than
another envelope of $b$ if the maximal width of the first envelope is
smaller than the maximal width of the second.

In general, envelopes based on different difference operators $D$ and
$\Delta$ are incomparable with respect to the above criterion, i.e., there
will always be two polynomials $p$ and $q$ so that the envelope of $p$
based on $D$ is \emph{smaller} than the one based on $\Delta$ while the
envelope of $q$ based on $D$ is \emph{larger} than its envelope based on
$\Delta$.

\subsection{Tensor product \Bsplines}
\label{sec:tns:bspl}
Piecewise bilinear envelopes for tensor product B--splines can be
constructed in complete analogy to the construction for tensor product
Bernstein polynomials. 

The difference operators need to take the non--equidistant spacing of the
Greville abscissae into account in a fashion similar to the univariate case
described in Section~\ref{sec:uni:splenv}.

For finite knot sequences, operators similar to $\diconv$ and $\diuni$ can
be constructed. If the knot sequences are infinite though, the analog of
$\diconv$ consists only of operators using the $3\times 3$ tensor product
mask shown in Figure~\ref{fig:tns:convmasks}, bottom right. As was pointed
out by Ulrich Reif~\cite{reif:99p}, these operators annihilate not only
bilinear functions and can therefore not be used to derive a bound on the
difference between a tensor product \Bspline and its control polygon.

The estimates $\lbnd{\ad}$ and $\ubnd{\ad}$ have to be obtained by the
subdivide--and--bound procedure from Section~\vref{sec:csi:sbproc}. There
are two possible strategies one can follow: to get the best possible
estimates, the control nets of the $\ad$ need to be subdivided as finely as
possible. The computation of $\lbnd{\ad}$ and $\ubnd{\ad}$ can take
considerable time, though. It is also possible to leverage (existing)
estimates for tensor product Bernstein polynomials of the same bidegree as
the \Bspline basis in question by converting the $\ad$ into tensor product
Bernstein polynomials, one for each mesh cell of the \Bspline control
polygon. 

\renewcommand{\berndegree}{\oldberndegree}



\begin{figure}[tbh]
  \begin{center}
    \begin{tabular}{cc}
        \includegraphics[width=.45\linewidth]{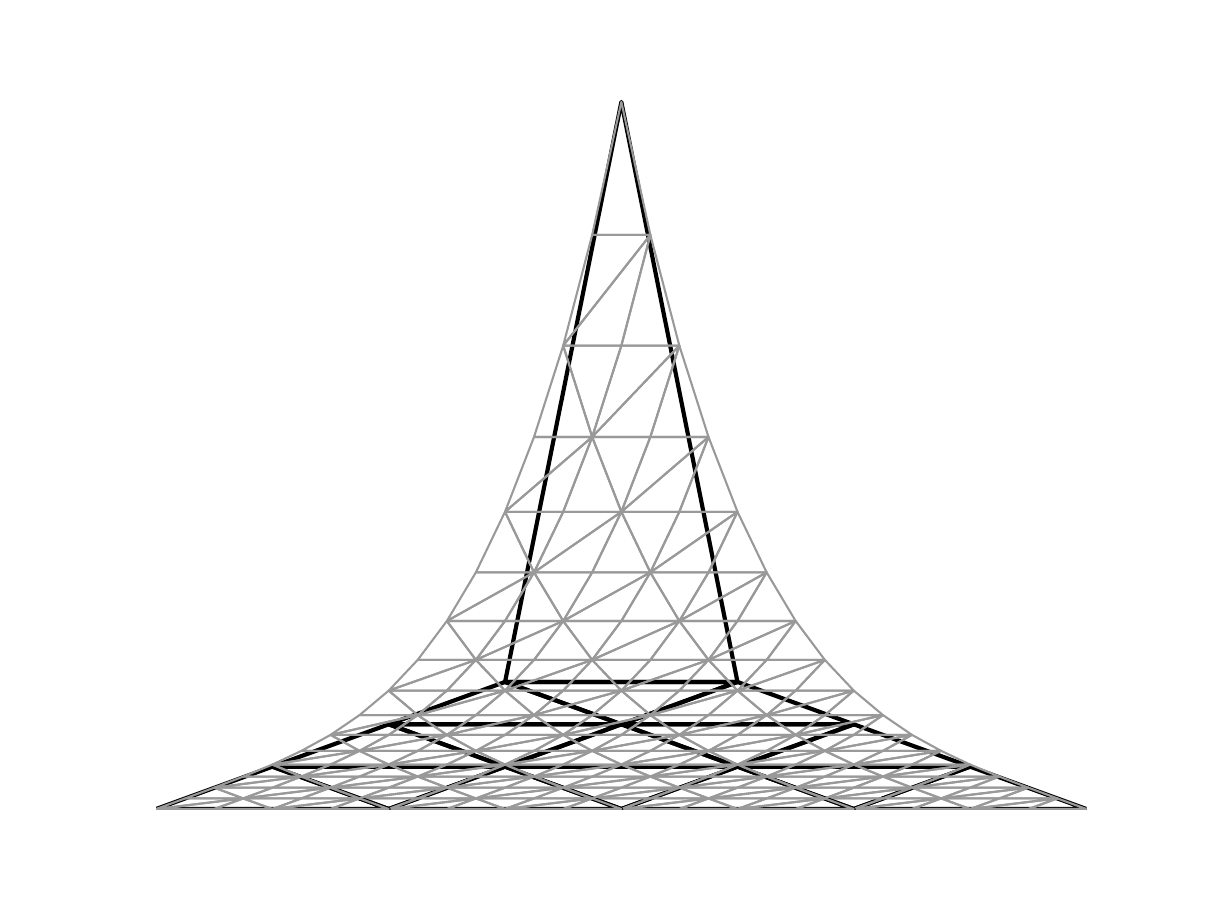}
      & 
        \includegraphics[width=.45\linewidth]{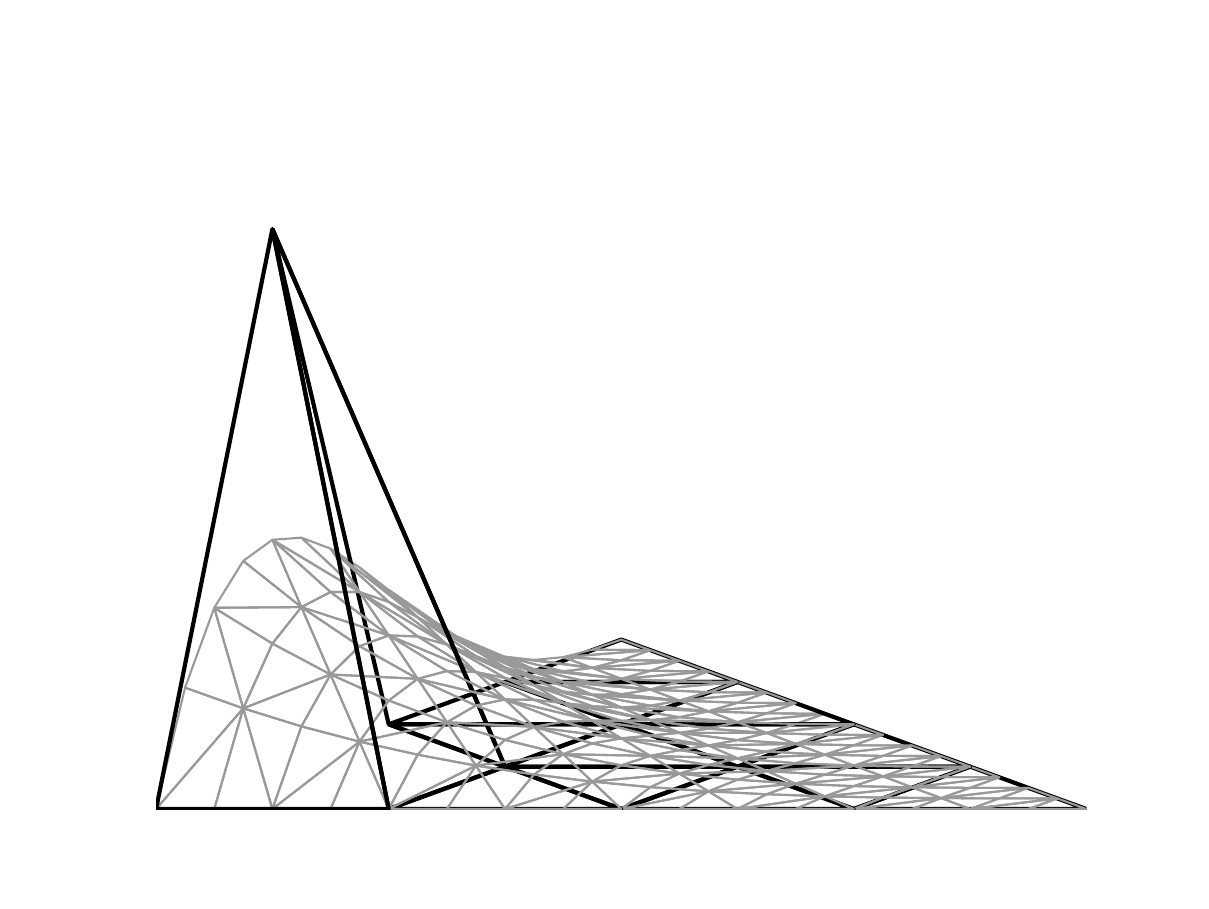}
      \\
        \includegraphics[width=.45\linewidth]{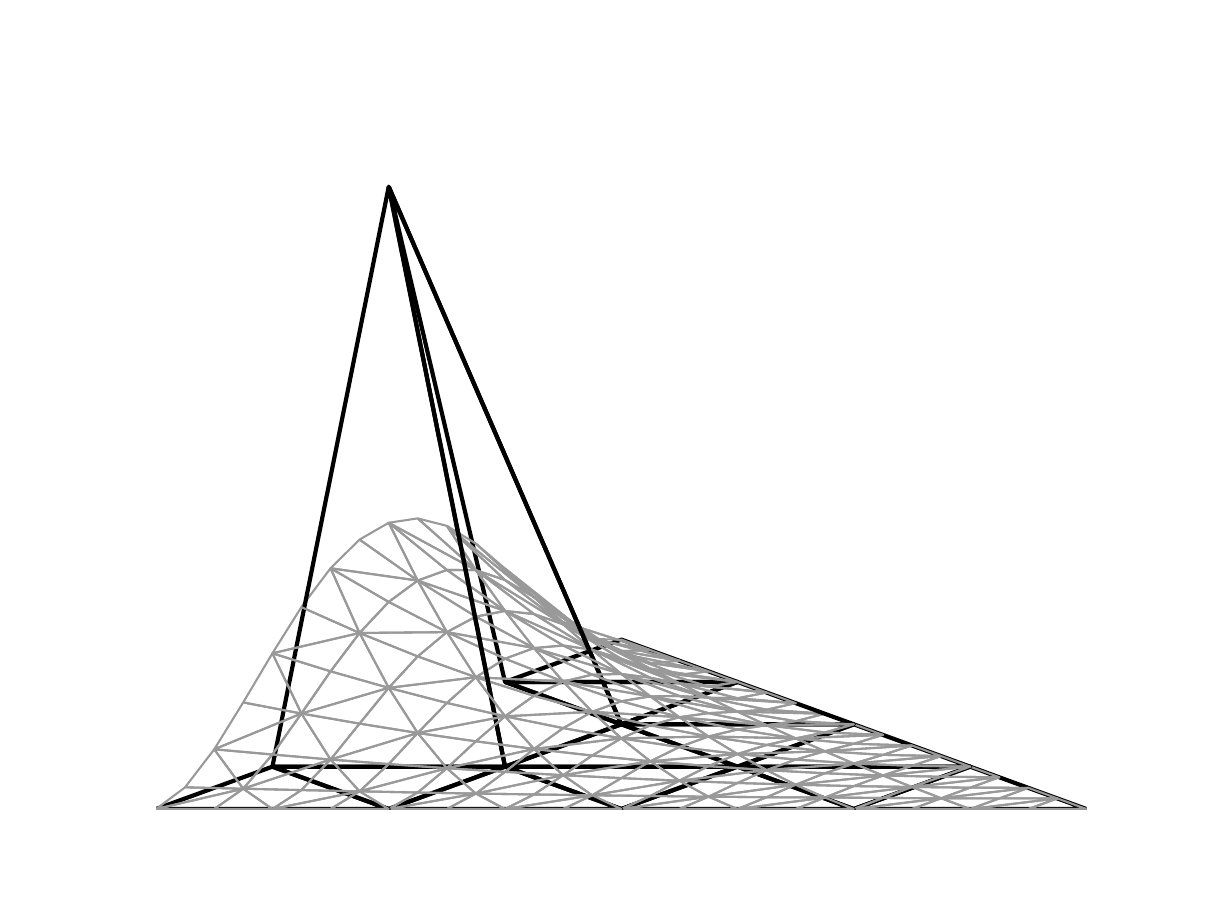}
      &
        \includegraphics[width=.45\linewidth]{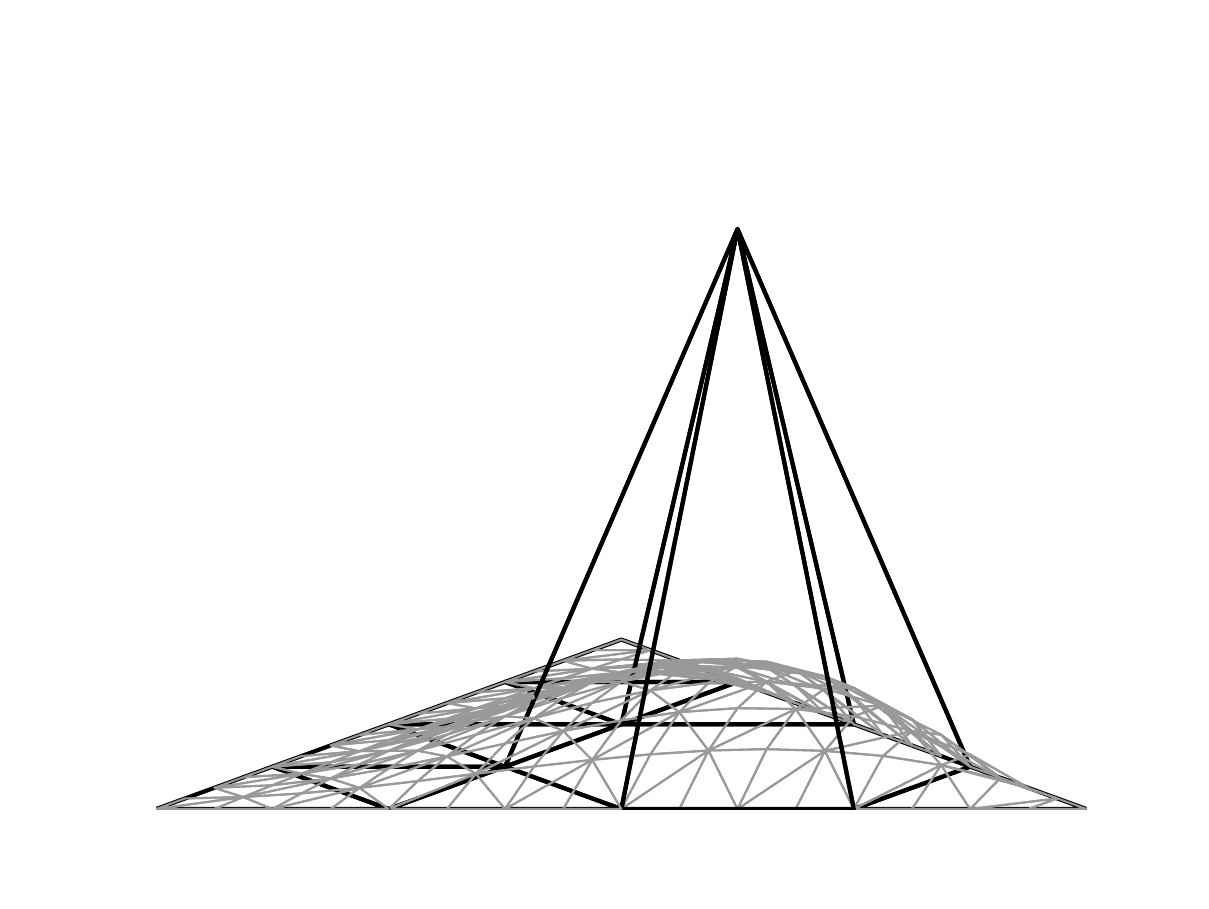}
    \end{tabular}
    \caption[Some \Beztris of degree~$4$]{Some \Beztris of degree~$4$ and
      their control polygons. The remaining basis functions follow from
      symmetry.} 
    \label{fig:tri:bbasis}
  \end{center}
\end{figure}

\section{\BEztris}
The \Beztris $\bern{\mi[i]}$ are the $\binom{d+2}{2}$ summands of the
multinomial equation
\begin{equation*}
  1 = (u_0+u_1+u_2)^d = \trisum[i] \binom{d}{\mi[i]} {\mi[u]}^{\mi[i]} =
  \trisum[i] \binom{d}{i_0} \binom{d-i_0}{i_1} {u_0}^{i_0} {u_1}^{i_1}
  {u_2}^{i_2}, 
\end{equation*}
where $\mi[u] = (u_0, u_1, u_2)$ with $u_0 + u_1 + u_2 = 1$, $\mi[i] =
(i_0, i_1, i_2)\in\natu_0^3$, and $\abs{\mi[i]} = i_0+i_1+i_2$. Their
properties, similar to the univariate Bernstein polynomials, include the
convex hull property and a recursion that serves as the basis for
deCasteljau's algorithm and their subdividability. See~\cite{farin:97,
  deboor:87} for an in--depth introduction to \Beztris.

\begin{figure}[tb]
  \begin{center}
    \includegraphics[width=.55\linewidth]{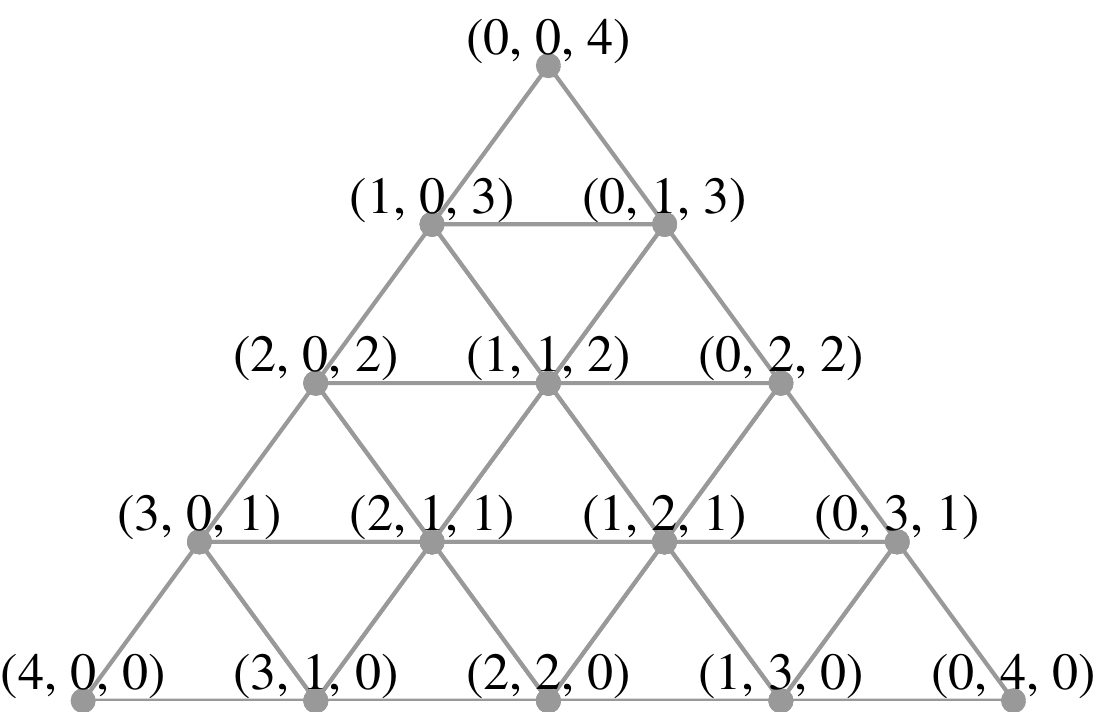}
    \caption[A cubic \Bezier triangle]{The control net of a cubic \Bezier
      triangle with the multiindices of the control points.}
    \label{fig:tri:cnet}
  \end{center}
\end{figure}

The \Beztriform of a bivariate polynomial $b$ of degree $d$ is
\begin{equation*}
  b(\mi[u]) = \trisum[i] \ve[\mi]b \bern{\mi}.
\end{equation*}
The $\ve[\mi]b$ are called the \Bezctrls of $b$.
The \Beztris are a basis of the space $\spc{B}$ of all bivariate
polynomials of total degree $d$. Usually, one considers these polynomials
only over the triangular domain
\begin{equation*}
  \domain = \setwith{(u_0, u_1)}{u_0,u_1\geq 0 \text{ and } u_0+u_1 \leq 1}.
\end{equation*}

\begin{figure}[b]
  \begin{center}
    \includegraphics[width=.6\linewidth]{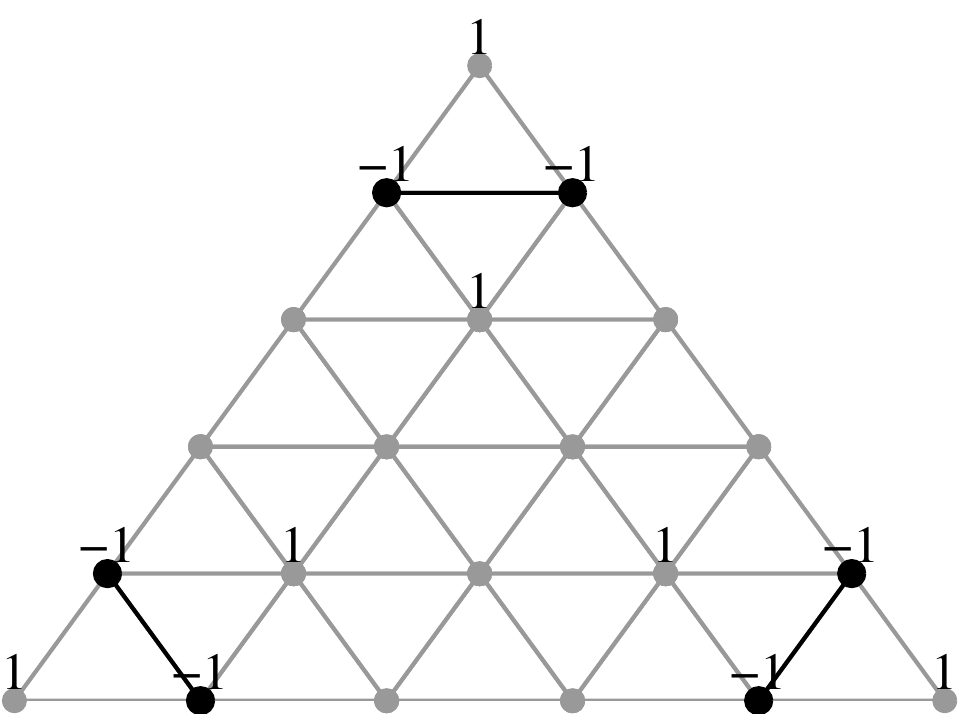}
    \caption[Mixed difference operators for \Beztris]{Some mixed
      differences $\protect\dimix$. The three operators are the ones
      corresponding to the three edges next to the corner control points.}
    \label{fig:tri:mixedop}
  \end{center}
\end{figure}

The \Bezcpoly of $b$ is the piecewise linear interpolant $Lb$ of the
control points $\ve[\mi]b$ at the Greville abscissae $\grev{\mi}$,
\begin{equation*}
  \grev{\mi} = (i_0/d, i_1/d) \in \domain, \qquad i_0 + i_1 + i_2 = d.
\end{equation*}
A basis for the space $\spc{H}$ of control polygons is formed by the
piecewise linear hat functions $\hatf[\mi]$ with $\hatf[\mi](\mi[j]) =
\P{\mi[i] = \mi[j]}$.

The space $\spc{H} \cap \spc{B}$ is the space of bivariate linear
functions, which has dimension $3$, so that $\rank(E-L) = n-3$ where
$n=\binom{d+2}{2}$ is the dimension of $\spc{B}$. In analogy to the
tensor product case, we associate one difference operator with each control
point except for the corner control points, the ones with indices
$(d,0,0)$, $(0,d,0)$, and $(0,0,d)$. For the remaining, non--corner,
control points, let $\tau$ map their indices bijectively into $\{0,\dots,
n-4\}$. 

The space of difference operators that annihilate linear functions is
spanned by the $3\binom{n}{2}$ linearly dependent \emph{mixed differences}
$\dimix[k]$. Each $\dimix[k]$ corresponds to one interior edge of the
control polygon and involves only the two control points on that edge and
the two control points directly across the edge as shown in
Figure~\ref{fig:tri:mixedop}.  The operators $\dimix$ measure the ``kink''
between triangles in the control mesh. A \Beztri $b$ is convex if $\dimix b
\geq 0$, i.e., if the control mesh curls upwards across each interior edge.
Reif~\cite{reif:99} computes \Holder bounds based on these operators.

\begin{figure}[tb]
  \begin{center}
    \begin{tabular}{cc}
      \includegraphics[width=.45\linewidth]{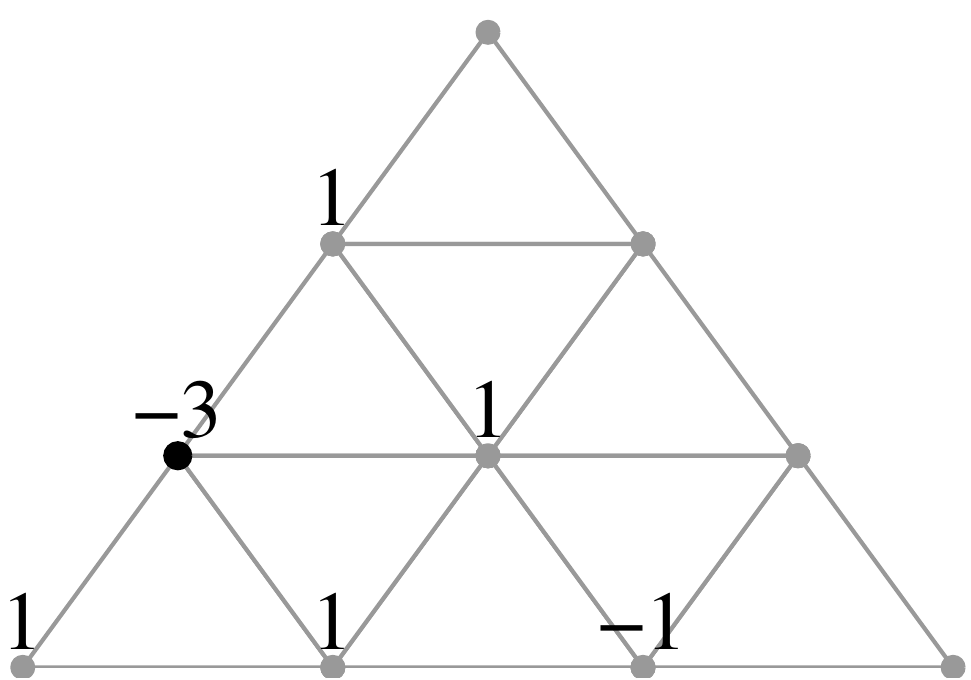}
      & \includegraphics[width=.45\linewidth]{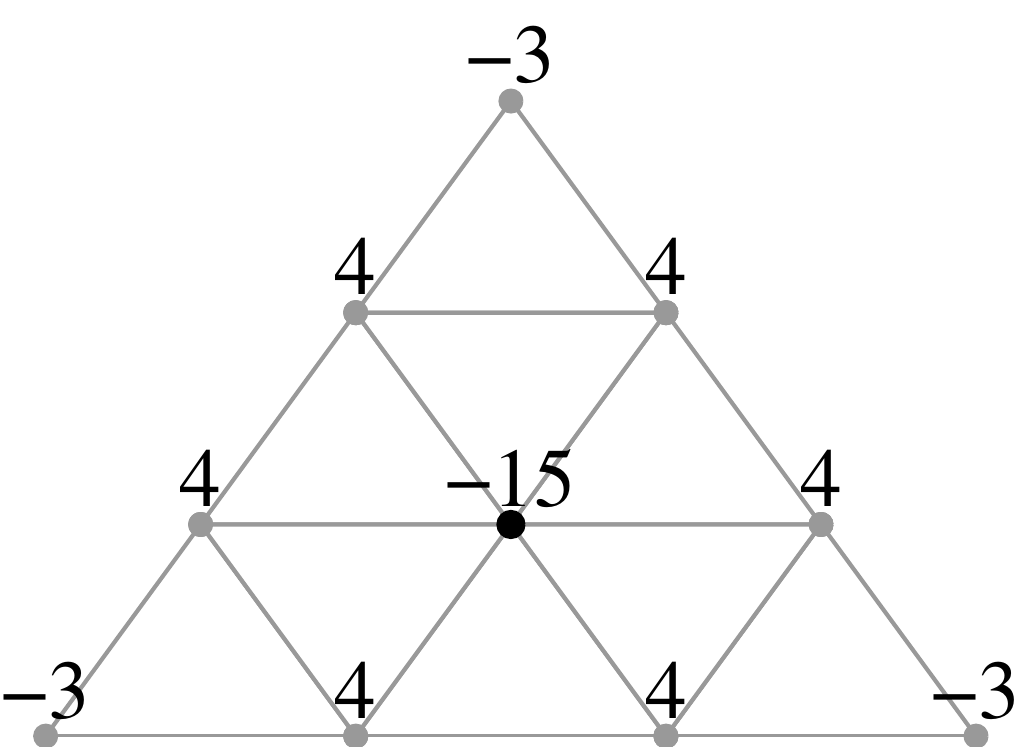}
    \end{tabular}
    \caption[Convex operators for \Beztris]{The operators $\protect\diconv$
      yielding a convex \Diffbasis $\ad$. Shown are an operator on the
      boundary \emph{(left)} and an operator in the interior \emph{(right)}
      and their corresponding control points \emph{(black circles)}.}
    \label{fig:tri:convops}
  \end{center}
\end{figure}

\begin{figure}[b]
  \begin{center}
    \begin{tabular}{cc}
      \includegraphics[width=.47\linewidth]{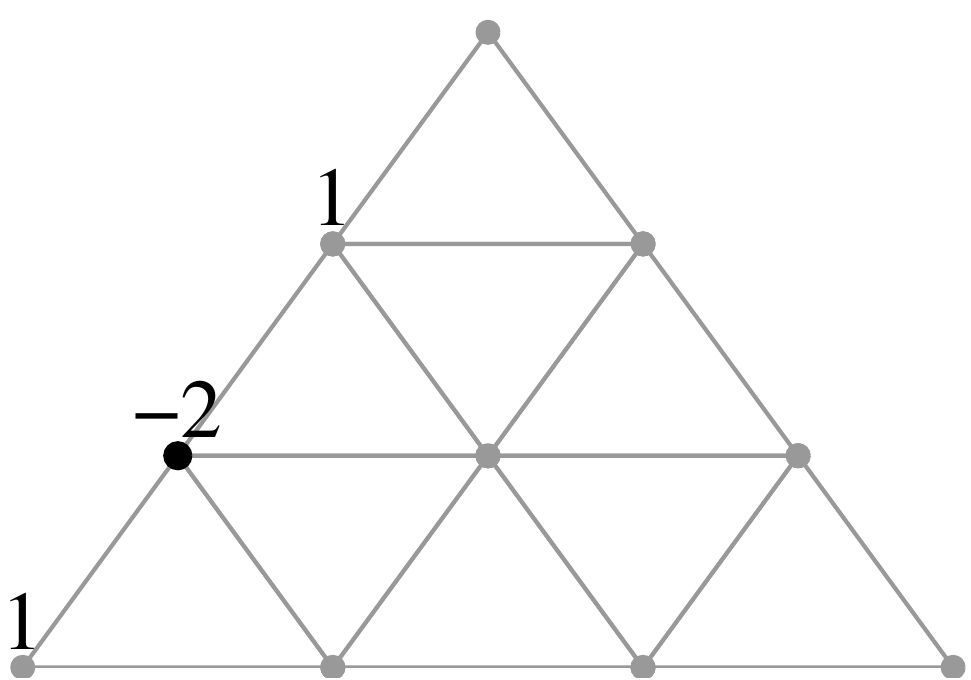}
      & \includegraphics[width=.47\linewidth]{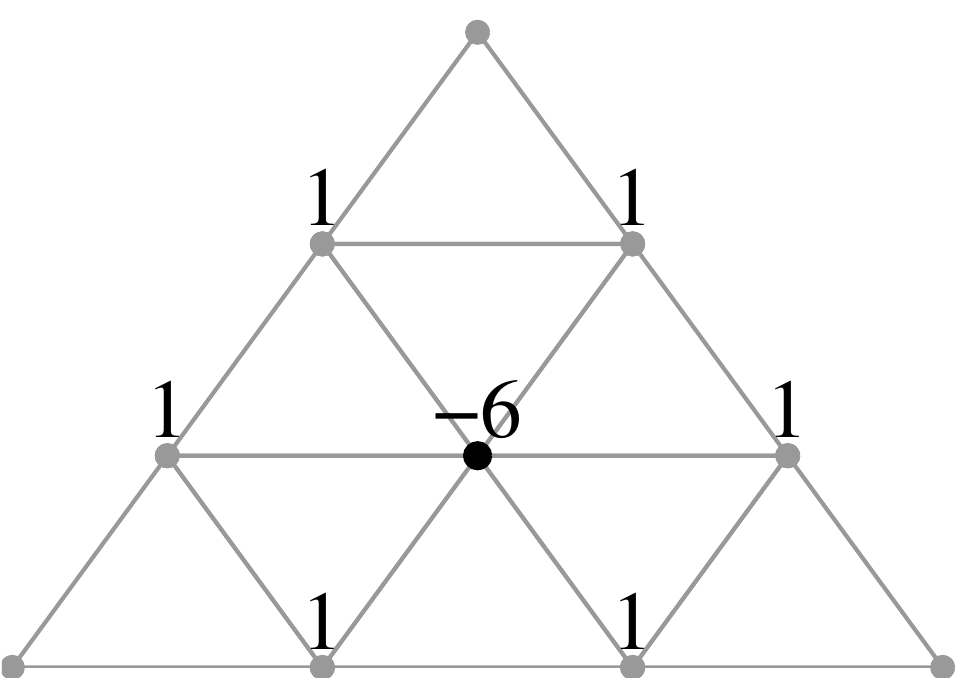}
    \end{tabular}
    \caption[Simple operators for \Beztris]{The operators $\protect\dilapl$
      on the boundary \emph{(left)} and in the interior \emph{(right)}.}
    \label{fig:tri:laplops}
  \end{center}
\end{figure}

\subsection{A directionally convex basis \texorpdfstring{$\protect\ad$}{K}}
The operators $\diconv$ shown in Figure~\ref{fig:tri:convops} yield a
directionally convex \Diffbasis $\ad$. Experimentation with a computer
algebra system shows that these operators have the smallest support
possible.

The control nets of the functions $\ad$ do not have a simple closed--form
representation.

Because of their convexity, the functions $\ad$ can be estimated from above
by their piecewise linear interpolant and from below by their control net.
Similar to the tensor product case, the resulting bounds are poor and need
to be improved by the subdivide--and--bound procedure from
Section~\ref{sec:csi:sbproc} on page~\pageref{sec:csi:sbproc}. The second
row of Figure~\ref{fig:tri:envxmpl} shows some functions and their
envelopes based on $\diconv$.

\subsection{Using simple difference operators}
We can also compute envelopes using the operators depicted in
Figure~\ref{fig:tri:laplops}. These operators are particularly simple:
boundary operators are univariate second differences along that boundary,
while the interior operators are the ``umbrella'' or discrete Laplace
operators.

The functions $\ad$ with $\dilapl \ad = I$ are not convex and have to be
estimated numerically using the subdivide--and--bound procedure from
Section~\ref{sec:csi:sbproc} on page~\pageref{sec:csi:sbproc}. The min--max
criterion applied to the control nets of the functions $\ad$ yields an
initial estimate on the range of the $\ad$ for this procedure.

The third row of Figure~\ref{fig:tri:envxmpl} shows some functions and
their envelopes based on these simple differences $\dilapl$.

\setlength{\fh}{.24\textheight}
\setlength{\fw}{.47\linewidth}
\begin{figure}[tbp]
  \begin{center}
    \begin{tabular}{cc}
      \includegraphics[height=\fh, width=\fw]{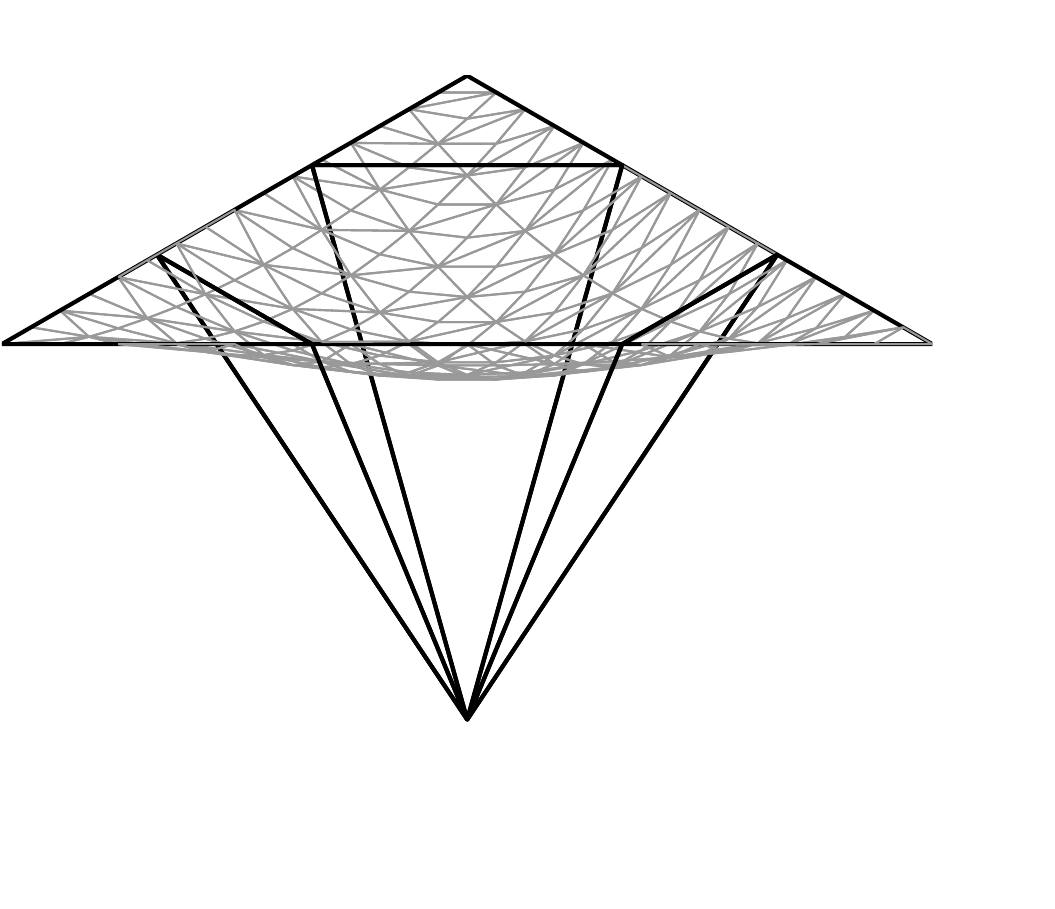}
      & \includegraphics[height=\fh, width=\fw]{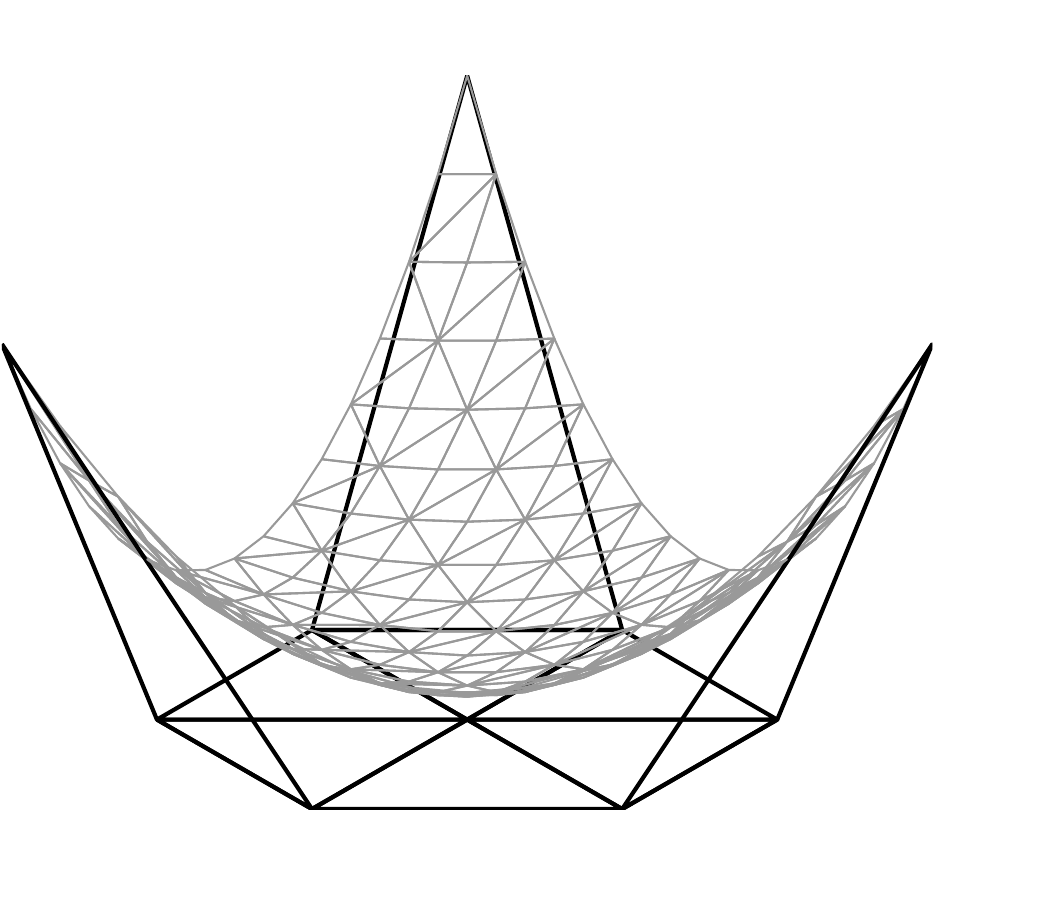} \\
      \includegraphics[height=\fh, width=\fw]{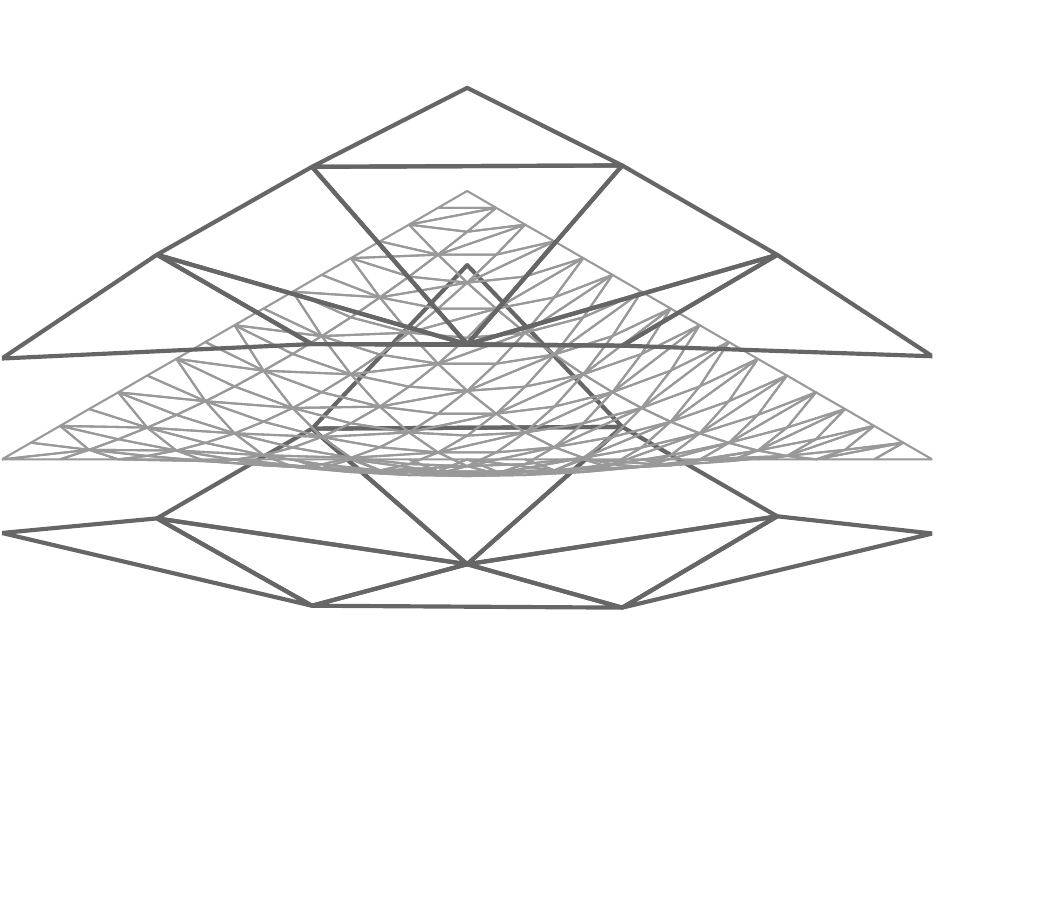}
      & \includegraphics[height=\fh, width=\fw]{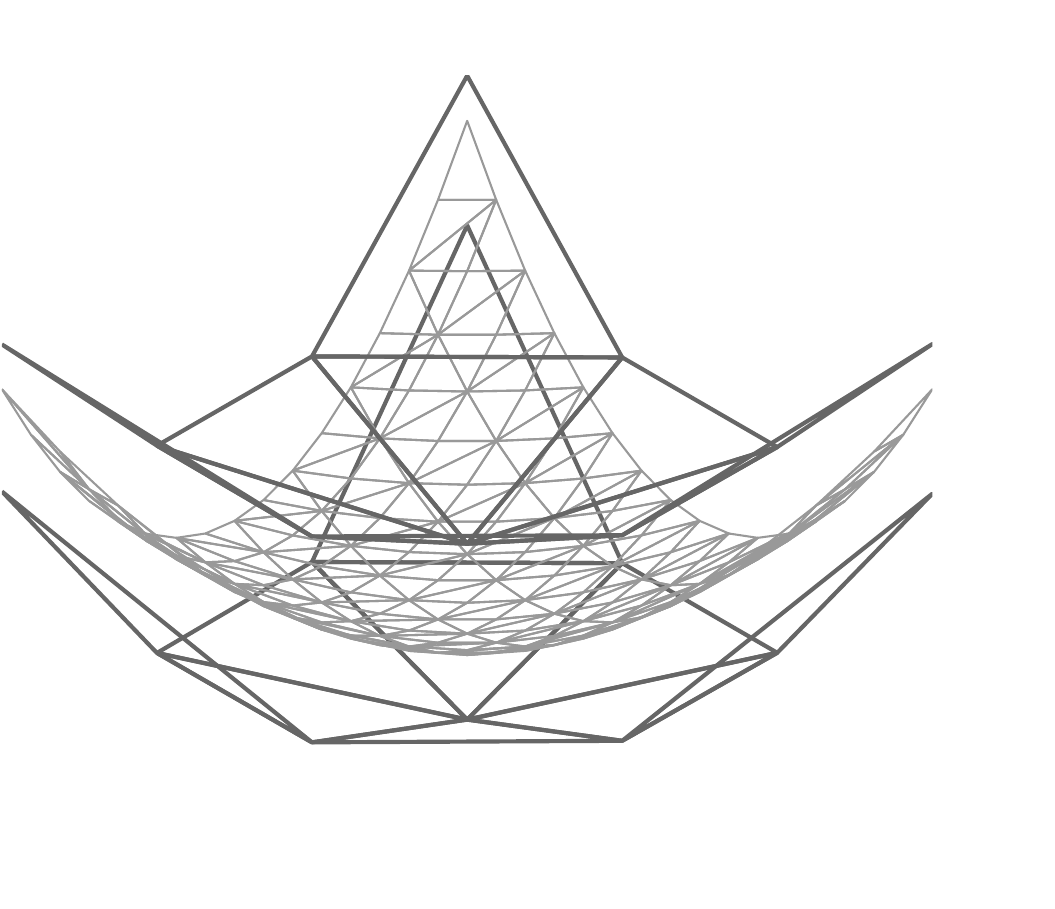} \\
      $ w = 0.75 $ & $ w=0.58$ \\
      \includegraphics[height=\fh, width=\fw]{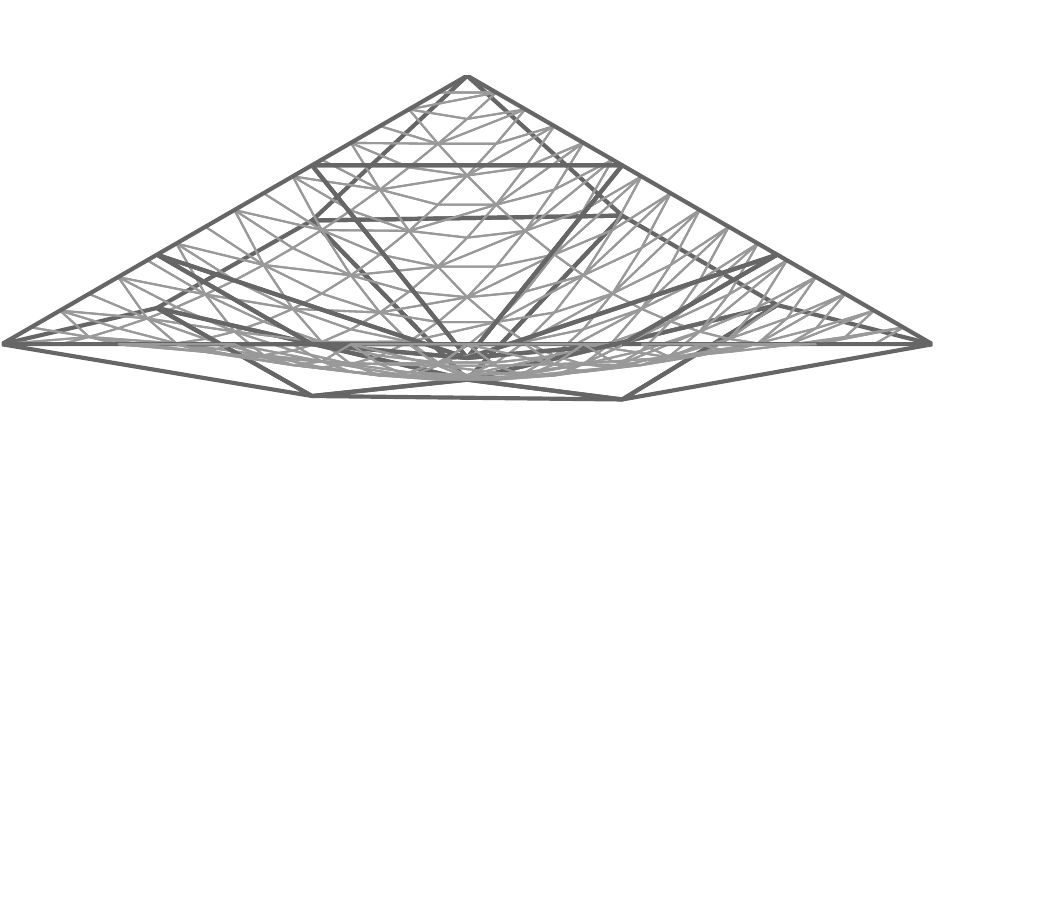}
      & \includegraphics[height=\fh, width=\fw]{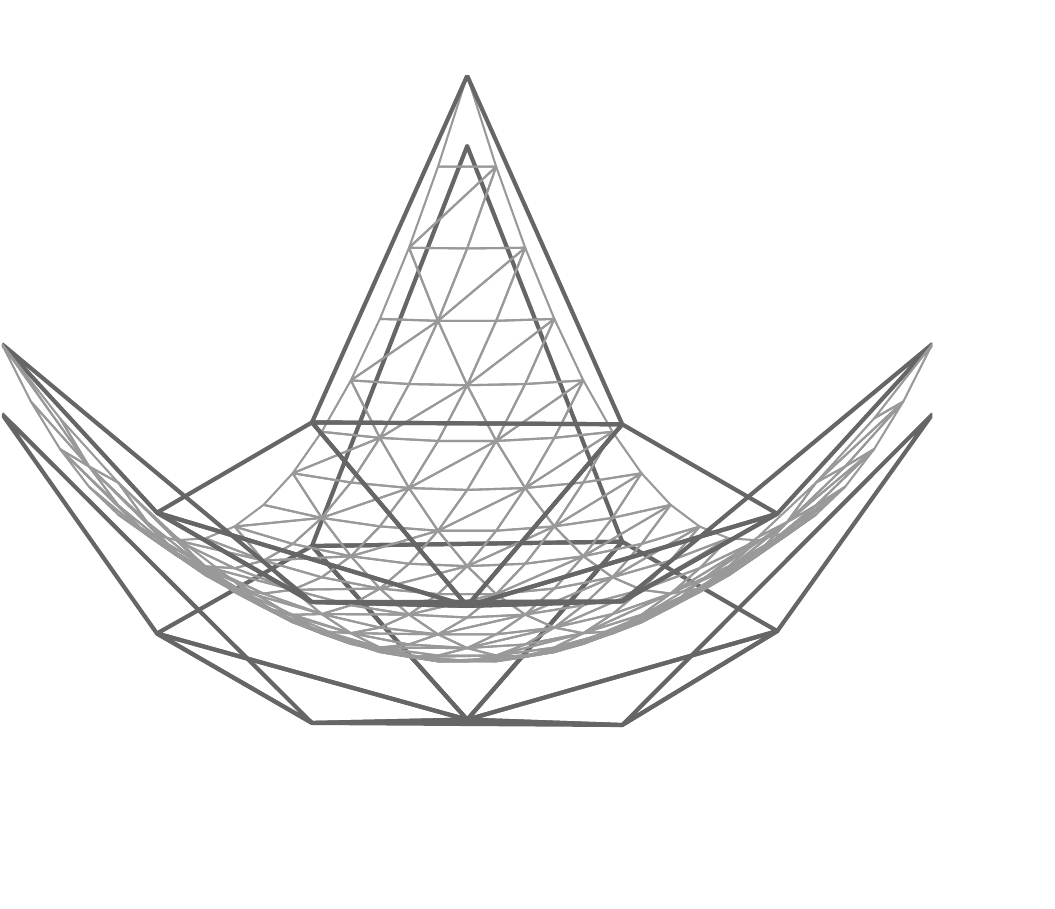} \\
      $ w=0.12$ & $ w=0.29$
    \end{tabular}
    \caption[Examples of envelopes for \Beztris]{The \Beztri
      $-\bern[3]{(1,1,1)}$ \emph{(left column)} and the \Beztri
      $\bern[3]{(3,0,0)}+\bern[3]{(0,3,0)}+\bern[3]{(0,0,3)}$ \emph{(right
        column)}. The first row shows the function and its control polygon,
      the second row shows the function and its envelope based on
      $\protect\diconv$, and the third row shows the function and its
      envelope based on $\protect\dilapl$. The value $w$ gives the maximal
      width of the respective envelope.}
    \label{fig:tri:envxmpl}
  \end{center}
\end{figure}


\chapter{One--sided constructions}
\label{chp:sup}

Many industrial applications require the construction of smooth paths that
avoid certain forbidden regions. A typical example is the path of a cutting
tool which must stay away from the surrounding machine to avoid damage to
tool and machine. Another is controlling a robot moving through a maze. A
third is graph layout \cite{dobkin:98}.
 
The rich toolkit of computational geometry delivers permissible piecewise
linear paths in these situations (see e.g.\ the references in Chapter 13 of
\cite{deberg:97}).  However, many physical applications demand a smoother path,
for example a path that is tangent continuous or even has a continuously
varying curvature. The (offset) path of the cutting tool, for example, must
be parametrically curvature--continuous to avoid jumps in the acceleration
that would strain or damage the driver motors.  

\begin{detail}
Creating smooth curves that approximate given
data is a standard task of geometric design.  The challenge therefore lies
in effectively combining the solutions provided by computational geometry
and geometric design.  Specifically, what is needed and developed in this
chapter, based on some new insights in spline theory, is a postprocessing
scheme that \emph{smoothes edges to one side} distributing change in
direction and speed more evenly while preserving the essential quality of
the series of straight edges generated by the computational geometry
routines as upper hulls, edges of a binary space partition, parts of
triangulations, road maps or visibility graphs.
\end{detail}

\begin{figure}[t]
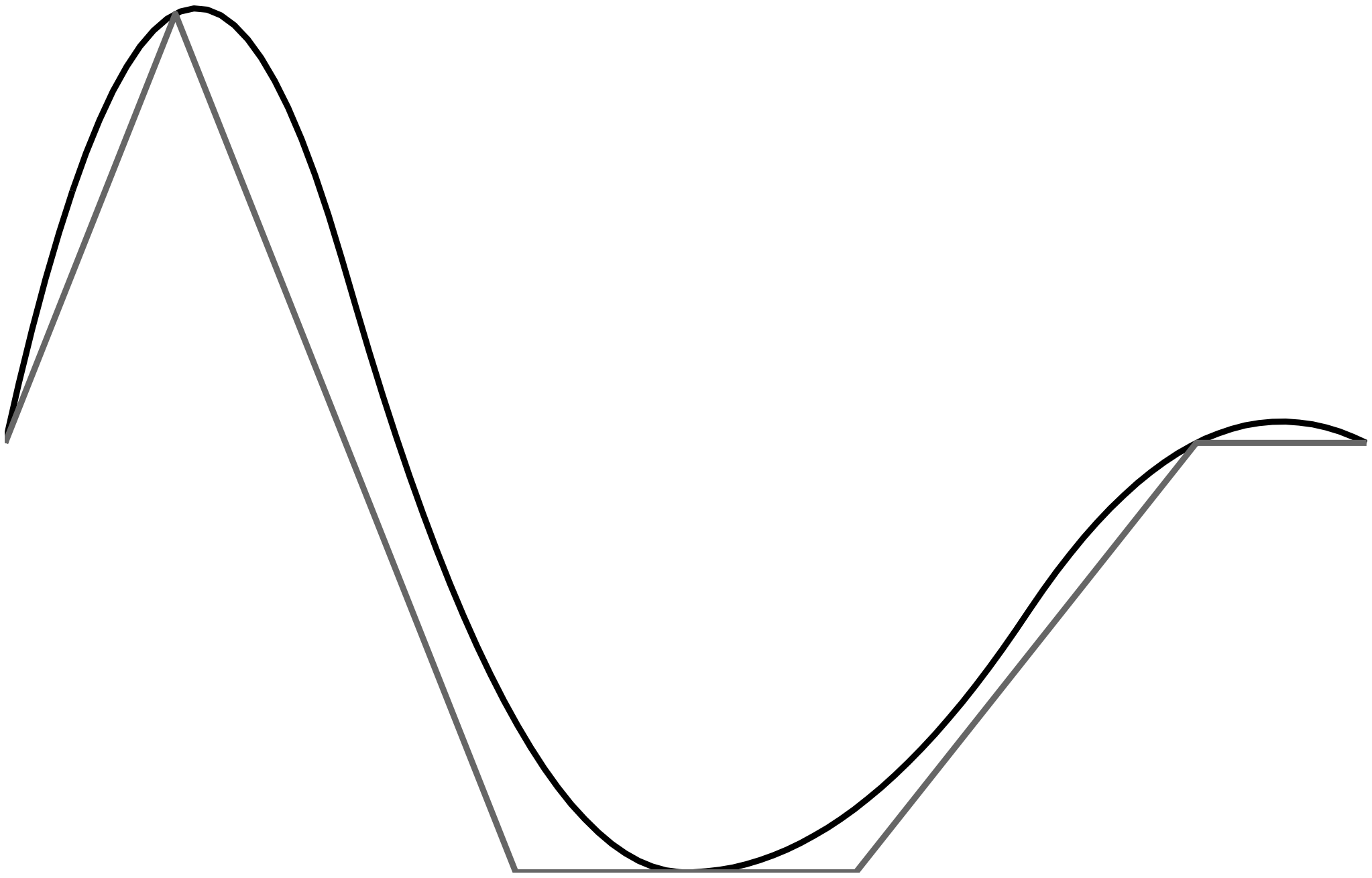

  \begin{center}
    \incgrph{images/introlift}
    \caption[The \Support problem]{The \Support problem: given an input
      polygon $\lo$ {\sl (grey)} find a spline {\sl (black)} that stays
      above but close to $\lo$.}
    \label{fig:introlift}
  \end{center}
\end{figure}

\begin{figure}[t]
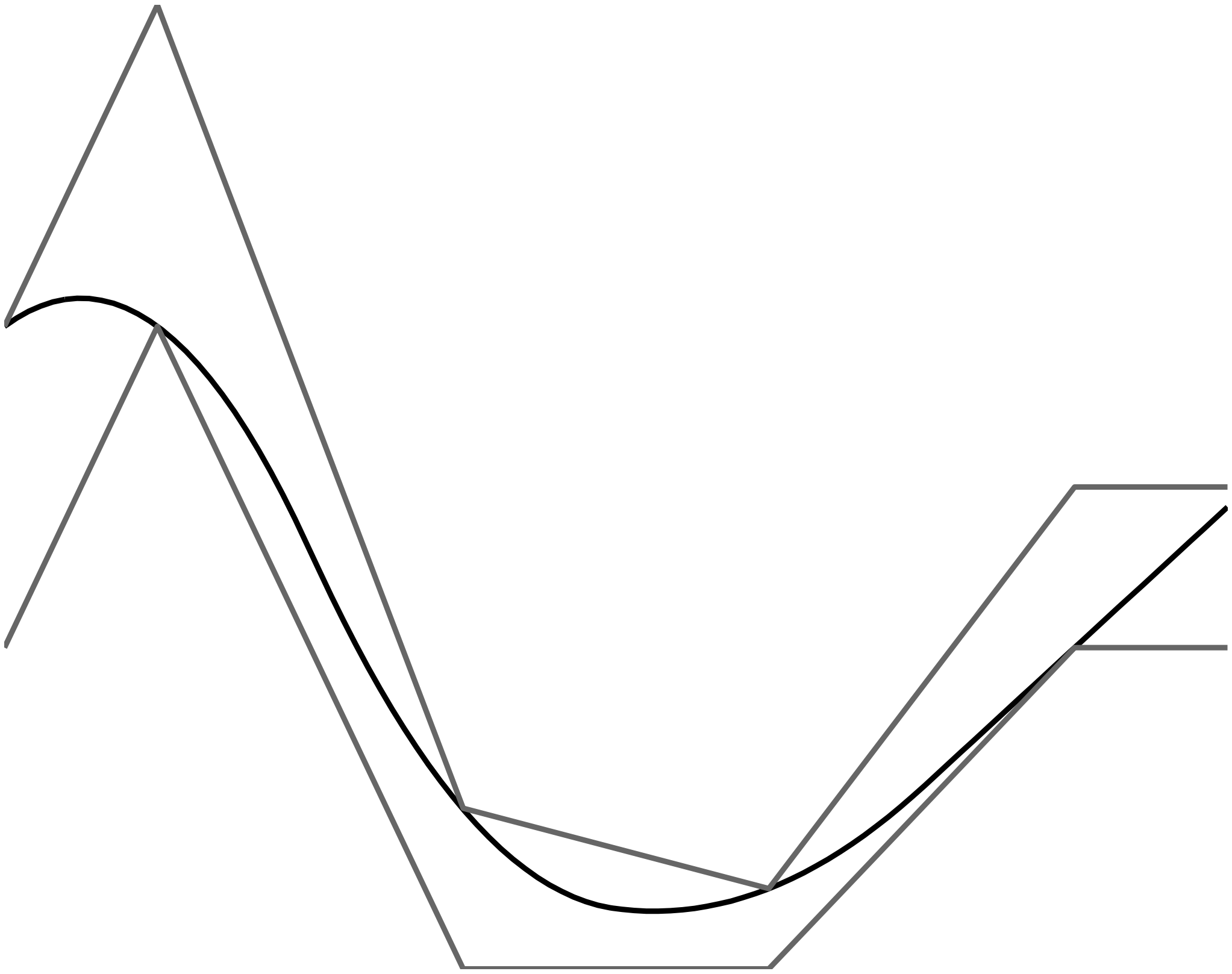

  \begin{center}
    \incgrph{images/introsqueeze}
    \caption[The \Channel problem]{The \Channel problem: given two
      non--intersecting input polygons $\lo$ and $\hi$ {\sl (grey)}, find a
      spline {\sl (black)} that stays between $\lo$ and $\hi$.}
    \label{fig:introsqueeze}
  \end{center}
\end{figure}

\section{The \Support and \Channel problems}
We formulate and give practical algorithms for two basic problems,
\Support\ and \Channel.  Both problems are stated in terms of spline
\emph{functions} rather than planar parametric curves.  For physically
motivated path problems, the functional notion of continuity is more
appropriate than the notion of geometric continuity.  A parametric problem
can be reduced to a functional problem by independently constructing
functions for each coordinate or by recasting it in polar coordinates if
the input polygon is star--shaped.

The term ``close'' in the following statement of the two basic problems is
made precise in Section \ref{sec:solving}.  For both problems, we assume
that a knot sequence \knotseq is given and that the desired spline is to be
constructed over this knot sequence.
\begin{description}
\item[\Support] Given a piecewise linear function $\lo$ (the \emph{input
    polygon}) with vertices $(\lox[i], \lo[i])$ and $\lox[0] < \lox[1] <
  \dots < \lox[\lolast]$, construct a spline function $b$ of a given degree
  and smoothness that on the interval $[\lox[0], \lox[\lolast]]$ stays
  close to and entirely above or on the input polygon.
\item[\Channel] Given two non--intersecting input polygons $\lo < \hi$ with
  vertices $(\lox[i], \lo[i])$ and $(\hix[i], \hi[i])$, construct a spline
  function $b$ that stays between $\lo$ and $\hi$.
\end{description}
We write \SupportA{t} and \ChannelA{t} to indicate over which knot sequences
the problems are to be solved.

The main difficulty in solving \Support and \Channel is that they are
\emph{continuous problems}: we have constraints of the form $\lo(t) \leq
b(t)$ respectively $\lo(t) \leq b(t) \leq \hi(t)$.  We avoid solving these
continuously constrained feasibility problems by recasting \Support and
\Channel in terms of piecewise linear envelopes.  To solve \Support it
suffices to find a spline $b$ whose lower envelope $\lenv[b]$ lies above
the input polygon. Similarly, we can solve \Channel by finding a spline whose
envelope stays inside the channel formed by $\lo$ and $\hi$. This lets us
solve \Support and \Channel by linear, respectively quadratic programming
depending on what additional properties we would like to enforce.

\begin{figure}[ht]
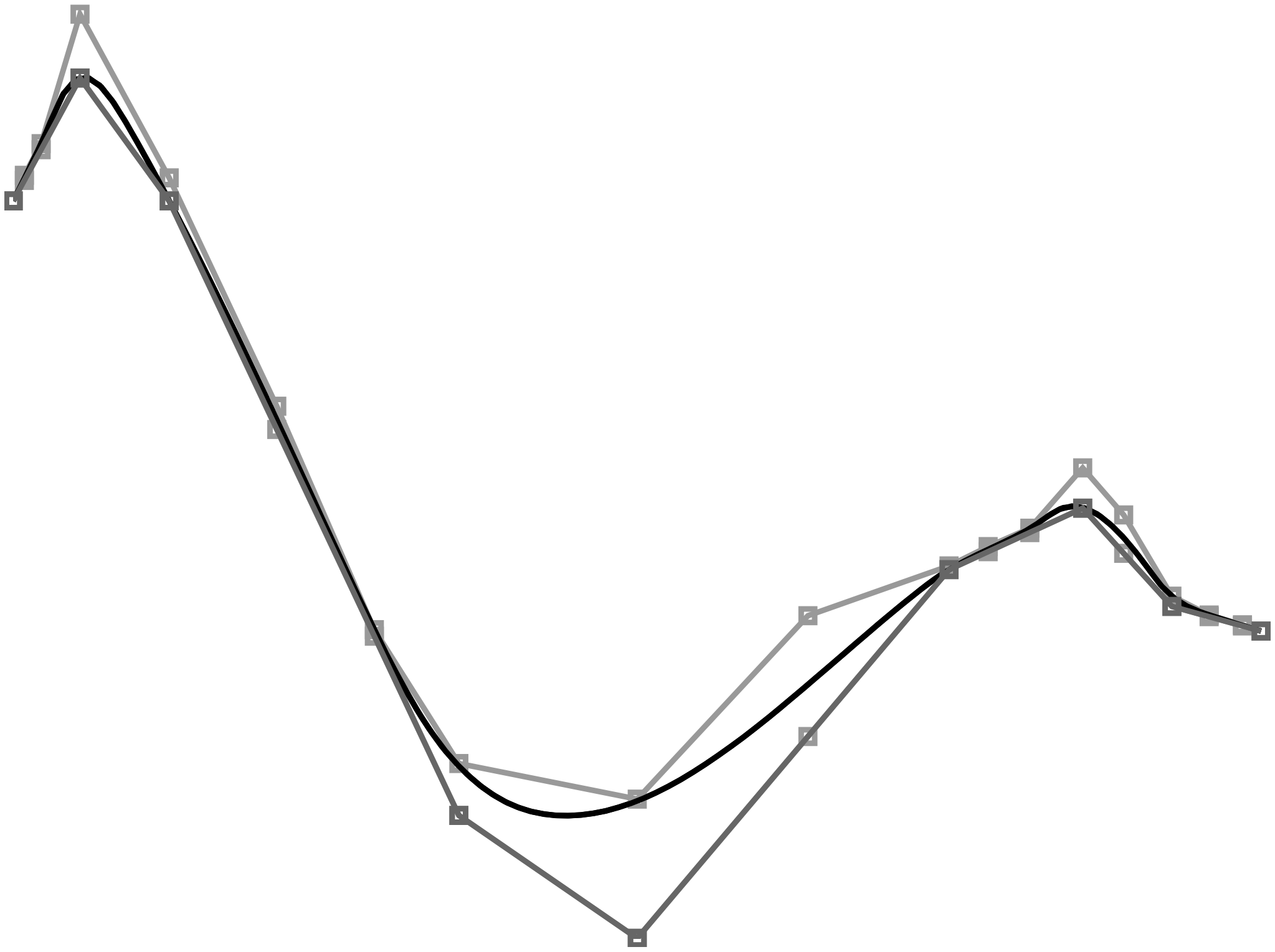

  \begin{center}
    \incgrph{images/seat1}
    \caption[A quadratic solution to the \Support problem]{A solution to
      the \Support problem. The constructed quadratic spline {\sl (black)}
      lies above the input polygon {\sl (dark grey)}. The lower part of the
      envelope {\sl (light grey)} is not visible since it matches the input
      polygon exactly.}
    \label{fig:seat}
  \end{center}
\end{figure}

\subsection{Prior work}
Approximation theory has long considered the closely related problems of
\emph{one--sided approximation} and \emph{two--sided approximation}.  Based
on Buck's seminal ``Applications of Duality in Approximation Theory''
\cite{buck:65}, DeVore \cite{devore:68} established the close relation of
one--sided approximation to quadrature formulas with nonnegative
coefficients and gives a Remez-type algorithm for determining a (unique)
solution.  This, however, is based on the assumptions that the function to
be one--sidedly approximated is differentiable, and that approximands form
a strong Chebyshev space. Neither assumption holds for the problems of
interest in this chapter. Mangasarian and Schumaker~\cite{mangasarian:69}
formulate necessary and sufficient conditions for continuously constrained
two--sided approximation problems that guarantee the existence and
uniqueness of a solution. Thirty more years have seen a rich body of
literature concerning one-- and two--sided approximation.

The state of the art has been collected in the monograph \cite{pinkus:89}
which also offers algorithms in its last chapter.  The reader may check
however, that the proposed procedures do not fall into the realm of
practical computing in that they rely on a discretization refinement
without a bound on the size of the subproblems. Termination is not
guaranteed other than that a subsequence must exist that converges. To
quote the author \cite{pinkus:89}, page 181, ``Suffice to say that
convergence is generally very slow, at least in theory''.

This chapter does not solve the hard problems of \emph{one--sided
  approximation} as formulated by the approximation theorists --- we are
satisfied with an efficiently computable and tight approximation with a
small, quantifiable error, while the approximation theorist looks to
establish optimality and uniqueness.  We hope to make this difference clear
by calling the problems \Support and \Channel rather than one--sided
approximation and two--sided approximation.

\begin{figure}
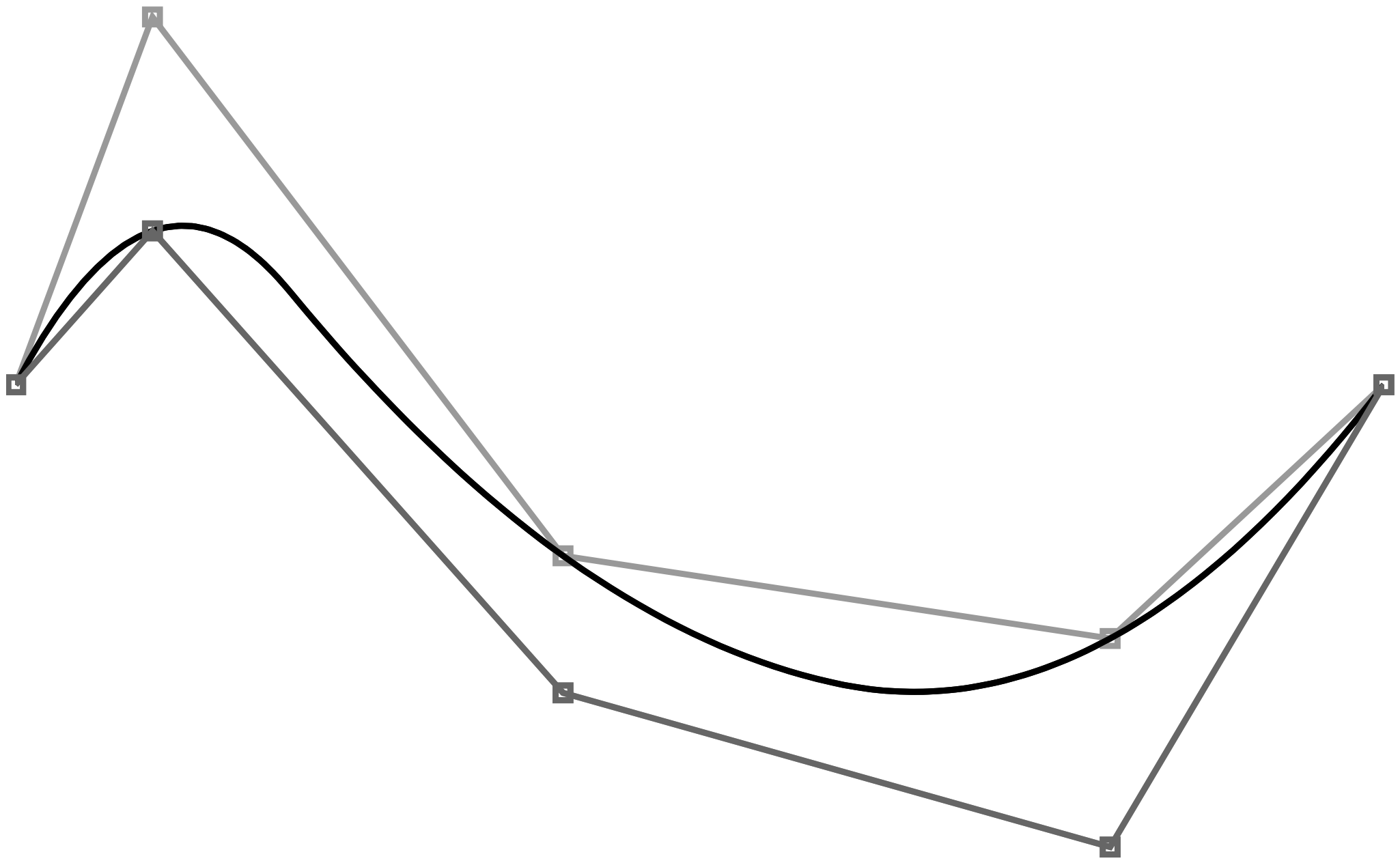

  \begin{center}
    \incgrph{images/wiggle1}
    \caption[A cubic solution to the \Support problem]{A solution to the
      \Support problem. The constructed cubic spline {\sl (black)} lies
      above the input polygon {\sl (dark grey)}. The envelope {\sl (light
        grey)} matches the input polygon in its lower part.}
    \label{fig:wiggle}
  \end{center}
\end{figure}

In ``A path router for graph drawing''~\cite{dobkin:98}, Dobkin, Gansner,
Koutsofios and North derive interpolating piecewise cubic curves in
B\'ezier form (Catmull-Rom splines) from the shortest path polyline to
trace out a once differentiable path around obstacles.  After construction,
the path is checked for admissibility (non-intersection with the forbidden
region) and recomputed with more curve pieces where it fails.  In contrast,
our approach below uses {\it a priori} bounds and supports the full gamut
of spline representations.

Opfer and Oberle~\cite{opfer:88} have addressed a related problem: that of
finding a natural cubic spline that interpolates given values and stays
inside a polygonal channel. They derive necessary conditions for a solution
through a theorem from control theory; based on this characterization, an
iterative, Newton--type algorithm is constructed that inserts additional
knots into an initial interpolant and optimizes the location of the
additional knots according to the necessary conditions for the
solution. Oberle and Opfer~\cite{oberle:98} extends these results to
natural quintic splines.

\section{Solving \Support and \Channel}
\label{sec:solving}
With the piecewise linear envelope for splines derived in
Section~\vref{sec:uni:splenv}, \Support and \Channel can be formulated as
feasibility problems with linear constraints.  Specifically, let a knot
sequence $t_0 \leq t_1 \leq \dots \leq t_{m+d}$ for a spline of degree $d$
with $m+1$ control points be given and recall that $\grev{i} =
\sum_{j=i+1}^{i+d} \knot_j/d$ is the abscissa of the $i$--th control point
(see Algorithm~\ref{algo:knotseq} below for a default choice).  The
constraints for \Support ensure that the lower envelope of the spline stays
above the input polygon. The constraints for \Channel ensure that the
envelope of the spline stays between the input polygons.

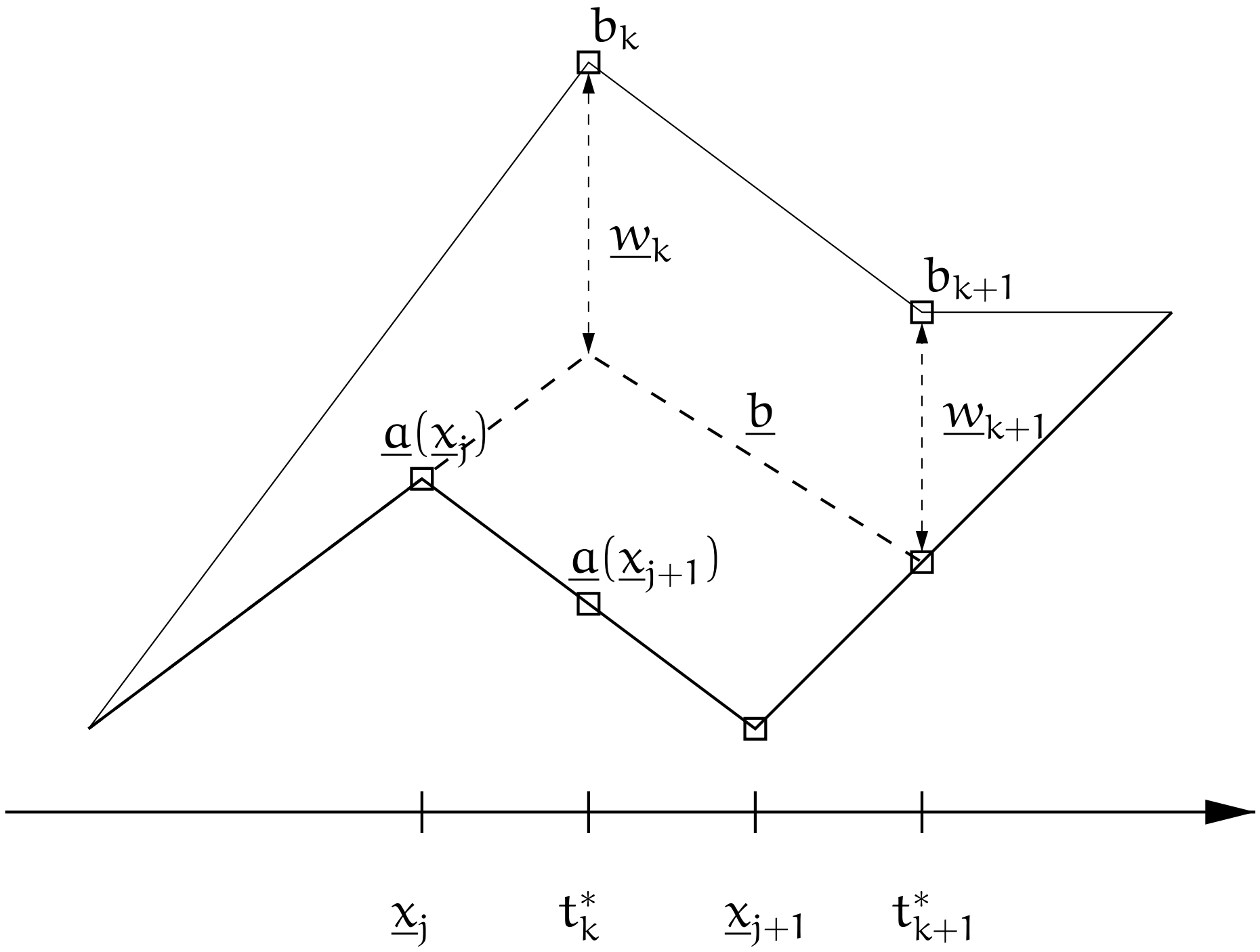
\begin{figure}[ht]
  \begin{center}
{
\newcommand{\La}{$\lox_j$}
\newcommand{\Lb}{$\grev{k}$}
\newcommand{\Lc}{$\lox_{j+1}$}
\newcommand{\Ld}{$\grev{k+1}$}
\newcommand{\Le}{$\loe$}
\newcommand{\Lf}{$\lom_k$}
\newcommand{\Lg}{$\lom_{k+1}$}
\newcommand{\Lh}{$\ve[k]b$}
\newcommand{\Li}{$\ve[k+1]b$}
\newcommand{\Lj}{$\lo(\lox_j)$}
\newcommand{\Lk}{$\lo(\lox_{j+1})$}
\begin{tikzpicture}[x=0.00053333in, y=0.00053333in,
    lbl/.style={anchor=base west, inner sep=0pt,
      font=\fontsize{14}{16.8}\selectfont},
    ctrl/.style={thick},
    dims/.style={thin, dash pattern=on 0.04in off 0.04in},
    envelope/.style={thick, dash pattern=on 0.064in off 0.064in}]
  \useasboundingbox (0,-10) rectangle (9066,6635);

  \draw[thick] (633,1425) -- (3033,3225) -- (5433,1425) -- (8433,4425);
  \draw[thin] (633,1425) -- (4233,6225) -- (6633,4425) -- (8433,4425);

  \draw[thick] (33,825) -- (9033,825);
  \fill (8673,735) -- (9033,825) -- (8673,915) -- cycle;
  \foreach \x in {3033,4233,5433,6633}
    \draw[thick] (\x,975) -- (\x,675);

  \foreach \p in {(4233,6225),(6633,4425),(3033,3225),
                  (4233,2325),(5433,1425),(6633,2625)}
    \draw[ctrl] \p ++(-75,-75) rectangle ++(150,150);

  \draw[dims] (6633,2700) -- (6633,4350);
  \fill (6588,2850) -- (6633,2700) -- (6678,2850) -- cycle;
  \fill (6678,4200) -- (6633,4350) -- (6588,4200) -- cycle;
  \draw[dims] (4233,6150) -- (4233,4125);
  \fill (4278,6000) -- (4233,6150) -- (4188,6000) -- cycle;
  \fill (4188,4275) -- (4233,4125) -- (4278,4275) -- cycle;

  \draw[envelope] (633,1425) -- (4233,4125) -- (6633,2625);

  \node[lbl] at (4008,0)    {\Lb};
  \node[lbl] at (2808,0)    {\La};
  \node[lbl] at (6408,0)    {\Ld};
  \node[lbl] at (6633,4575) {\Li};
  \node[lbl] at (4383,4875) {\Lf};
  \node[lbl] at (5208,0)    {\Lc};
  \node[lbl] at (4233,6375) {\Lh};
  \node[lbl] at (2733,3450) {\Lj};
  \node[lbl] at (4083,2550) {\Lk};
  \node[lbl] at (5358,3600) {\Le};
  \node[lbl] at (6783,3600) {\Lg};
\end{tikzpicture}
}
    \caption[Variables of the constraint formulation]{Variables of the
      constraint formulation.  Input polygon {\sl (thick)}, lower envelope
      {\sl (dash-dotted)} and control polygon {\sl (thin)}.}
    \label{fig:constraint}
  \end{center}
\end{figure}

\subsection{Constraints}
The lower constraints $\loconstr$ on the $2m$ unknowns $\ve[i]b$ and $\lom[i]$
are
\begin{enumerate}
\item For $1\leq i \leq m-1$ bound the variable $\lom[i]$, which is a
  placeholder for $\min \{0, \di[i]b\}$, by
    \begin{align*}
      \lom[i] &\le 0 \\
      \lom[i] &\le \di[i]b.
    \end{align*}
  \item For $0\leq k \leq m$
    ensure that all breakpoints of the lower envelope $\loe$
    of the spline stay above the lower polygon $\lo$,
    \begin{align*}
      \lo(\grev{k}) &\le \loe(\grev{k}) =
      \ve[k]b + \sum_{i\in\bsuppg(k)} \ve[i,k]v \, \lom[i].
    \end{align*}
  \item For each concave corner $\ve[j]\lo$ of the input polygon ensure
    that the corner lies below the linear envelope,
    \begin{align*}
      \ve[j]\lo &\leq \loe(\lox[j]).
    \end{align*}
\end{enumerate}
  
The constraints $\hiconstr$ are obtained from $\loconstr$ by replacing all
inequality signs $\le$ by $\ge$, all underlines by overlines, and concave
corners by convex corners in (3).

\subsection{Solving \Support}
\label{sec:sup:support}

Given the at most $3m-1+\lolast$ constraints $\loconstr$,
the optimization goal is to keep the control polygon of $b$ as
close as possible to $\lo$.
The resulting cost function is
\begin{equation}
  \label{eq:sup:supcost}
  \sum_{i=0}^m (\ve[i]b - \lo(\grev{i})) \to \min.
\end{equation}

In this formulation, \Support can be solved by a standard solver for linear
programs.

\begin{figure}[tp]
  \begin{center}
    \begin{tabular}{c}
      \includegraphics[width=.5\linewidth]{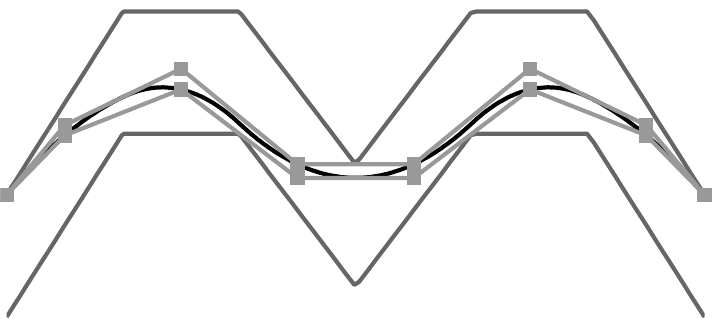} \\
      (a) \\[\bigskipamount]
      \includegraphics[width=.5\linewidth]{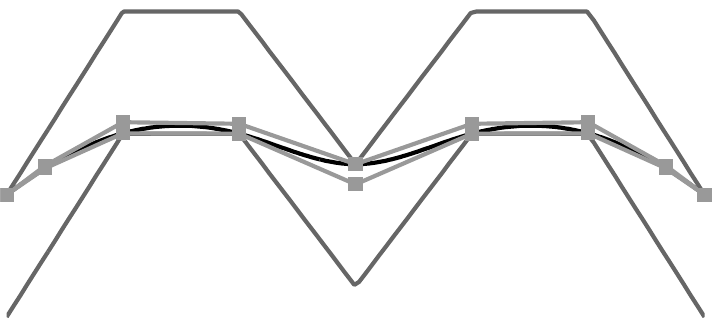} \\
      (b) \\[\bigskipamount]
      \includegraphics[width=.5\linewidth]{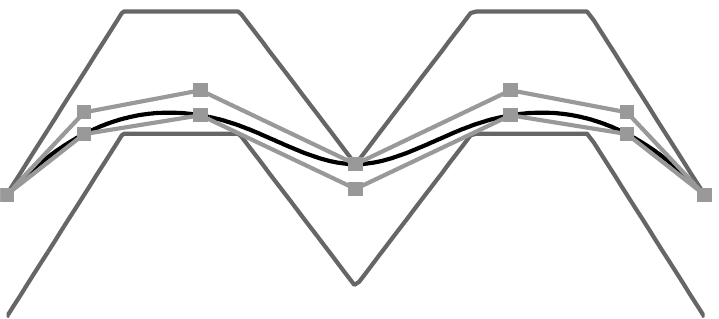} \\
      (c) \\[\bigskipamount]
      \includegraphics[width=.5\linewidth]{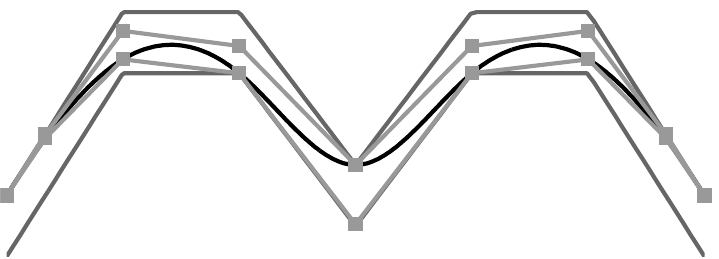} \\
      (d)
    \end{tabular}
    \label{fig:sup:channel:xmpl}
  \end{center}
  \caption[Solutions to a \Channel problem]{Solutions to a \Channel
    problem: the upper input polygon is a constant offset of the lower
    input polygon. The offset amount is $1$ for (a)--(c) and $1/2$ for~(d).
    The solution is quadratic for (a) and cubic for~(b)--(d). For (a)
    and~(c), the breaks of the control polygon do \emph{not} coincide with
    the breaks of the input polygons, while they do coincide for (b)
    and~(d).}
\end{figure}

Figures~\ref{fig:seat} and~\ref{fig:wiggle} show two examples of \Support
and their solutions. 

\subsection{Solving \Channel}
\label{sec:sup:channel}

There are at most $6m-2+\lolast+\hilast$ constraints $\loconstr$ and
$\hiconstr$, and we can choose from a variety of optimization goals. To
keep $b$ centered between $\lo$ and $\hi$, i.e.\ $\hi[i] - \ve[i]b = \ve[i]b -
\lo[i]$ for each $i$, we use the cost function
\begin{equation}
  \label{eq:sup:chancost1}
  \sum_{i=0}^m \hi[i] -2\ve[i]b + \lo[i] \to \min.
\end{equation}
In this formulation, \Channel can be solved by a standard solver for linear
programs. 

To keep $b$ as close as possible to a straight line, for which $\Delta_2
b_j = 0$, we use the cost function
\begin{equation}
  \label{eq:sup:chancost2}
  \sum_{i=1}^{m-1} (\di[i] b)^2 \to \min.
\end{equation}
This results in a quadratic program that again can be solved by a standard
solver.

\begin{figure}[ht]
  \begin{center}
    \includegraphics[width=.6\linewidth]{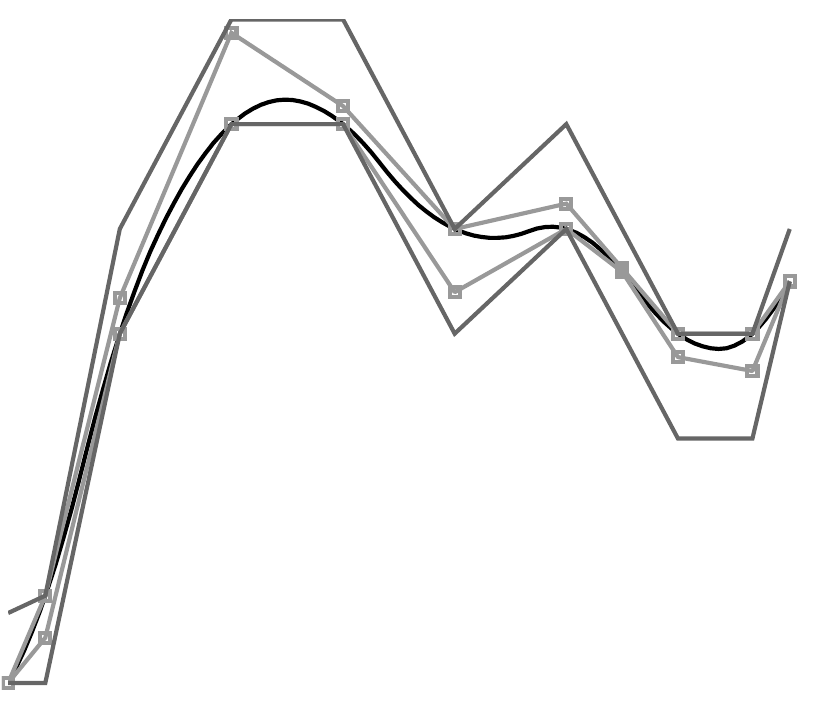}
    \includegraphics[width=.6\linewidth]{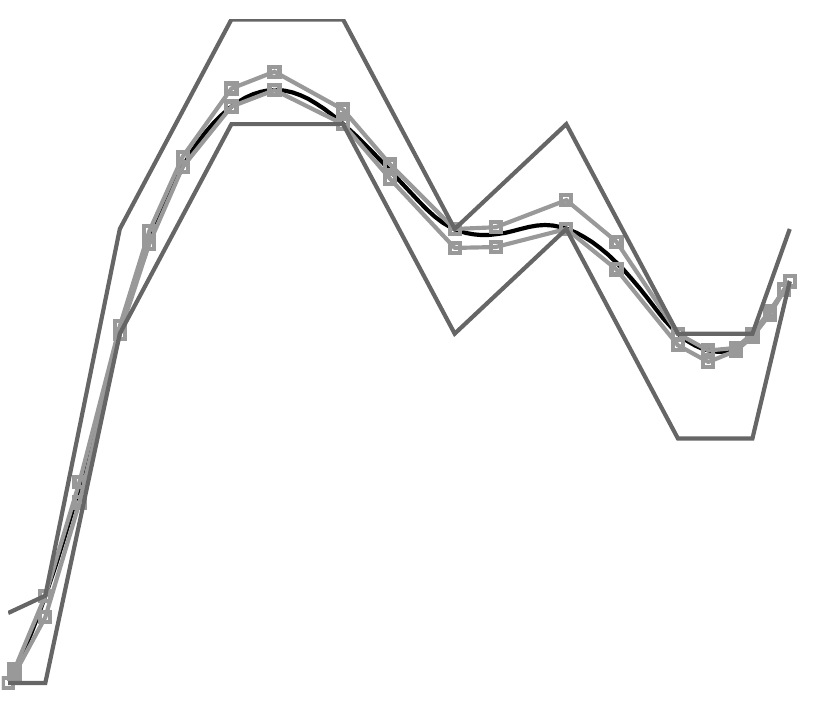}
    \caption[Two solutions to a \Channel problem]{A tangent continuous
    quadratic {\sl (top)} and a curvature continuous cubic {\sl (bottom)}
      solution to a \Channel problem. The input polygons $\lo$ and $\hi$
      {\sl (dark grey)} enclose the splines envelope {\sl(light grey)} and
      hence the spline {\sl (black)}.}
    \label{fig:squeeze}
  \end{center}
\end{figure}

\subsection{Initial knot sequence}
The user may choose the initial non-decreasing knot sequence freely, for
example as the abscissae of the corners of $\lo$.
Algorithm~\ref{algo:knotseq} below generates a short knot sequence \knotseq
such that the corresponding sequence of Greville abscissae include the
breakpoints $\ve[i]x$ of the input polygon(s).  The idea is to introduce
additional knots (and Greville abscissae) where the input sequence $(\ve[i]x)$
contains gaps that are large relative to the surrounding intervals.

\begin{algorithm}
\caption{Compute an interpolating knot sequence \knotseq for a B--spline
  basis of degree $d$ such that the Greville abscissae contain the sequence
  $\ve[0]x < \ve[1]x < \dots < \ve[m]x$.}
\label{algo:knotseq}
\begin{algorithmic}
\Require $\ve[0]x < \ve[1]x < \dots < \ve[m]x$ and $d>1$
\State $t_0 = t_1 = \dots = t_d \leftarrow \ve[0]x$
\State $k \gets d$
\For{$l \gets 1\dots m-1$}
\Repeat
  \State $t_{k+1} \gets d\,\ve[l]x - \sum_{j=k-d+2}^k t_j$
  \If{$t_{k+1} > \ve[l+1]x$}
    \Comment{New knot too big, add intermediate Greville abscissae}
     \State $t_{k+1} \gets \ve[l]x - \min\{\ve[l+1]x-\ve[l]x, \ve[l]x -
     t_k\}/2$
  \EndIf
  \State $k\gets k+1$
\Until{$d\,\ve[l]x = \sum_{j=k-d+1}^k t_j$}
\EndFor
\State $t_{k+1}, \dots, t_{k+d} \gets \ve[m]x$
\Ensure $(t_k)$ interpolating knot sequence
\Ensure For any $0\leq i\leq m$ exists a $k\geq i$ with $\ve[i]x =
\sum_{j=k+1}^{k+d} t_j$
\end{algorithmic} 
\end{algorithm}

\subsection{Knot insertion}
While we are assured of a solution to \Support, for example a straight line
above $\lo$, \Channel may not have a solution for the given requirements of
degree, smoothness and break points.  This difficulty is overcome by
inserting knots where the channel constraints are violated.  Concretely, we
augment the knot sequence \knotseq with additional breaks near the breaks
of the input polygons where the envelope returned by the linear or
quadratic program violates the \Channel conditions.  This adaptive strategy
is guaranteed to yield a solution since the envelope of $b$ converges to
$b$ under refinement of the knot sequence. A rigorous proof of finite
termination inserts knots equidistantly so that the simple bound for
uniform splines, $\abs{b-Lb} \le (d+1)/24 \max \abs{\di[i]b}$, applies which
contracts by $1/4$ as the knot distance is halved.

\begin{example}
Figure~\ref{fig:squeeze} shows two solutions to a \Channel problem. Both
were computed using the quadratic cost function above and the knot
sequence generated by Algorithm~\ref{algo:knotseq}. For
the quadratic spline, the control polygon has only one more break than the
input polygon, while the cubic spline has twice as many control points
as there are points in the input polygon.
\end{example}

\section{Symbolic refinement}
\label{sec:sup:symbref}

The solutions to \Support and \Channel described in the last section are
not the best possible: the linearization of the problem can causes errors
in the approximation that depend on the distance between the spline and its
envelope. The distance, and therefore the approximation error, is reduced
by refining the input knot sequence \knotseq to a finer knot sequence
\newknotseq. At the same time, the number of control points of the
solution $\hat{b}$ over the refined knot sequence \newknotseq increases
with the length of \newknotseq.

This section describes how the approximation error between the solution $b$
to the linearized problem and the solution $b^{\star}$ of a continuously
constrained problem over the fixed knot sequence \knotseq can be reduced
without increasing the number of control points. This is achieved by
modifying the programs for \SupportA{\newknot} or \ChannelA{\newknot} with
the subdivision rules that map a spline over the original knot sequence
\knotseq to the refined knot sequence \newknotseq. As a consequence, the
solutions to \SupportA{\newknot} and \ChannelA{\newknot} converge to the
solution $b^{\star}$ of a continuous problem as the knot spacing in
\newknotseq converges to zero as explained in
Section~\ref{sec:sup:approx}. 

\subsection{Modifying the programs}
\label{sec:sup:subdiv:constr}
Let $S$ be the subdivision matrix that maps the control vector $b$ of a
spline over the coarse knot sequence \knotseq to the control vector
$\hat{b}$ of the same spline over the refined knot sequence \newknotseq,
\begin{equation*}
  \hat{b} = Sb.
\end{equation*}
The programs for \SupportA{\newknot} or \ChannelA{\newknot} are expressed in
terms of the variables $\hat{y}$,
\begin{equation*}
  \hat{y} = \begin{bmatrix} \hat{b} \\ \maux \end{bmatrix}
  \quad \maux = 
  \begin{cases} 
    \lom & \text{for \Support} \\
    \trans{\begin{bmatrix} \trans{\lom} & \trans{\him} \end{bmatrix}} &
    \text{for \Channel.} 
  \end{cases}
\end{equation*}
To obtain a program in terms of the control points $b$ of a spline over the
coarse knot sequence \knotseq, we substitute the variables $\hat{y}$ by
variables $y$ with
\begin{equation*}
  \hat{y} = \begin{bmatrix} 
    S & 0 \\ 0 & I
  \end{bmatrix} y \qquad \text{where } y = \begin{bmatrix} b \\
    \maux \end{bmatrix} 
\end{equation*}
and $0$ and $I$ are zero and identity matrices of appropriate sizes. Both
$y$ and $\hat{y}$ contain the same variables $\maux$, which are
placeholders for the minimum of the second differences of the refined
control points $\hat{b}$ and $0$ and depend nonlinearly on the control
points $b$. They can therefore not be replaced by a linear function of the
analogous expressions in the control points $b$ over the coarse knot sequence.

A linear program to solve \SupportA{\newknot} or \ChannelA{\newknot} can be
written as
\begin{align*}
  \trans{c}\hat{y} \to \min &\qquad \text{subject to } A\,\hat{y} \leq f.\\
\intertext{for a suitable matrix $A$ and some vector $f$. After
  substituting $y$ for $\hat{y}$, the new linear program that yields a
  spline over \knotseq is}
  \trans{c} \begin{bmatrix} 
    S & 0 \\ 0 & I
  \end{bmatrix} y \to \min &\qquad \text{subject to } A \begin{bmatrix} 
    S & 0 \\ 0 & I
  \end{bmatrix} y \leq f.
\end{align*}
Quadratic programs can be rewritten analogously.

We refer to the solutions of the modified programs in $y$ as
\SupportS{\knot}{\newknot} and \ChannelS{\knot}{\newknot}. The solutions
are splines over the knot sequence \knotseq which are optimal with respect
to the linearized constraints over the refined knot sequence
\newknotseq. In the limit, as the modified problems are solved for finer
and finer knot sequences \newknotseq, the solutions $b$ of one of these
problems converge to the solution $b^{\star}$ of the continuously
constrained problem.

\section{Constrained approximation}
\label{sec:sup:approx}
The algorithms explained in the last section can be used to approximate
solutions to continuously constrained approximation problems under certain
conditions. Specifically, let $\spc{A}$ be a function space for which we
have piecewise linear envelopes, for example the space of \CSI functions
introduced in Section~\ref{sec:csi:def}, and for which we can refine the
envelopes $\lenv[a]$ and $\uenv[a]$ of a function $a\in\spc{A}$ so that for
any $\varepsilon>0$ there is a subdivided representation $a'$ of $a$ such
that the envelopes $\lenv[a']$ and $\uenv[a']$ of $a'$ lie within
$\varepsilon$, $\uenv[a']-\lenv[a'] \leq \varepsilon$.

We can now use $\SupportS{\knot}{\newknot}$ to approximate solutions to the
one--sided $L_1$ approximation problem
\begin{equation}
  \label{eq:sup:loneapprox}
  \int_{t_0}^{t_{m+d}} b(t) - a(t) \dt \to \min \qquad
  \text{subject to } b \geq a
\end{equation}
where $b$ ranges over all splines of degree $d$ over the knot sequence
\knotseq. The idea is very simple: for the fixed function $a\in\spc{A}$,
compute a suitably refined upper envelope $\uenv[a']$ and solve
$\SupportS{\knot}{\knotseq}$ for a refinement $\newknotseq$ of the knot
sequence $\knotseq$ with the cost function
\begin{equation*}
  \int_{t_0}^{t_{m+d}} b(t) \dt = \sum_{i=0}^m
  \frac{t_{i+d+1}-\knot_i}{d+1}\ve[i]b \dt \to \min.
\end{equation*}
For a solution $b$ to this problem let $\uenv[\hat{b}]$ be the upper
envelope of $\hat{b}$, the refinement of the control polygon of $b$ over
the knot sequence \newknotseq. The approximation error between $b$ and $a$
is bounded by the difference $\uenv[\hat{b}] - \lenv[a']$ of the upper envelope
$\uenv[\hat{b}]$ and the lower envelope $\lenv[a']$ of the refinement $a'$
of $a$. 

The approximation error can be further reduced by repeating the above
process for ever finer knot sequences \newknotseq and ever finer
refinements $a'$ of $a$. Since both envelopes converge to the respective
functions under repeated refinement, the solutions of the $\Support$
problems converge to the solution $b^{\star}$ of the continuously
constrained problem~\eqref{eq:sup:loneapprox}.

We can use \Channel in a similar fashion to construct functions $b$ that
lie between two non--intersecting input functions $a_1, a_2\in\spc{A}$ with
$a_1 < a_2$, for example the two--sided problem of finding a spline $b$ of
degree $d$ over the knot sequence \knotseq with
\begin{equation}
  \label{eq:sup:twosided}
  \int_{t_0}^{t_{m+d}} (b''(t))^2 \dt \to \min \qquad \text{subject to }
  a_1 \leq b \leq a_2.
\end{equation}
The cost function for this problem is quadratic and can be written as
$\trans{b}Qb \to \min$  where $Q$ is the positive definite symmetric matrix
with entries
\begin{equation*}
  \ve[i,j]Q = \int_{t_0}^{t_{m+d}} \bspl[d-2]{i}(t)\bspl[d-2]{j}(t)\dt \qquad
  0\leq i,j \leq d-2.
\end{equation*}
The solutions to this continuously constrained approximation problem can
again be approximated by solving $\ChannelS{\knot}{\newknot}$ for
refinements $\newknotseq$ of $\knotseq$ and with the upper envelope
$\uenv[a'_1]$ of a refinement $a_1'$ of $a_1$ and the lower envelope
$\lenv[a_2']$ of a refinement of $a_2$ as input polygons. This requires
solving the linearly constrained problem
\begin{equation}
  \label{eq:sup:twosided:linear}
  \trans{b}Qb \to \min \qquad \text{subject to } \uenv[a'_1] \leq \lenv[b]\:, 
  \,\uenv[b] \leq \lenv[a'_2]
\end{equation}
where $\lenv[b]\leq b \leq \uenv[b]$ are the refined envelopes of $b$.

Again, the solutions $b$ of the linearized
problem~\eqref{eq:sup:twosided:linear} converge to the solution $b^\star$
of the continuously constrained problem~\eqref{eq:sup:twosided} as the knot
sequence \newknotseq and the refinements $a'_1$ and $a'_2$ of $a_1$ and
$a_2$ are progressively refined because of the convergence of the piecewise
linear envelopes to the functions they envelop.


\chapter{Conclusions}
We have described a new approach to constructing envelopes of nonlinear
geometry. The approach is used to construct piecewise linear envelopes for
many practically important bases such as univariate \Bsplines and tensor
product polynomials. These envelopes serve, although useful in their own
right, as examples that demonstrate the versatility of our approach. Our
approach yields envelopes that are, in general, tighter than previously
known envelopes.

The general framework laid out in Chapter~\ref{chp:bound} is very useful in
generating envelopes of nonlinear geometry that are efficiently computable
in practice. The main computational burden is shifted to a precomputation
phase that need only be carried out once for each basis used to represent
nonlinear geometry.

The construction is very general in that it assumes little about the basis
in which the nonlinear geometry is represented. In particular, the
construction assumes neither that the basis fulfills the convex hull
property nor that it is of a given smoothness class. The construction also
requires only a loose coupling between a geometry object $b$ and its
simplification $Lb$ and does not require, for example, that the
simplification $Lb$ interpolates $b$. The simplification operator $L$ can
therefore be chosen based on computational convenience, for example as a
simpler object that is already used to represent $b$ such as its control
polygon.

We have shown in Section~\vref{sec:csi:def} that the refinability of a
basis can be exploited to compute tight estimates on an antidifference
basis even in the absence of a convex hull property or an evaluation
algorithm. We showed in Section~\ref{sec:csi:cub} that $Lb$ does not need
to be a linearization of $b$, but can be of higher order, such as the
piecewise cubic envelopes we computed for \CSI. This can be used, for
example, to convert one function $b$ given in one basis to two functions
$\lenv[b]$ and $\uenv[b]$ in another basis that enclose $b$ and gives a
simple algorithm for basis conversions in a CAD system based on interval
arithmetic: the interval associated with the conversion $Lb$ of $b$
evaluated at $t$ is $[\lenv[b](t), \uenv[b](t)]$. Using higher--order
envelopes instead of piecewise linear ones has the advantage that $Lb$ will
still be smooth.

An important feature of the piecewise linear and bilinear envelopes
constructed in Chapters~\ref{chp:univ} and~\ref{chp:biv} is that they have
the same structure as the underlying control polygons. This eases the
construction of piecewise linear or bilinear envelopes for parametric
curves or surfaces considerably. For adaptive subdivision of a curve or
surface, it is enough to apply the bounds at the control points, enclosing
them in axis aligned boxes, and basing the decision whether further
subdivision is needed solely on the sizes of these boxes. This is
considerably simpler than constructing local convex hulls.

The structural simplicity of the envelopes makes it possible to solve
inverse problems as described in Chapter~\ref{chp:sup}. The linear programs
used to approximate continuously constrained optimization problems are
sparse with a small bandwidth. Because of the similarity between the
envelopes for bivariate functions and those for univariate functions, the
constructions from Chapter~\ref{chp:sup} are easily extended to bivariate
functions and can be used, for example, for the one--sided smoothing of
bivariate piecewise linear functions such as height fields.

One important area of further investigation is that of computing tight
enclosures $\lbnd{\ad}$ and $\ubnd{\ad}$ of the antidifference bases $\ad$,
in particular for bivariate functions such as tensor product polynomials
and \Beztris. The cost of the precomputation phase could be reduced greatly
if a more direct algorithm for computing~$\lbnd{\ad}$ and~$\ubnd{\ad}$ than
the subdivide--and--bound procedure were available.

A second area of further investigation are generalized subdivision
surfaces, a representation of nonlinear geometry that has become very
popular in recent years. Most of these representations lack envelopes and
therefore satisfactory intersection algorithms.




\nocite{farin:97}
\nocite{deboor:87}

\bibliographystyle{plain}
\bibliography{geom}

\begin{thebibliography}{10}

\bibitem{buck:65}
R.~C. Buck.
\newblock Applications of duality in approximation theory.
\newblock In {\em Approximation of Functions (Proceedings of the Symposium on
  Approximation of Functions, General Motors Research Laboratories, Warren,
  Michigan, 1964. Ed. Henry L. Garabedian)}, pages 27--42. Elsevier Publ. Co.,
  Amsterdam, 1965.

\bibitem{cohen:85}
Elaine Cohen and Larry~L. Schumaker.
\newblock Rates of convergence of control polygons.
\newblock {\em Computer Aided Geometric Design}, 2(1-3):229--235, 1985.
\newblock Surfaces in CAGD '84 (Oberwolfach, 1984).

\bibitem{dahmen:86}
Wolfgang Dahmen.
\newblock Subdivision algorithms converge quadratically.
\newblock {\em Journal of Computational and Applied Mathematics},
  16(2):145--158, 1986.

\bibitem{deberg:97}
Mark de~Berg, Marc van Kreveld, Mark Overmars, and Otfried Schwarzkopf.
\newblock {\em Computational geometry}.
\newblock Springer-Verlag, Berlin, 1997.

\bibitem{deboor:87}
Carl de~Boor.
\newblock ${B}$-form basics.
\newblock In Gerald~E. Farin, editor, {\em Geometric modeling}, pages 131--148.
  Society for Industrial and Applied Mathematics (SIAM), Philadelphia,
  Pennsylvania, 1987.

\bibitem{deboor:93a}
Carl de~Boor.
\newblock B(asic)--spline basics.
\newblock In {\em Fundamental Developments of Computer Aided Geometric
  Modeling}, pages 27--49. Academic Press, London, 1993.
\newblock ed. Les Piegl.

\bibitem{devore:68}
R.~DeVore.
\newblock One-sided approximation of functions.
\newblock {\em Journal of Approximation Theory}, 1:11--25, 1968.

\bibitem{dobkin:98}
D.~Dobkin, E.R. Gansner, E.~Koutsofios, and S.C. North.
\newblock A path router for graph drawing.
\newblock In {\em Proceedings of the 14th Annual Symposium on Computational
  Geometry}, pages 415--416. ACM Press, New York, 1998.
\newblock June 1-10 1998, Minneapolis, Minnesota.

\bibitem{dubuc:86}
Serge Dubuc.
\newblock Interpolation through an iterative scheme.
\newblock {\em Journal of Mathematical Analysis and Applications},
  114(1):185--204, 1986.

\bibitem{farin:93}
Gerald Farin.
\newblock Tighter convex hulls for rational {B}\'{e}zier curves.
\newblock {\em Computer Aided Geometric Design}, 10:123--125, 1993.

\bibitem{farin:97}
Gerald Farin.
\newblock {\em Curves and surfaces for computer-aided geometric design}.
\newblock Computer Science and Scientific Computing. Academic Press Inc., San
  Diego, California, fourth edition, 1997.

\bibitem{farouki:87}
Rida~T. Farouki.
\newblock Direct surface section evaluation.
\newblock In {\em Geometric modeling}, pages 319--334. SIAM, Philadelphia,
  Pennsylvania, 1987.

\bibitem{filip:86}
Daniel Filip, Robert Magedson, and Robert Markot.
\newblock Surface algorithms using bounds on derivatives.
\newblock {\em Computer Aided Geometric Design}, 3(4):295--311, 1986.

\bibitem{goldman:86}
Ronald~N. Goldman and Tony~D. DeRose.
\newblock Recursive subdivision without the convex hull property.
\newblock {\em Computer Aided Geometric Design}, 3(4):247--265 (1987), 1986.

\bibitem{hoschek:89}
Josef Hoschek and Dieter Lasser.
\newblock {\em Computer Aided Geometric Design}.
\newblock A.K. Peters, 1989.

\bibitem{kobbelt:98b}
Leif~P. Kobbelt, Katja Daubert, and Hans-Peter Seidel.
\newblock Ray tracing of subdivision surfaces.
\newblock In {\em Rendering Techniques '98 (Proceedings of the Eurographics
  Workshop)}, pages 69--80, New York, June 1998. Springer-Verlag.

\bibitem{koparkar:83}
P.~A. Koparkar and S.~P. Mudur.
\newblock A new class of algorithms for the processing of parametric curves.
\newblock {\em Computer Aided Design}, 15:41--45, 1983.

\bibitem{mangasarian:69}
O.~L. Mangasarian and L.~L. Schumaker.
\newblock Splines via optimal control.
\newblock In {\em Approximations with Special Emphasis on Spline Functions
  (Proceedings of a Symposium Conducted by the Mathematics Research Center,
  United States Army, at the University of Wisconsin, Madison, Wisconsin,
  1969)}, pages 119--156. Academic Press, New York, 1969.

\bibitem{nairn:99}
D.~Nairn, J.~Peters, and D.~Lutterkort.
\newblock Sharp, quantitative bounds on the distance between a polynomial piece
  and its {B}\'{e}zier control polygon.
\newblock {\em Computer Aided Geometric Design}, 16(7):613--631, 1999.

\bibitem{oberle:98}
H.~J. Oberle and G.~Opfer.
\newblock Nonnegative splines, in particular of degree five.
\newblock {\em Numerische Mathematik}, 79(3):427--450, 1998.

\bibitem{opfer:88}
Gerhard Opfer and Hans~Joachim Oberle.
\newblock The derivation of cubic splines with obstacles by methods of
  optimization and optimal control.
\newblock {\em Numerische Mathematik}, 52(1):17--31, 1988.

\bibitem{pinkus:89}
Allan~M. Pinkus.
\newblock {\em On ${L}{\sp 1}$-approximation}.
\newblock Cambridge University Press, Cambridge, 1989.

\bibitem{prautzsch:94}
Hartmut Prautzsch and Leif Kobbelt.
\newblock Convergence of subdivision and degree elevation.
\newblock {\em Advances in Computational Mathematics}, 2(1):143--154, 1994.

\bibitem{reif:99p}
Ulrich Reif.
\newblock Personal communication, November 1999.

\bibitem{reif:99}
Ulrich Reif.
\newblock Best bounds on the approximation of polynomials and splines by their
  control polygon.
\newblock Technical report, Universit\"{a}t Stuttgart, February 1999.

\bibitem{sauer:91}
Thomas Sauer.
\newblock Multivariate {B}ernstein polynomials and convexity.
\newblock {\em Computer Aided Geometric Design}, 8(6):465--478, 1991.

\bibitem{sederberg:88}
Thomas~W. Sederberg, Scott~C. White, and Alan~K. Zundel.
\newblock Fat arcs: A bounding region with cubic convergence.
\newblock {\em Computer Aided Geometric Design}, 6:205--218, 1989.

\end{thebibliography}


\end{document}